\documentclass[graybox, envcountchap]{svmult}
\usepackage{comment}
\usepackage{mathptmx}        
\usepackage{amsmath}
\usepackage{amssymb}
\usepackage{color}
\usepackage{tikz}
\usepackage{helvet}          
\usepackage{courier}         
\usepackage{dirtree}
\usepackage{natbib}
\usepackage{makeidx}        
\usepackage{graphicx}       
\usepackage{subfigure}

\usepackage{multicol}        
\usepackage[bottom]{footmisc}

\usepackage{hyperref}        
\hypersetup{colorlinks=true,urlcolor=blue}

\usepackage[misc]{ifsym}
\usepackage[normalem]{ulem}
\usepackage{txfonts}

\usepackage{booktabs}
\usepackage{pdflscape}
\usepackage{geometry}

\newcommand{\blackdiamond}{\rotatebox[origin=c]{45}{$\vcenter{\hbox{$\blacksquare$}}$}}

\usepackage{threeparttable}

\makeindex             
\begin{document}
\title{Theoretical models for repeating partial TDEs}
\titlerunning{Theories for rpTDEs} 
\author{Ananya Bandopadhyay, Chang Liu, Zhen Pan, Philippe Z. Yao, Rong-Feng Shen}
\authorrunning{Bandopadhyay, Liu, Pan, Yao \& Shen}

\institute{Ananya Bandopadhyay \at Department of Physics, Syracuse University, Syracuse, NY 13210, USA, \email{abandopa@syr.edu}
\and Chang Liu \at Department of Physics and Astronomy, Northwestern University, 2145 Sheridan Rd, Evanston, IL 60208, USA, \email{ptg.cliu@u.northwestern.edu}
\and Zhen Pan \at Tsung-Dao Lee Institute, Shanghai Jiao-Tong University, 520 Shengrong Road, Shanghai 201210, China, \email{zhpan@sjtu.edu.cn}
\and Philippe Z. Yao \at Department of Astrophysical Sciences, Princeton University, 4 Ivy Ln, Princeton, NJ, 08550, USA, \email{philippe.yao@princeton.edu} 
\and Rong-Feng Shen \at School of Physics and Astronomy, Sun Yat-Sen University, Zhuhai, China, \email{shenrf3@mail.sysu.edu.cn}
}
%
%

\maketitle
\abstract{Repeating partial tidal disruption events (rpTDEs) are periodic nuclear transients, illuminating the dynamics of stars on tightly bound orbits around massive black holes (MBHs). This chapter reviews their theoretical foundations. We first compare two formation channels: the standard loss-cone scattering, which predicts low rates for observed candidates, and the Hills capture mechanism from disrupted tight binaries, which better matches observations but requires a population of near-contact binaries. The hydrodynamics of repeated tidal stripping on highly eccentric orbits are detailed, showing the process is impulsive and yields a higher fraction of bound debris per orbit compared to partial disruptions on parabolic orbits. Hydrodynamic simulations reveal that the resultant flare properties and system longevity depend critically on stellar type: low-mass stars undergo runaway mass loss, producing a few progressively brightening flares, while evolved, high-mass stars can survive many encounters, powering long-lived events such as ASASSN-14ko. The long-term stability of these systems is discussed. We further explore how post-stripping interactions—such as collisions between the stellar debris stream and a pre-existing accretion disk—can shape complex flare morphologies (e.g., bumps, rebrightenings, double peaks) and drive orbital evolution. Finally, we discuss the physics connecting their emission to observations, and the distinct case of white dwarf rpTDEs around intermediate-mass black holes. In summary, rpTDEs serve as unique multi-stage probes of stellar populations, orbital dynamics, and accretion physics in galactic nuclei.}

\section{Introduction}
\label{sec:intro}


When a star comes too close to a massive black hole (MBH), it can be ripped apart partially or completely by the tidal forces of the MBH, in an event known as a tidal disruption event (TDE). Approximately half of the stripped debris is bound to the BH and falls back toward it. The accretion of the returning debris onto the BH gives rise to an observable flare that rises and fades over a few days to months. The most widely accepted formation channel for such systems involves stars diffusing into highly eccentric low angular momentum orbits around the BH through a ``loss cone'' (\citealp{frank76,lightman77}; see also \citealp{merritt13} for a review). These stars can be partially disrupted if the pericenter distance of their orbit $r_{\rm p} \lesssim 2 r_{\rm t}$, where $r_{\rm t} \equiv R_\star (M_\bullet/M_\star)^{1/3}$  is the tidal radius (\citealp{hills75,rees88}; $M_\bullet$ is the MBH mass; $M_\star$ and $R_\star$ the stellar mass and radius). Equivalently, mass stripping initiates when the impact parameter $\beta\gtrsim0.5$ (with $\beta\equiv r_{\rm t}/r_{\rm p}$). However, the tidal energy deposited in the star is insufficient to bind the star to the MBH \citep{cufari23}, thus TDEs are generally considered ``one and done'' events.

Recent observations have challenged the canonical view of TDEs as singular, terminal events by capturing a growing population of repeating nuclear transients recurring on timescales of months to years. Three such systems exhibit highly periodic, TDE-like outbursts over (quasi-)stable cycles (Table~\ref{tab:multi_flares}): ASASSN-14ko \citep[$>$$30$ flares;][]{payne21,payne22,payne23,huang23}, eRASSt J045650.3--203750 \citep[$5$ flares;][]{liu23b, liu24} and AT\,2023uqm \citep[$5$ flares;][]{wang25}.
See also another chapter \citep{chapter_rpTDE_obs} of this book for detailed observational properties of these events. 
Complementing these periodic systems, extended monitoring and archival searches for known TDEs have revealed over ten ``double-flare'' events (Table~\ref{tab:two_flares}) as candidate periodic transients which have yet to show the third outburst. Crucially, several of these systems have both outbursts securely classified as TDEs, such as AT\,2018fyk \citep{wevers21,wevers23}, AT\,2020vdq \citep{somalwar25}, and AT\,2022dbl \citep{lin24, hinkle24, makrygianni25}.

We propose the term ``recurrent TDEs'' for these nuclear transients exhibiting multiple TDE-like outbursts, defining this empirically based category \citep[see also][]{Hinkle2026} to separate observed phenomena from their potential physical origins: (i) independent TDEs (coincidental disruptions of distinct stars), (ii) double TDEs (disruption of a binary pair), and (iii) repeating partial TDEs (rpTDEs; repeated disruptions of a single star on a bound orbit).

Independent TDEs are unlikely to dominate this class. The probability of two coincidental TDEs occurring within a time span of a few years is vanishingly small \citep{makrygianni25,Hinkle2026}, barring extreme TDE rate enhancement in the host's nuclear stellar cluster, a scenario whose physical origin remains uncertain \citep{Hinkle2026}. This statistical tension strongly disfavors random coincidence, implying that for the majority of recurrent TDEs, the flares are not independent events.

When a binary approaches the MBH, both stars may be individually captured and disrupted \citep{Mandel2015, Mainetti2016, Bonnerot2019, Yu2024, Yu2025}. This double TDE scenario is invoked for some recurrent TDEs with two flares \citep[e.g., AT\,2020vdq;][]{Zhang2026}. However, simulations show that most binary disruptions produce blended luminosity peaks, and when distinct flares do emerge, their separation typically spans only a few months \citep{Mandel2015,Yu2024}. This scenario thus cannot account for double-flare TDEs with longer recurrence times, $t_\mathrm{recur}$.

\begin{figure}[h]
   \centering
   \includegraphics[width=\textwidth]{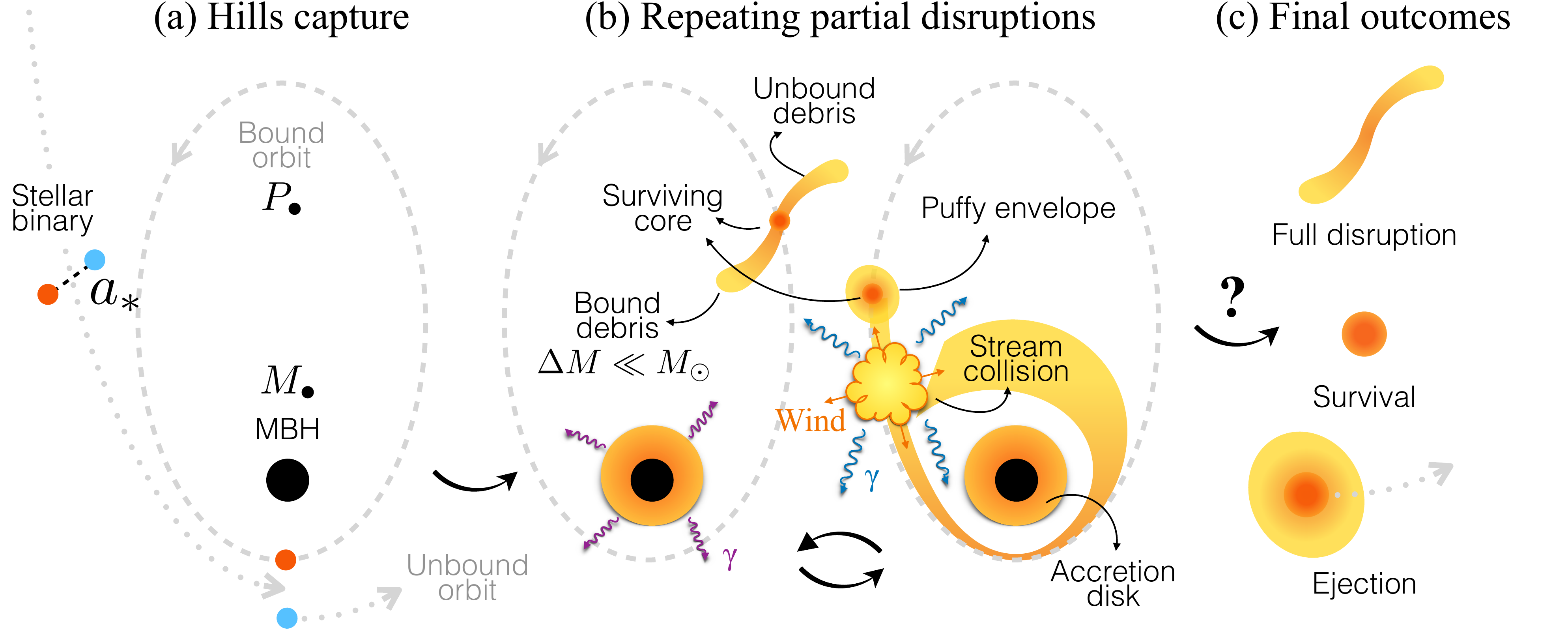} 
   \caption{An illustration of a typical rpTDE. Left: a star is captured on a highly eccentric orbit around an MBH via dynamical processes such as the Hills mechanism. Middle: the star passes the pericenter repeatedly and remains self-bound for multiple orbits. The stripped material causes recurrent outbursts via stream collision, disk accretion, and/or interaction with materials stripped in earlier tidal encounters. Right: depending on the stellar structure and initial orbital parameters, the star can be increasingly or decreasingly vulnerable to mass loss, leading to a full disruption or survival after multiple passages; alternatively, it can also be ejected as a hyper-velocity object.}
   \label{fig:illus}
\end{figure}

The rpTDE scenario, as illustrated in Figure~\ref{fig:illus}, which is the focus of this chapter, naturally produces recurrent TDEs with periodicity. In a partial TDE (pTDE), the MBH only strips off the outer layers of the star.
For stars on a tightly bound orbit with a period up to a few years, a partial tidal interaction is unlikely to substantially alter the orbit of the star, so the surviving core returns to the pericenter and gives rise to periodic flares. Individual outbursts in an rpTDE could mimic a canonical, single TDE.

The mechanism responsible for placing a star on such a tightly bound orbit is still debated, although the classic loss-cone theory cannot efficiently form rpTDEs that repeat over months to years. 
If the system was formed approximately contemporaneously with the first observed outburst, then the Hills capture of a star from a tight stellar binary can explain the observed orbital periods of these systems \citep{cufari22}. A potential limitation of this formation channel is that the stellar binary from which a star is captured has to be extremely tight -- near contact -- in order to explain the observed periods and corresponding BH masses (see Section~\ref{sec:formation} for details). Alternatively, if the system existed for many orbital periods prior to its first detection, it can reach its current state through secular changes to the orbit due to a combination of processes, including gravitational wave (GW) decay, tidal and gaseous processes \citep{linial24} and gravitational perturbations to the orbit via the eccentric Kozai-Lidov mechanism induced by a tertiary perturber (e.g., an MBH companion; \citealp{melchor24}). 
Understanding the rate and period distribution of rpTDEs can thus provide crucial insights into the dynamics within galaxy nuclei, including the stellar density profiles and stellar binary demographics, as well as evidence for MBH binaries.

Studies of rpTDEs could also help our understanding of canonical TDEs. The majority of TDEs are expected to be partial disruptions \citep[e.g.,][]{stone16, Stone2020, Chen2021, Zhong2022}, but the observational distinction between full and partial TDEs remains unclear in the observed canonical TDE population. Nowadays, TDEs are observed predominantly in optical/UV bands \citep{van Velzen2021, yao23}; when they are detected in X-ray bands as well, the X-ray light curves  usually peak late or behave non-synchronously with respect to the optical, suggesting complex emission origins \citep[e.g.,][]{guolo24}. Even the origin of their optical/UV peaks is still under debate (see \S \ref{sec:radiation}). Moreover, how the accretion disk in canonical TDEs forms following complicated debris stream dynamics is still unanswered.  

The rpTDE candidates present a wide diversity of long-term trends and energetics (Table~\ref{tab:multi_flares} and \ref{tab:two_flares}), which encode the star's response over multiple partial tidal disruptions.
Understanding the long-term stability and evolution of these systems requires careful consideration of possible changes to the structure of a star, including the episodic mass loss and tidal reformation due to MBHs \citep{bandopadhyay24, liu25, yao25}, as well as the interactions with tidal streams and accretion disks \citep{yao25,yao26}.
The evolution of an rpTDE over multiple outbursts hence provides a unique window to probe the stellar interior, which, together with the chemical abundances probed by TDE spectroscopy \citep[e.g., the nitrogen enhancement;][]{kochanek16, mockler24}, will shed light on the stellar population in the vicinity of MBHs from distant galaxies.

In summary, like canonical TDEs, studies of rpTDEs could open new avenues for finding and weighing the MBHs, understanding the accretion physics, and completing the demographics of stars orbiting around MBHs -- both stellar structures and orbital dynamics. Ultimately, the ratios between occurrence rates of rpTDEs and other repeating nuclear phenomena, such as quasi-periodic eruptions (QPEs) and extreme-mass-ratio inspirals (EMRIs), would help draw a comprehensive picture near the MBHs.

In this chapter, we review the current theoretical understanding of repeating TDEs, and how this relates to observed candidates. In Section \ref{sec:formation} we discuss various formation channels proposed for these systems, and what each of these channels implies for the rates and expected orbital periods. In Section \ref{sec:single-passage} we review the dynamics of the star near pericenter, where the tidal interaction removes its outer layers, and connect these to canonical TDEs. We present debris fallback rates resulting from hydrodynamical simulations, and discuss the response of the star to mass transfer in Section \ref{sec:multi-passage}. Additionally, we discuss the dependence of these features on stellar type, and implications for constraining the same from observations. We discuss the long term evolution and stability of these systems in Section \ref{sec:long-term-stability}, and consider the possible changes to the stellar structure due to interactions with the accretion flow and the disk in Section \ref{sec:interactions}. We discuss how the radiation properties of individual flares connect to the dynamics of debris stream and accretion in Section~\ref{sec:radiation}, and summarize and conclude in Section~\ref{sec:summary}.

\clearpage

\newgeometry{
  left=1in,
  right=1in,
  top=1in,
  bottom=1in
}

\begin{landscape}
\centering

\vspace*{3cm}

\begin{threeparttable}
\caption{Observables and theoretical interpretations of rpTDE candidates with more than two flares.}
\label{tab:multi_flares}

\begin{tabular}{llccccccccccl}
\toprule
& & \multicolumn{9}{c}{Observed Properties}
& \multicolumn{1}{c}{Interpretations} & \\
\cmidrule(lr){3-11} \cmidrule(lr){12-12}

IAU ID & Disc. Internal ID\tnote{a} & Band\tnote{b}
& $\log M_\bullet$\tnote{c}
& $N_{\rm flare}$\tnote{d}
& $P$\tnote{e}
& $\dot{P}$\tnote{f}
& $t_\mathrm{1/2}$\tnote{g}
& $\log L_{\rm peak}$\tnote{h}
& Morphology\tnote{i}
& Trend\tnote{j}
& Progenitor\tnote{k}
& Ref.\\

& & & ($M_\odot$) & & (yr) & & (day)
& (erg s$^{-1}$) & & & & \\
\midrule

& ASASSN-14ko
& Optical & 7.9 & $>$30 & 0.3 & $-0.0026$
& 15 & 44.7 & Single/Multimodal
& No trend & Evolved star & [1--4]\\

AT\,2023uqm & ATLAS23txi
& Optical & 7.2 & 5 & 1.2 & $\sim0$
& 40 & 44.5 & Multimodal
& Increasing & Low-mass MS & [5]\\

& eRASSt J045650.3--203750
& X-ray & 7.0 & 5 & 0.8--0.5 & Irregular
& 40 & 44.7 & Multimodal
& Decreasing & -- & [6--7]\\

\bottomrule
\end{tabular}

\medskip

\begin{tablenotes}
\small
\item[a] The internal discovery name assigned by the discovering survey before the official IAU Transient Name Server designation.
\item[b] Electromagnetic band in which the transient was initially discovered.
\item[c] The MBH mass, with a typical uncertainty $\gtrsim0.5$\,dex.
\item[d] Total number of observed repeating flares.
\item[e] Mean recurrence period between successive flares in the host galaxy rest frame.
\item[f] Changing rate of recurrence period.
\item[g] The typical full width at half maximum for individual flares in the host galaxy rest frame.
\item[h] Peak bolometric luminosity of the brightest outburst from the blackbody fitting (optically selected targets) or X-ray luminosity (X-ray selected targets).
\item[i] Light curve morphology for individual flares, i.e., containing single or multiple peaks.
\item[j] Evolutionary trend observed in flare peak luminosity over multiple cycles.
\item[k] Inferred stellar type of the disrupted star.
\end{tablenotes}

{\small
\textbf{Ref.}
[1] \cite{payne21}
[2] \cite{payne22}
[3] \cite{payne23}
[4] \cite{huang23}
[5] \cite{wang25}
[6] \cite{liu23b}
[7] \cite{liu24}.
}

\end{threeparttable}

\end{landscape}

\clearpage


\begin{landscape}
    \centering
    \begin{threeparttable}
    \caption{Nuclear transients presenting two TDE-like outbursts.}
    \label{tab:two_flares}
    \begin{tabular}{llcccccccr}
        \toprule
        & & \multicolumn{7}{c}{Observed Properties} &  \\
        \cmidrule(lr){3-9}
        IAU ID & Disc. Internal ID & Band & $\log M_\bullet$ & $t_\mathrm{recur}$\tnote{a} & $t_\mathrm{1/2}$ & $\log L_{\rm peak}$ & Morphology & Trend & Refs.\\
         & & & ($M_\odot$) & (year) & (day) &  (erg s$^{-1}$) & &  & \\
        \midrule
        AT\,2018fyk & ASASSN-18ul
        & Optical & 7.7 & 3.3 & $>$40 & $>$44.4\tnote{b} & Multimodal & Decreasing &[1--3]\\
        AT\,2019azh & ASASSN-19dj
        & Optical & 6.4 & 13.2 & 70 & $>$44.3 & Single & --\tnote{c} & [4--5] \\
        AT\,2019aalc$^\star$ & ZTF19aaejtoy
        & Optical & 7.1 & 3.9 & 300 & $>$44.4$^\ast$ & Multimodal & Increasing & [6--7] \\
        AT\,2020vdq$^\dagger$ & ZTF20acaazkt
        & Optical & 5.6 & 2.5 & $>$70/10\tnote{d} & 44.0 & Single & Increasing & [8--9] \\
        AT\,2021aeuk$^\star$ & ZTF18aanlzzf
        & Optical & 6.9 & 2.9 & 170 & 44.2 & Multimodal & Decreasing & [10] \\
        AT\,2022agi$^\star$ & Gaia22ahd
        & Optical & 7.4 & 10.3 & 100 & $>$44.7 & Multimodal & -- & [11] \\
        AT\,2022dbl$^\dagger$ & ASASSN-22ci
        & Optical & 6.4 & 1.9 & 30 & 43.9 & Single & Decreasing & [10, 12--14] \\
        AT\,2022sxl & ZTF22abexepc
        & Optical & 7.8 & 5.8 & $>$100 & $>$45.0$^\ast$ & Single & No trend & [15] \\
        AT\,2023adr & ATLAS23bcm
        & Optical & 7.0 & 1.0 & 50 & $>$43.6 & Single & Decreasing & [16--17] \\
        AT\,2024pvu & ZTF18abxnvoz
        & Optical & 7.9 & 17.1 & 70 & 44.1 & Single & No trend & [5] \\
         & RX J133157.6--324319.7
        & X-ray & 6.5 & 27.5 & -- & $>$43 & -- & -- & [18] \\
        \bottomrule
    \end{tabular}
    \begin{tablenotes}
    \small
        \item[a] The recurrence timescale between the two observed flares in the host galaxy rest frame.
        \item[b] When the photometry coverage is incomplete, lower limits of $t_{1/2}$ and/or $\log L_{\rm peak}$ are provided.
        \item[c] The ``--'' notation indicates an unknown trend due to incompleteness in the temporal and/or wavelength coverage of the flares.
        \item[d] The second flare of AT\,2020vdq is much shorter than the first one.
        \item[$\dagger$] Transients do not show a third flare at the expected epoch.
        \item[$\star$] Host galaxies show active galactic nucleus (AGN) activities.
        \item[$\ast$] The UV/optical emission is highly attenuated, with a significant amount of luminosity carried by dust echos in the infrared.
    \end{tablenotes}
    {\small Ref.: [1] \cite{wevers21} [2] \cite{wevers23} [3] \cite{pasham24} [4] \cite{hinkle21} [5] \cite{yaoy26} [6] \cite{veres26} [7] \cite{winter23} [8] \cite{somalwar25} [9] \cite{Hinkle2026} [10] \cite{sun25} [11] \cite{sun24} [12] \cite{lin24} [13] \cite{makrygianni25} [14] \cite{hinkle24} [15] \cite{ji25} [16] \cite{quintin25} [17] \cite{angus26} [18] \cite{malyali23}.}
    \end{threeparttable}

\end{landscape}
\restoregeometry
\clearpage

\section{Formation channels and rates}
\label{sec:formation}

The discovery of multiple candidate rpTDEs has challenged our understanding of stellar dynamics near MBHs. These events, characterized by multiple flares with recurrence time of $\mathcal{O}(1-10)$ yr, suggest a population of stars being repeatedly disrupted on tightly-bound orbits. The apparent high fraction of repeaters among TDEs prompts a re-examination of their origin. 
This section reviews the two primary formation channels---the loss cone channel and the Hills mechanism---and compares their predictions with observations.

\subsection{Loss cone channel}

In the standard picture, stars are scattered onto highly eccentric orbits by two-body relaxation. Partial disruptions, where only the stellar envelope is stripped, are expected for pericenter distances $r_{\mathrm{p}}$ a few times larger than the tidal radius \(r_{\mathrm{t}}\), typically parameterized by a penetration factor \(\beta = r_{\mathrm{t}} / r_{\mathrm{p}} \lesssim 0.5\). A star on a stable, eccentric orbit with such a pericenter can experience repeated mass loss, producing an rpTDE.

\begin{figure}
\centering
\includegraphics[width=0.7\textwidth]{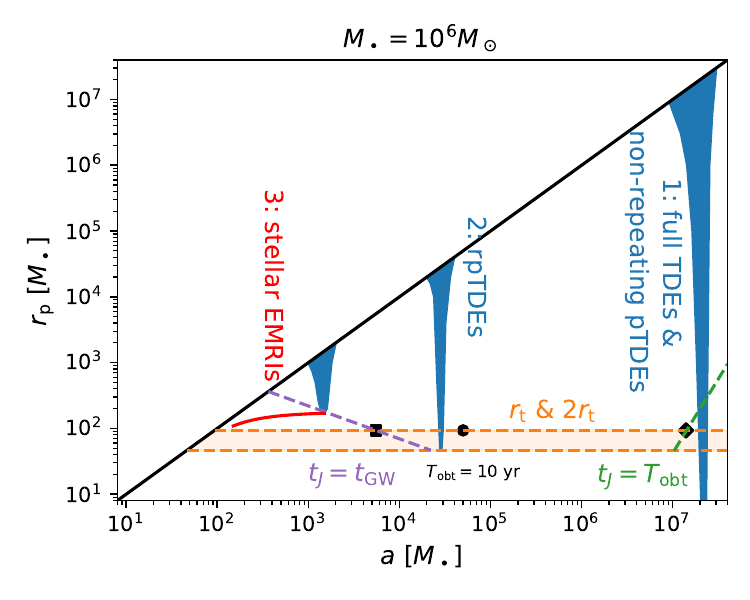}
\caption{Schematic plot showing the formation of full TDEs, non-repeating pTDEs, rpTDEs and stellar EMRIs in a nuclear stellar cluster around an MBH with $M_\bullet=10^6 M_\odot$. The line $t_J=T_{\rm obt}$ marks the boundary between the full and empty loss cone regimes. The region to the right of the black diamond ($\blackdiamond$)
is where full TDEs and non-repeating pTDEs are expected to occur.
The line $t_J=t_{\rm GW}$ marks the boundary between GW emission and 2-body scattering dominated regimes. 
The region between the black square ($\blacksquare$) and the black bullet ($\medbullet$) is where observable rpTDEs (with period less than 10 years) are expected to occur.
Figure adapted from \cite{pan26}. }
\label{fig:phase_diagram}
\end{figure}

The dynamics is governed by the star's location in phase space defined by semi-major axis \(a\) and pericenter \(r_{\mathrm{p}}\). 
In Fig.~\ref{fig:phase_diagram}, we show the formation of full TDEs, non-repeating pTDEs, rpTDEs and stellar EMRIs in a nuclear stellar cluster of Bahcall-Wolf density profile around an MBH \citep{Bahcall1976}.  
Stars in the full loss cone regime (\(t_J < T_{\mathrm{obt}}\), where \(t_J\) is the angular momentum relaxation timescale and \(T_{\mathrm{obt}}\) the orbital period) have their angular momentum randomized within one orbit, leading to single full or partial TDEs.
In the empty loss cone regime (\(t_J > T_{\mathrm{obt}}\)), angular momentum changes slowly. A star here with \(1 \lesssim r_{\mathrm{p}} / r_{\mathrm{t}} \lesssim 2\) remains in the partial disruption regime for many orbits, making it an rpTDE progenitor (see \cite{Sari2019,Linial2023,pan26} for details).

A critical constraint is that rpTDE progenitors must avoid the GW-driven regime, where circularization would turn the star into a stellar EMRI. 
The majority of stellar EMRIs start to lose their mass on orbits of low eccentricity, where the timescale of mass loss and subsequent accretion per pericenter passage is comparable to, or longer than, the stellar orbital period itself. 
Consequently, the light curve of this process may not be as dramatic and characteristic as that of a TDE. 

\begin{figure}
\centering
\includegraphics[width=0.7\textwidth]{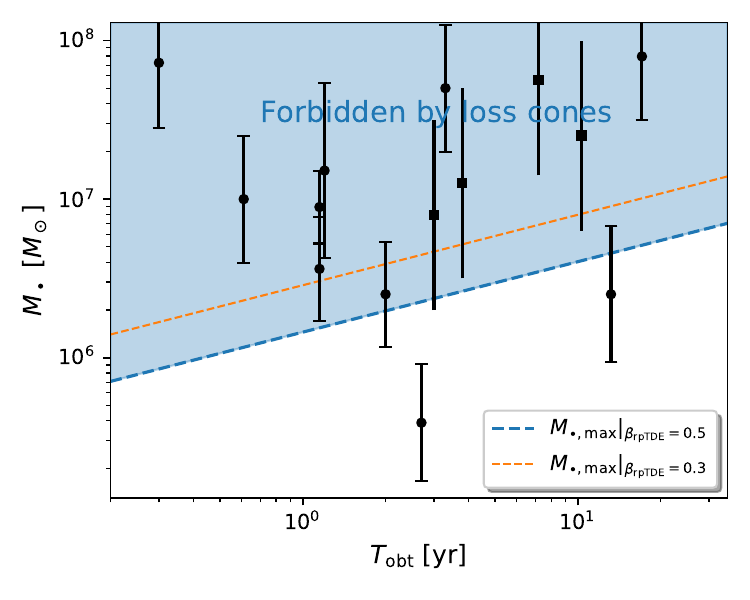}
\caption{Statistics of rpTDE candidates in the $T_{\rm obt}-M_\bullet$ space.
The shadowed region is forbidden by the loss cone channel, and the boundary is obtained from Eq.~(\ref{eq:M_max}) assuming Sun-like stars and different penetration factors of rpTDEs $\beta_{\rm rpTDE}$. The boundary for different stellar types can be read from Eq.~(\ref{eq:M_max}). Figure adapted from \cite{pan26}.}
\label{fig:stat}
\end{figure}

For a relaxed nuclear stellar cluster, the stellar density profile follows the Bahcall-Wolf form $n_\star(r)\propto r^{-7/4}$. The differential star disruption rate 
is found to be a constant $dR_\star/dr = C_\star$ in the empty loss cone regime, and $dR_\star/dr|_{r=a} = C_\star(a/a_{\rm full})^{-9/4}$ in the full loss cone regime,
where $a_{\rm full}$ is the boundary between full and empty regimes (see the dashed line $t_J=T_{\rm obt}$ in Fig.~\ref{fig:phase_diagram}). The total disruption rate is therefore 
$R_{\rm tot} = \int_0^{r_{\rm inf}} dR_\star/dr \approx C_\star r_{\rm inf}$, where $r_{\rm inf}$ is the influence radius of the MBH.
 The fraction of stars that end as rpTDEs (with period less than $T_{\rm obt}$)
among all star disruptions is given by
\begin{equation}\label{eq:f_rpTDE}
    f_{<T_{\rm obt}}:=\frac{R_\star(< T_{\rm obt})}{R_{\rm tot}} \approx
\frac{a(T_{\rm obt})-a_{\rm GW}(r_{\rm p})}{r_{\rm inf}},
\end{equation}
where $a(T_{\rm obt})$ is the semi-major axis of the star with orbital period $T_{\rm obt}$. 
Equating the orbital period to the GW inspiral timescale yields a maximum MBH mass for an rpTDE with observed period $T_{\mathrm{obt}}$,
\begin{equation} \label{eq:M_max}
M_{\bullet,\rm max}(T_{\rm obt}) = 1.6\times10^6 M_\odot\ T_{{\rm obt}, 10 \rm yr}^{4/9}\, \beta_{\rm rpTDE}^{-4/3} M_{\star,\odot}^{-4/9} R_{\star,\odot}^{4/3}\ .
\end{equation}
This implies rpTDEs from the loss cone channel should occur around lower-mass MBHs with short orbital periods. 
In fact, Eq.~(\ref{eq:f_rpTDE}) can be written as
\begin{equation}\label{eq:f_rpTDE2}
f_{<T_{\rm obt}}\approx 2.2\times 10^{-3}T_{\rm obt,10yr}^{2/3}M_{\bullet,6}^{-1/6} 
\left[1-\left({M_\bullet\over M_{\rm \bullet,max}}\right)^{3/2}\right]\ .
\end{equation}
The fraction of disruptions resulting in rpTDEs with periods \(<10\) yr, \(f_{<10\mathrm{yr}}\), is a few \(\times 10^{-3}\) for typical MBHs disrupting stars.
When the observed candidates are plotted in the \(T_{\mathrm{obt}}\)-\(M_{\bullet}\) diagram (Figure \ref{fig:stat}), the majority violate this criterion. Thus, while the loss cone channel can produce rpTDEs, it is unlikely the dominant source.

\subsection{Hills mechanism (binary disruption)}      \label{sec:hills}

\begin{figure}
\centering
\includegraphics[width=0.7\textwidth]{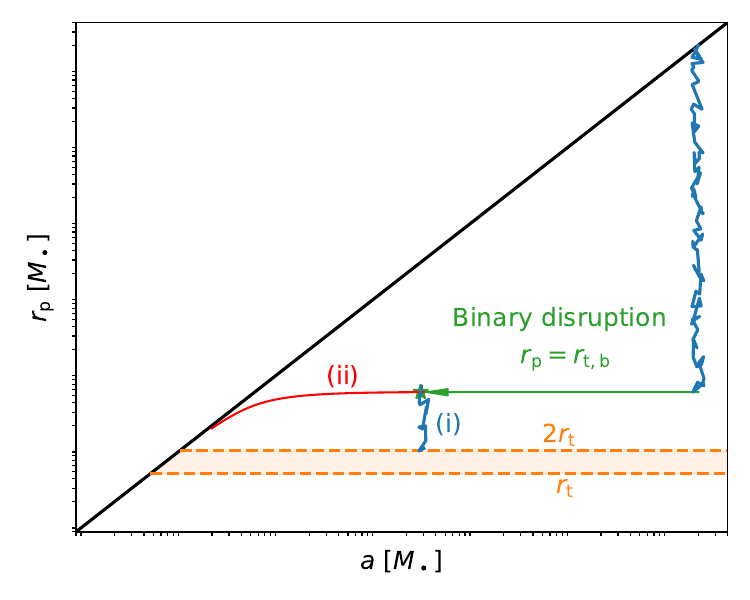}
\caption{
A cartoon illustrating the outcomes of binary disruption, leading to either a partial tidal disruption event (rpTDE) or a stellar EMRI. In order to display different possible evolution paths of general binaries, numerical values of $a$ and $r_{\rm p}$ are intentionally not labeled.
In the first stage, a stellar binary is randomly scattered by background stars and becomes disrupted when its  $r_{\rm p}$ approaches the binary tidal radius $r_{\rm t,b}$.  
Immediately after disruption, the captured star has a pericenter distance larger than the stellar tidal radius $r_{\rm t}$.
In the second stage, the captured star either (i) undergoes further random scattering by background stars (if $t_J\lesssim t_{\rm GW}$) 
eventually diffusing to the loss-cone boundary for rpTDEs ($r_{\rm p}\simeq 2r_{\rm t}$)  and producing an rpTDE, or (ii) is driven 
by gravitational radiation (if $t_{\rm GW}\lesssim t_{J}$) to become a stellar EMRI. Figure adapted from \cite{pan26}.
}
\label{fig:Hills_cartoon}
\end{figure}

An alternative channel is the disruption of stellar binaries by the MBH---the Hills mechanism \citep{Hills1988}. A binary approaching the MBH is torn apart at the binary tidal radius, \(r_{\mathrm{t,b}} \approx (M_{\bullet}/2 M_{\star})^{1/3} a_{\mathrm{b}}\), where \(a_{\mathrm{b}}\) is the binary separation. One star is ejected as a hypervelocity star (HVS), while the other is captured into a highly eccentric orbit around the MBH. The pericenter distance of the captured star is $r_{\rm p} \simeq r_{\rm t,b}$, and its
(specific) orbital binding energy can be written as
\begin{equation}
    E_{\rm bind}={\zeta_E\over 2}{GM_\bullet a_{\rm b}\over {r_{\rm t,b}}^2},
\end{equation}
where $\zeta_E\sim 1 $ is a numerical factor that depends on the orbital phase at binary disruption \citep{Sari2010, Yu2024}.
Thus, the semi-major axis and eccentricity of the captured star are
\begin{equation}
     \label{eq:a_capture}
a={\zeta_E^{-1}} \frac{r_{\rm t,b}^2}{a_{\rm b}}={\zeta_E^{-1}} \left(\frac{M_\bullet}{2M_\star} \right)^{2/3}  a_{\rm b}\ ,
\end{equation}
and 
\begin{equation} \label{eq:e_capture}
1-e = \frac{r_{\rm p}}{a} \simeq \zeta_E \frac{a_{\rm b}}{r_{\rm t,b}} =  \zeta_E \left(\frac{2M_\star}{M_\bullet}\right)^{1/3}.
\end{equation}
The captured star's initial orbit period is therefore 
\begin{equation}
T_{\mathrm{obt}} \approx 0.63 \zeta_E^{-3/2} M_{\bullet,6}^{1/2} \left( \frac{a_{\mathrm{b}}}{2.5R_{\star}} \right)^{3/2} \ \mathrm{yr}.
\end{equation}
This orbit naturally places the star in the empty loss cone regime with \(r_{\mathrm{p}} > r_{\mathrm{t}}\), making it an ideal rpTDE or stellar EMRI progenitor (Figure \ref{fig:Hills_cartoon}).
The initial binary separation $a_{\rm b}$ must satisfy the Roche stability 
criterion and the ``hard'' binary condition to avoid being dissolved in the star cluster
\begin{equation} \label{eq:a_bound}
2.5 R_\star \lesssim a_{\rm b} \lesssim a_{\rm b, hard}
\approx {2 GM_\star\over \sigma^2},
\end{equation}
where $\sigma(r)$ is the local velocity dispersion of stars at $r$.

\begin{figure}
\centering
\subfigure[]{\includegraphics[width=0.48\textwidth]{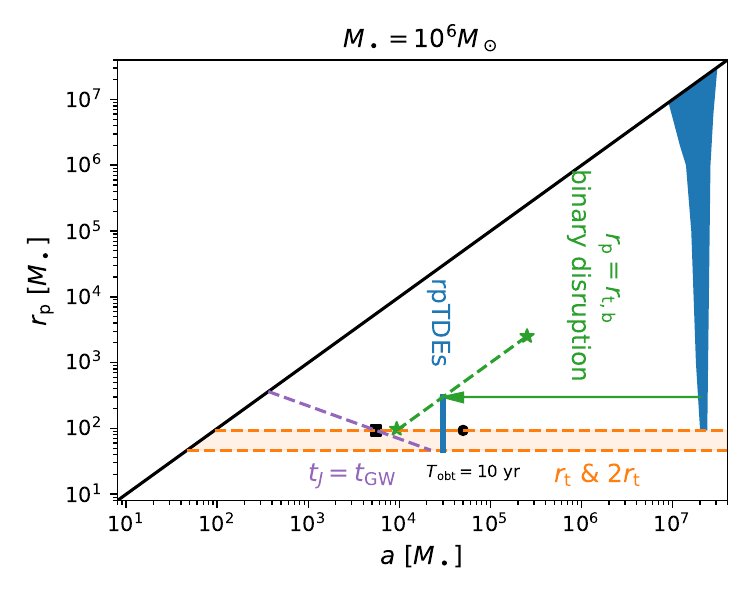}} 
\subfigure[]{\includegraphics[width=0.48\textwidth]{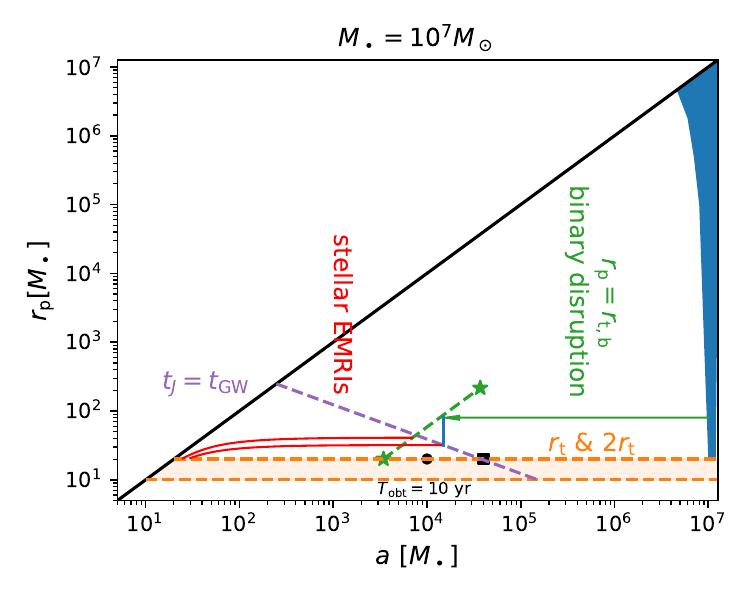}} 
\caption{Schematic illustration of binary disruption and the subsequent evolution of the captured star. A binary orbiting a central MBH is tidally disrupted when it approaches the binary tidal radius $r_{\rm t, b}$; one star is ejected, while the other is captured.
In the $r_{\rm p}-a$ phase space, the captured star is deposited along the green dashed line, where the two $\star$ symbols mark the upper and lower bounds given by Eq.~(\ref{eq:a_bound}). Depending on the binary's initial separation, the captured star can meet one of two fates: an rpTDE or a stellar EMRI. 
Panel (a) ($M_\bullet=10^6 M_\odot$) shows the regime dominated by two-body scattering: captured stars  with $a_{\rm GW} < a < a_{\rm 10\ yr}$ ultimately become observable rpTDEs. 
Panel (b)($M_\bullet=10^7 M_\odot$) shows the regime dominated by GW emission for stars with orbital period $T_{\rm obt} < 10$ yr (i.e., $a_{\rm 10\ yr} < a_{\rm GW}$).
In this case, stars with $r_{\rm p}\approx 2r_{\rm t}$ enter the rpTDE phase immediately after binary disruption, while the rest gradually circularize via GW emission and end as stellar EMRIs. Figure adapted from \cite{pan26}.}
\label{fig:Hills}
\end{figure}

After a binary disruption, the evolution of the captured star is governed by the competition between GW emission and two-body scatterings as described in the previous subsection.
Therefore, a critical value of the MBH mass in the Hills mechanism is $M_{\bullet, \rm max}(T_{\rm obt})$ [Eq.~(\ref{eq:M_max})] at which $a_{\rm GW}(r_{\rm p}=2r_{\rm t}) = a (T_{\rm obt})$, as in the single-star loss cone channel.
The only exception is that \textbf{the} captured stars from \textbf{disrupted} near-contact binaries ($a_{\rm b}\approx 2.5 R_\star$) with low pericenter distances $r_{\rm p} \approx 2 r_{\rm t}$
start the rpTDE phase immediately, therefore invading the $M_\bullet=M_{\bullet, \rm max}(T_{\rm obt})$ limit  (see Figure~\ref{fig:Hills}).

\begin{figure}
\centering
\includegraphics[width=0.7\textwidth]{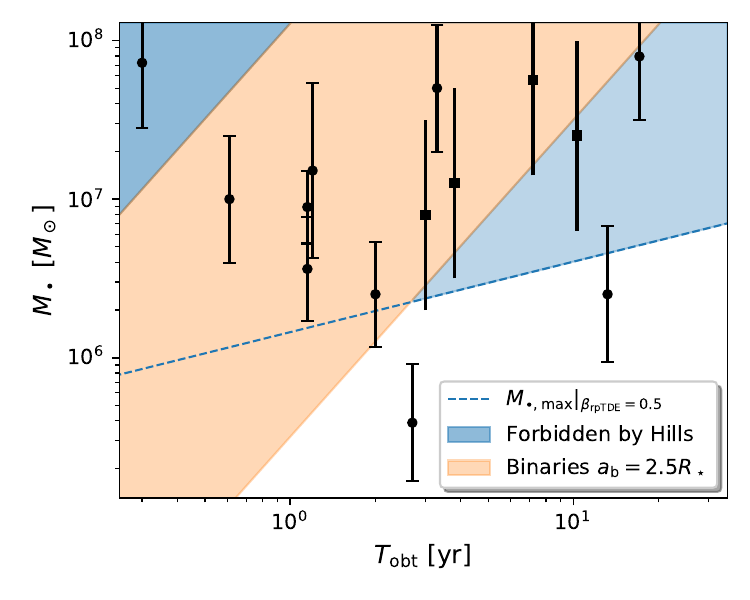}
\caption{Statistics of rpTDE candidates in the $T_{\rm obt}-M_\bullet$ space,
The blue dashed line marks $M_\bullet = M_{\bullet, {\rm max}}(T_{\rm obt})$ [Eq.~(\ref{eq:M_max})], beyond which no rpTDE can happen in the loss cone channel.
In the Hills channel, near contact binaries with $a_{\rm b}\approx 2.5 R_\star$ can evade this limit, as shown in the orange shadowed region. 
The white region is contributed by detached binaries with $a_{\rm b} > 2.5 R_\star$. The blue shadowed region in the upper left corner is only contributed by contact binaries with $a_{\rm b} < 2.5 R_\star$, which are presumably rare, therefore are also classified as “Forbidden by Hills”.
Figure adapted from \cite{pan26}.}
\label{fig:stat_Hills}
\end{figure}

Comparison with observed candidates in the \(T_{\mathrm{obt}}\)-\(M_{\bullet}\) diagram (Figure \ref{fig:stat_Hills}) reveals a key feature. To produce an rpTDE with a short period around a relatively massive MBH (the pink region in Fig.~\ref{fig:stat_Hills}), the original binary must be extremely tight, or near-contact, with \(a_{\mathrm{b}} \approx 2.5 R_{\star}\). Disruptions of slightly wider, detached binaries result in captured stars with slightly longer periods, placing them in a region where few candidates lie (the white region in Fig.~\ref{fig:stat_Hills}).  Comparison of rpTDEs in the pink region and in the white region shows over-representation of captured stars from near-contact binaries. An important uncertainty is the binary separation of disrupted binaries in the Hills mechanism. The binaries need not be born near-contact: repeated tidal perturbations by the MBH or by fly-by stars can excite chaotic tides in initially wider binaries, hardening them into close systems prior to breakup and thereby opening a new pathway to both the fastest HVSs and tightly bound stars that may later power rpTDEs \citep{Lu2023, Winter-Granic2024, huanglu25, Dodici2026}.

The Hills mechanism can provide a substantial contribution to the rpTDE population. Assuming that a fraction ($f_{\rm b,hard}\gtrsim20\%$) of stars reside in hard binaries and that the binary separations follow a log-uniform distribution, this channel can produce rpTDEs with orbital periods $<$ 10 yr at a rate corresponding to up to $\sim5\%$ of all stellar disruptions. Under these assumptions, the Hills channel may therefore contribute more rpTDEs than the standard loss-cone channel
 \citep[see Fig.~8 of][]{pan26}.

The Hills mechanism makes a testable prediction: for every captured star becoming an rpTDE, a companion is ejected as an HVS. If most rpTDEs come from near-contact binaries, the ejection velocities would be extremely high:
\begin{equation}
v_{\mathrm{ej}} \approx 3.6 \times 10^{3} \zeta_E^{1/2} \left( \frac{a_{\mathrm{b}}}{2.5R_{\star}} \right)^{-1/2} R_{\star,\odot}^{-1/2} M_{\star,\odot}^{1/3} M_{\bullet,\odot}^{1/6} \ \mathrm{km \ s^{-1}}
\end{equation}
For near-contact binaries, this yields \(v_{\mathrm{ej}} \sim 4000\) km/s. Assuming the Milky Way is a typical galaxy, its MBH tidally disrupts stars at a rate of $3\times 10^{-5}$ per year. Roughly $10\%$ of these events are short-period rpTDEs resulting from the Hills mechanism (see Fig.~\ref{fig:stat_Hills}). One can find approximately 100 HVSs ejected from Sgr A$^\star$ to exist within 100 kpc of Sgr A$^\star$ \cite{pan26}. However, HVSs observed in the Milky Way have significantly lower ejection velocities, typically \(\lesssim 10^3\) km/s. This suggests that the observed HVSs originate from wider, detached binaries, not the near-contact binaries required to explain most rpTDEs.

\subsection{Conclusions}

Two main models for the formation of rpTDEs have distinct predictions:
\begin{itemize}
    \item {\it Loss Cone Channel}: Predicts rpTDEs predominantly around lower-mass MBHs at rates too low to explain the current candidate sample.
    \item {\it Hills Mechanism}: Can reproduce observed rates and the \(T_{\mathrm{obt}}\)-\(M_{\bullet}\) distribution, but only if disrupted binaries are predominantly near-contact. This prediction contradicts the observed HVS population in the Milky Way.
\end{itemize}
This tension highlights key directions for future research: improved modeling of binary populations in nuclear clusters, comprehensive searches for fast HVSs (\(v > 1500\) km/s), and continued refinement of the rpTDE sample to guide theoretical interpretation.

In addition to the two classical channels above, other processes, e.g., gravitational perturbations to the stellar orbit via the eccentric Kozai-Lidov mechanism, induced by a
 MBH companion \citep{melchor24}, and diffusive tidal perturbation growth \citep{Lau2026} may also scatter single stars onto highly eccentric orbits or reshape the ignition criterion of rpTDEs. In a binary capture configuration similar to that of Hills capture, if a stellar binary violently collides, the merger remnant could also potentially contribute to rpTDEs \citep{antonini11, Yu2024, Yu2025}.


\section{Dynamics of mass stripping and fallback}
\label{sec:single-passage}

With this background in place, we now review the fate of a star as it undergoes mass stripping through tidal interactions with the BH. We compare the outcomes for an elliptic orbit (relevant for the case of an rpTDE) to those for a canonical TDE on a parabolic orbit.


\subsection{Mass stripping on bound orbits}

\noindent In a canonical, non-repeating TDE, a star approaches an MBH on a near-parabolic orbit. The tidal force, i.e., the differential force of gravity across the stellar diameter, induces an acceleration that scales approximately as
\begin{equation}
a_{\rm t} = \frac{GM_\bullet R_\star}{r^3},
\end{equation}
up to a factor of order unity that encodes the strength of the tidal coupling. Here, $r$ is the distance between the center of mass (COM) of the star and the MBH. As the star approaches the tidal radius $r_{\rm t} = R_\star(M_\bullet/M_\star)^{1/3}$, the magnitude of the tidal acceleration becomes comparable to the self-gravitational acceleration at the surface of the star, $a_{\rm sg} = GM_\star/R_\star^2$, thereby stripping off the outer layers of the star. 

Due to the highly eccentric nature of the orbit of a TDE, this process occurs almost instantaneously near pericenter, so the mass removal can be treated as a result of an impulsive interaction between the star and the MBH that occurs near pericenter (see e.g., the discussion in \citealp{rees88}). This is in contrast with the case of a circular orbit, wherein a star loses mass at a roughly uniform rate throughout its orbit (see e.g., the discussion in \citealp{yao26} regarding the effect of orbital eccentricity on stellar response to mass transfer, and the subsequent orbital evolution). Approximately half of the stripped mass is bound to the BH, and accretes onto it, giving rise to an observable flare.

Since the orbital periods for observed rpTDE candidates indicate highly eccentric ($e\gtrsim0.99$) orbits for the tidally stripped stars (e.g., \citealp{cufari22,bandopadhyay24,liu25,yao26}), the impulsive nature of mass stripping is largely similar to that of a partial TDE on a parabolic orbit. 
To estimate the cumulative effect of tidal distortion during an eccentric tidal encounter, we can consider the integration of the instantaneous tidal force, $F_\mathrm{t}(r) = 4GM_\bullet R_\star/r^3$, over the star's trajectory from the pericenter to the apocenter,
\begin{equation}
    I=4GM_\bullet R_\star\int_{t(r_\mathrm{min})}^{t(r_\mathrm{max})}r^{-3}(t;e)\mathrm{d}t,
\end{equation}
Since Keplerian orbits are scale-free, the relative deviation of this integral $I$ from the parabolic case ($e=1$, $t(r_\mathrm{max})=\infty$) is independent of the BH mass, $M_\bullet$. For a Sun-like star, a $\ge$1\% deviation requires an eccentricity $e\lesssim0.98$, while a more significant $\ge$5\% deviation occurs at $e\lesssim0.93$.
3D hydrodynamical simulations validate this analytical framework, showing that even for stars disrupted on orbits with $e\simeq0.9$, the energy dispersion within the debris deviates by less than 5\% from that of a parabolic orbit with the same pericenter distance \citep{liu23}. For highly eccentric orbits ($e\gtrsim0.99$), the difference in the tidal response drops below 0.5\%.

While the density profile of the stripped material is insensitive to the orbital eccentricity, the fraction of stripped mass gravitationally bound to the MBH is greater than half and depends on the binding energy of the core to the MBH. This is because the stellar core is on a bound (elliptic) orbit, in stark contrast to the parabolic orbit in canonical TDEs. Under the frozen-in approximation \citep{lacy82,lodato09}, the bound mass fraction in eccentric TDEs can be estimated as follows.
The binding energy of the core on an elliptic orbit is given by
\begin{equation}\label{eq:com}
\epsilon_{\rm c} = - \frac{GM_\bullet}{2a},
\end{equation}
where $a=r_{\rm p}/(1-e)$ is the semi-major axis of its orbit. The energy distribution of the stripped debris is centered around $\epsilon_{\rm c}$ and its spread is approximately given by
\begin{equation}
\epsilon \in \left[ \epsilon_{\rm c}-\Delta \epsilon, \epsilon_{\rm c}+\Delta \epsilon \right],
\end{equation}
where
\begin{equation}
\Delta \epsilon = \frac{GM_\bullet R_\star}{r_{\rm t}^2},
\end{equation}
is the maximum energy imparted to the debris via tides. The bound fraction comprises debris with negative binding energy relative to the BH. Given the width of the energy spread $2\Delta \epsilon$, the bound mass fraction can be estimated as approximately
\begin{equation}
\label{eq:bound-mass}
f_{\rm bound} \approx \frac{|\epsilon_{\rm c}-\Delta \epsilon |}{2 \Delta \epsilon}
= \frac{1}{2} + \frac{\beta (1-e)}{4} \left( \frac{M_\bullet}{M_\star} \right)^{1/3}.
\end{equation}

Equation~\eqref{eq:bound-mass} shows that the bound mass fraction is $1/2$ for a parabolic orbit ($e=1$), and increases as the eccentricity of the orbit decreases (i.e., the core is more tightly bound to the BH) for elliptic orbits. Eventually, when
\begin{equation}
    e\le e_\mathrm{crit} = 1 - 2 \frac{(M_\bullet/M_\star)^{-1/3}}{\beta},
\end{equation}
both tidal tails are fully bound and eventually fall back, potentially producing complicated morphology in the temporal flux evolution \citep{hayasaki13}, which might explain the bimodal light curves observed in AT\,2023uqm \citep{wang25}.

\subsection{Dependence on stellar and orbital parameters}

\noindent The amount of mass stripped per orbit $\Delta M$ from the outer layers of a star during an rpTDE depends on the pericenter distance $r_{\rm p}$ of the stellar orbit (characterized by the impact parameter $\beta$) and the stellar structure.

\begin{figure}
\centering
\begin{tikzpicture}
\filldraw[color=orange!50, fill=orange!50, very thick](-2,0) circle (2.0);
\filldraw[even odd rule,inner color=white,outer color=orange!40,color=orange!40](-2,0) circle (1.45);
\draw[color=orange!50](-2,0) circle (2.0);
\filldraw[color=black!100, fill=black!100, very thick](7,0) circle (0.5);
\draw[dashed,thick] (-2,0) -- (7,0);
\draw[thick] (-2,0) -- (-1.3,1.3);
\node[font=\large] at (3.0,-0.6) {$r_{\rm t,c}(R)$};
\node[font=\large] at (7,-1.0) {MBH};
\node[font=\large] at (-2,-2.5) {star ($M_\star,\, R_\star$)};
\node[font=\large] at (-3.0,1.5) {$\Delta M$};
\node[font=\large]  at (-1.8,1.) {$R$};
\end{tikzpicture}
\caption{ A schematic showing a star of mass $M_\star$, radius $R_\star$, being partially tidally stripped by an MBH. The tidal field of the MBH exceeds the self-gravitational field of the mass contained within some radius $R\leqslant R_\star$ at a pericenter distance $r_{\rm p}=r_{\rm t,c}(R)$, such that the mass exterior to this radius, $\Delta M$, is tidally stripped. When the tidal field of the MBH exceeds the maximum self gravitational field within the star, it leads to complete disruption of the star, i.e., $\Delta M = M_\star$. Figure adapted from \cite{bandopadhyay26}.}
\label{fig:schematic}
\end{figure}
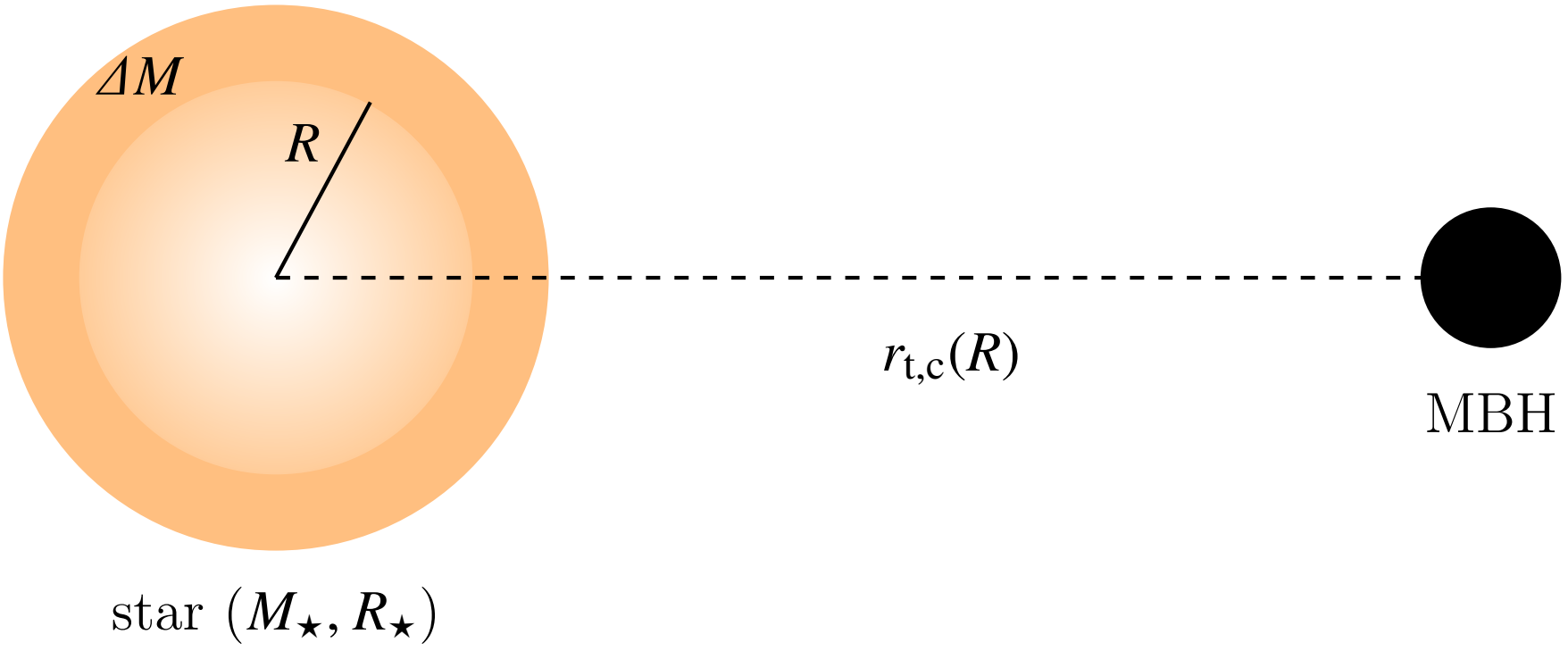

For a given star and an impact parameter $\beta$ characterizing its orbit, the amount of mass stripped can be estimated by considering a simple semi-analytic extension of the ``Maximum Gravity'' (MG) model, originally developed in \cite{coughlin22}. The MG model postulates that a star is completely destroyed when the tidal field of the BH exceeds the maximum self gravitational field occurring in the stellar interior, at a radius denoted as the ``core radius'', $R_{\rm c}$ of the star. Given any stellar density profile, $R_{\rm c}$ is straightforward to obtain numerically as the location of the maximum self gravitational field. This yields an estimate for the critical pericenter distance $r_{\rm t,c}$ and critical impact parameter $\beta_{\rm c}$ required for the star to be completely destroyed by tides. See Figure 4 of \cite{bandopadhyay24b} for estimates of $\beta_{\rm c}$ for different stellar profiles evolved using {\sc mesa} \citep{paxton11}. 

We note that the widely used approximate expression for the core radius, $R_{\rm c}=R_{\star} \times (\rho_\star/\rho_{\rm c})^{1/3}$ (where $\rho_{\rm c}$ and $\rho_\star$ are the central and average densities of the star respectively), is discrepant from the true value by a factor of $\sim 2$ (e.g., see Figure 1 of \citealp{coughlin22} and Figure 1 of \citealp{fancher25}), and using this approximate $R_{\rm c}$ to estimate quantities like $r_{\rm t,c}$ and $\beta_{\rm c}$ leads to a propagation of the error. 

\cite{bandopadhyay26} extended the MG model to estimate the amount of mass stripped in a partial TDE. For any given star and impact parameter $\beta$ (or equivalently, pericenter distance $r_{\rm p}$), the tidal field of the BH equals the self gravitational field of the mass contained interior to some spherical radius $R \leqslant R_\star$ within the star. When this condition is satisfied, the mass exterior to $R$ is removed by tides. This gives an estimate of $\Delta M$ as a function of $\beta$,
\begin{equation}
    \frac{\Delta M (\beta)}{M_\star} = \frac{M_\star-M[R(\beta)]}{M_\star-M_{\rm c}}, \label{eq:deltaM}
\end{equation}
where $M_{\rm c}$ is the mass contained within $R_{\rm c}$, and $R(\beta)$ is the radius interior to $R_\star$ whose enclosed mass exerts a self-gravitational field that equals the magnitude of the tidal field at the pericenter. The normalization $M_\star-M_{\rm c}$ in the denominator of Equation~\eqref{eq:deltaM} accounts for the fact that the star is completely destroyed when the tidal field exceeds the maximum self gravitational field of the star, which occurs at $R_{\rm c}$. Figure~\ref{fig:schematic} shows a schematic representation of the tidal interaction and the mass stripped for a given pericenter distance. Figures 8--10 in \cite{bandopadhyay26} show the variation of $\Delta M$ with $\beta$ for different stellar types.

Full hydrodynamic simulations of partial TDEs have confirmed that the fractional mass loss, $\Delta M/M_\star$, is highly sensitive to the internal stellar structure. This dependence is well-parameterized by the density concentration ratio, $\rho_{\rm c}/\rho_\star$ \citep{law-smith20, ryu20c}. The scaling of $\Delta M/M_\star$ on both the impact parameter $\beta$ and $\rho_{\rm c}/\rho_\star$ has been mapped across a broad spectrum of main-sequence stellar structures \citep{law-smith20}, from fully convective low-mass stars ($\rho_{\rm c}/\rho_\star\lesssim10$) to highly concentrated, massive terminal-age main-sequence (TAMS) stars ($\rho_{\rm c}/\rho_\star\gtrsim10^4$).
Crucially, \cite{liu25} demonstrated that these scaling relations remain valid for stars after multiple rounds of partial disruptions, despite their highly perturbed structures, allowing us to predict $\Delta M$ in rpTDEs using insights from canonical TDEs.

The star's response to the mass removal determines its fate during subsequent pericenter passages. If the mass loss stabilizes the star, i.e., if the star undergoes an increase in its average density, and consequently a decrease in its tidal radius, the star loses less mass on subsequent encounters. On the other hand, stars that expand in response to mass transfer are prone to losing increasing amounts of mass per pericenter passage, and being completely destroyed within a few flares. Therefore, by tracking the evolution of fundamental stellar parameters (i.e., $M_\star$, $R_\star$, and $\rho_{\rm c}$) over multiple passages, we can predict the long-term observational evolution and ultimate fate of rpTDE systems (e.g., full disruption vs. survival), as we will discuss in Section~\ref{sec:long-term-stability}.

\subsection{Mass fallback: the classic treatment}
\label{sec:fallback}

The mass fallback rate, $\dot M$, defined as the instantaneous rate at which the bound debris (Figure~\ref{fig:illus}) returns to the pericenter, bridges the dynamics of mass stripping and the resulting radiation. Classic theory \textbf{\citep{hills75,lacy82,rees88,evans89,phinney89}} assumes efficient viscous dissipation at the pericenter followed by prompt disk formation, implying that the accretion rate, and thus the observed disk luminosity, should closely track $\dot M$. While recent simulations complicate this picture by demonstrating that disk formation is often delayed \citep[e.g.,][]{kochanek94,guillochon15,shiokawa15}, and that the early emission in TDEs may be shock-powered rather than accretion-driven (e.g., \citealp{ryu23}), several observational lines of evidence suggest prompt disk formation in at least some events: the detection of coronal emission lines \citep{onori22,short23,newsome24}, a shared morphology and time evolution between X-ray and UV/optical lightcurves \citep{guolo24}, and the comparable volumetric rates of UV/optical and X-ray selected TDEs \citep{yao23} all suggest that a geometrically thin or thick disk can form rapidly following the initial disruption. Additionally, the macroscopic light curve of most TDEs still broadly traces the evolution of $\dot M$ \citep{gezari15,mockler19,nicholl22} as derived in numerical simulations.

The classic approach avoids tracking the mass fallback process by assuming that the bound stellar debris eventually follows ballistic trajectories in the gravitational field of the MBH \citep[e.g.,][]{rees88}. The mass fallback rate is formulated as
\begin{equation}
\label{eq:mdot}
    \dot M=\frac{\mathrm dM}{\mathrm d\epsilon}\frac{\mathrm d\epsilon}{\mathrm dt}.
\end{equation}
where $\mathrm dM/\mathrm d\epsilon$ is the binding energy distribution of the stellar remnant sufficiently long after the tidal encounter when hydrodynamic processes have ceased (typically $\gtrsim$100 dynamical timescales after the pericenter passage); $\mathrm d\epsilon/\mathrm dt$ is the time-derivative of the specific orbital energy, which, in the case of a TDE on a parabolic, Keplerian orbit, yields the canonical $t^{-5/3}$ decline. In a partial disruption, where $\mathrm dM/\mathrm d\epsilon$ deviates significantly from a constant, the decline is much steeper \citep{lodato09, guillochon13, law-smith20,miles20, ryu20c}.

\begin{figure}[ht!]
    \centering
    \includegraphics[width=0.8\linewidth]{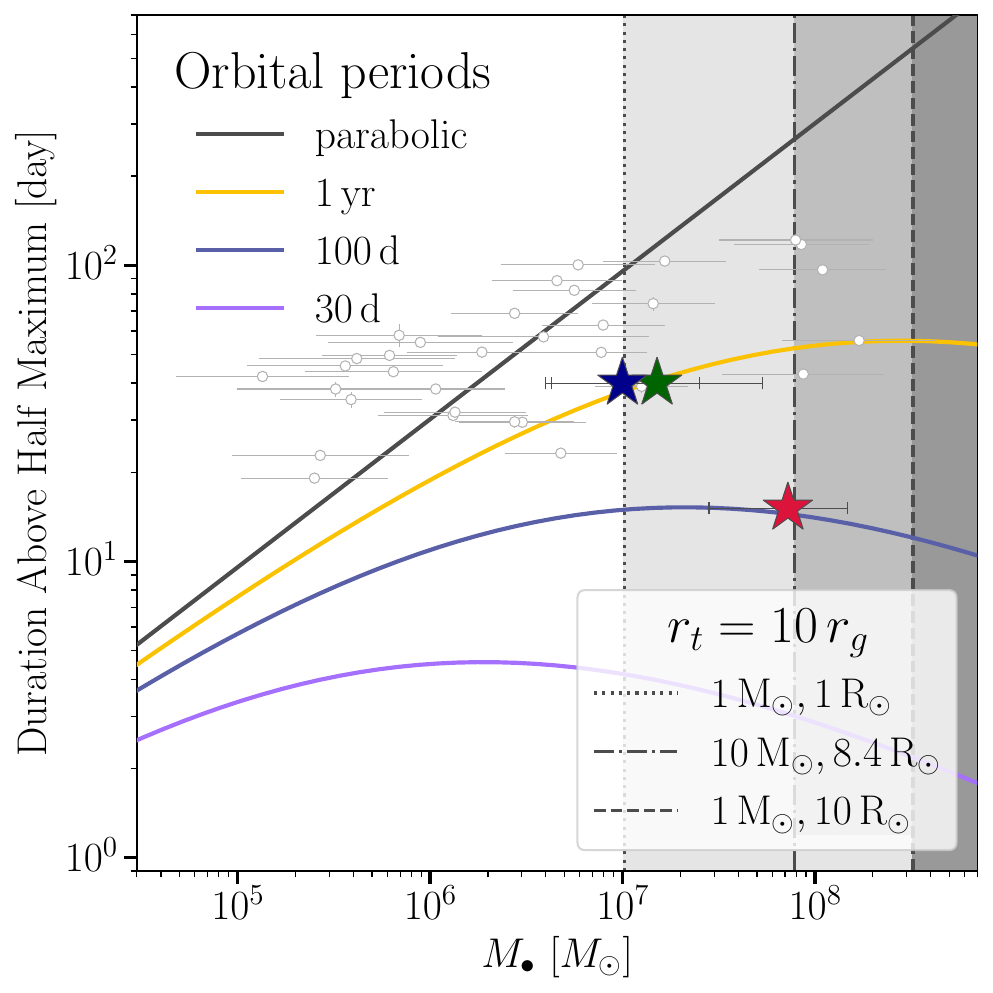}
    \caption{The typical timescale of the tidal disruption of a Sun-like star on bound orbits with different periods, as a function of $M_\bullet$. The y-axis represents the characteristic duration above half-maximum: for theoretical models, this is the mass fallback timescale defined by $\dot{M}>0.5\dot{M}_{\rm max}$, while for observed TDEs it is the optical/X-ray flare duration defined by $L>0.5L_{\rm peak}$.
    The colored stars highlight repeating TDE candidates with more than three observed flares (Table~\ref{tab:multi_flares}), which exhibit shorter characteristic durations compared to non-repeating TDEs \citep[gray circles;][]{yao23}. Gray shaded regions correspond to the phase space where the Keplerian assumption breaks down  for different stellar types, as relativistic effects become non-negligible. Adapted from \cite{liu23} with modification.}
    \label{fig:tfallback_mbh}
\end{figure}

Disruptions from eccentric orbits can dramatically alter the mass fallback rate \citep{hayasaki13} by shifting the COM of the star, such that
\begin{equation}
\label{eq:dmde}
    \frac{\mathrm dM}{\mathrm d\epsilon}\left(\epsilon\right)=\left(\frac{\mathrm dM}{\mathrm d\epsilon}\right)_0\left(\epsilon-\epsilon_{\rm c}\right),
\end{equation}
where the subscript 0 indicates the original energy spread on the parabolic orbit, and $\epsilon_{\rm c}$ is given by Equation~\ref{eq:com}.
While the shape of the energy distribution remains essentially the same for a star disrupted on any highly eccentric orbits regardless of $e$, for mass fallback from a bound orbit (Section~\ref{sec:single-passage}), the COM displacement shortens the typical fallback timescale and sharpens the $\dot M$ curve. Figure~\ref{fig:tfallback_mbh} displays the timescale of the mass fallback process predicted with the shifted energy distribution (Equation~\ref{eq:dmde}) for different $M_\bullet$ and $P$. Observationally, this squeezing is prominent for rpTDEs with orbital periods $\lesssim$1\,yr: for example, the exceptionally fast-evolving flares observed in ASASSN-14ko are consistent with the squeezed mass fallback from a bound orbit of $\sim$100\,day period \citep{liu23}.

Nevertheless, this classic semi-analytic prescription, originally proposed for the full disruption scenario, ignores the gravitational perturbation from a surviving stellar core. In a partial disruption, the core introduces a time-dependent gravitational potential, which modifies the energy distribution from Keplerian at late times, ultimately invalidating the energy-period relation used to scale the $\dot M$ decline \citep{coughlin19}. 
Modern Lagrangian hydrodynamics codes \citep[e.g.,][]{miles20,nixon21,bandopadhyay26} have enabled direct measurement of the rate at which particles return to the MBH, and offer a robust framework for modeling the fallback dynamics of rpTDEs: not only following a single tidal encounter, but with the potential to extend to the secular evolution across multiple pericenter passages, as we will detail in Section~\ref{sec:multi-passage}.

\section{Evolution of fallback history and remnant structure -- dependence on stellar types}
\label{sec:multi-passage}


Simulating the hydrodynamical evolution of rpTDEs over long timescales is notoriously expensive, a bottleneck driven by the extreme dynamic range needed to track both a compact stellar core and diffuse tidal debris across vast, highly eccentric orbits. Modern Lagrangian methods using smoothed particle hydrodynamics (SPH) codes \citep[e.g., {\sc phantom};][]{price18} have naturally become the standard workhorse for tracking global, multi-orbit evolution. Nevertheless, adaptive-mesh refinement (AMR) codes \citep[e.g., {\sc flash};][]{fryxell00} remain indispensable with their exceptional shock-capturing capabilities \citep{lodato20}: in localized, zoom-in simulations of the star, they most accurately characterize the star's dynamical deformation against the strongest tidal compression and distortion. Below we review both numerical approaches, and compare their predictions for the long-term evolution of the star and general trends in the fallback rate onto the MBH. 

We note that going from the predicted fallback rates to an observed luminosity involves several genuinely open questions. For example, the debris returns on highly eccentric orbits, and needs to circularize into a disk by shedding energy and angular momentum, likely facilitated by self-intersection shocks. The circularization efficiency and timescale are poorly constrained from simulations, which show a wide range of outcomes depending on the BH mass, spin, and pericenter distance. Additionally, the efficiency parameter $\eta$ introduced in the relationship $L=\eta \dot{M} c^2$ is also not a constant. At early times, the fallback rates are often highly super-Eddington, pushing the flow into an advection-dominated, wind-launching regime rather than a standard thin disk (e.g., \citealp{coughlin14,metzger16}), and $\eta$ evolves as the fallback rate drops. Much of the optical/UV emission in observed TDEs appears to come from reprocessing in an optically thick wind or the extended circularizing debris, rather than escaping directly from the inner disk \citep{arcavi14,holoien16,dai18}, thus decoupling the shape and timescale of the observed light curve from the underlying accretion physics.

\subsection{A comprehensive Lagrangian view}

Early Lagrangian approaches historically struggled with resolution constraints when tracking extended debris streams over highly eccentric orbits. Initial multi-orbit studies circumvented this by focusing on less computationally demanding configurations, such as inflated stellar collision remnants \citep{antonini11} or intermediate-mass BH systems \citep{godet14,kiroglu23}. Crucially, these works bypassed the empty-space integration bottleneck by halting the hydrodynamics once the star retreated sufficiently from pericenter and analytically leapfrogged the bound core along its Keplerian trajectory for subsequent encounters.

\begin{figure}
	\centering
    \includegraphics[width=0.9\textwidth]{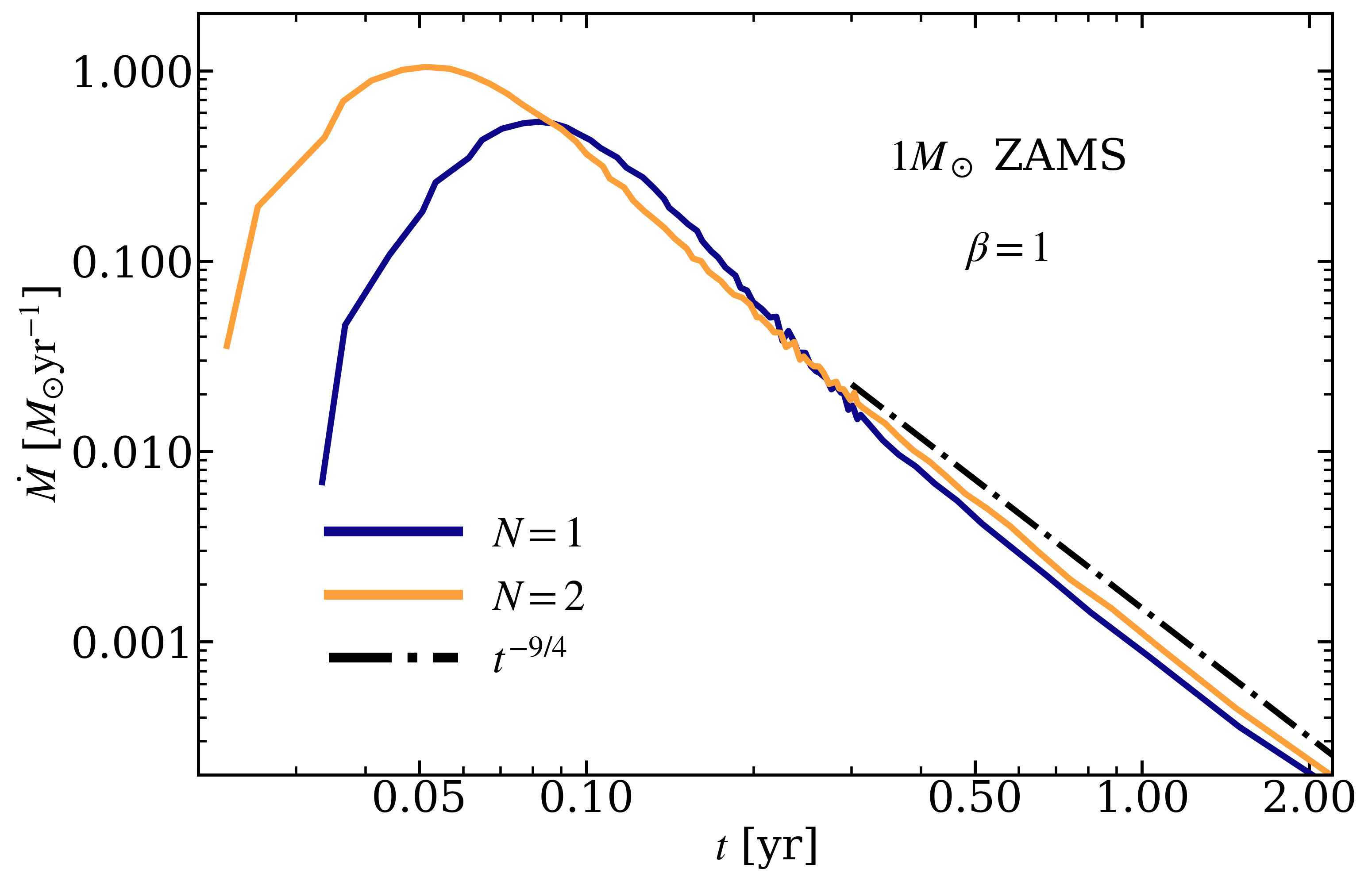}
    \includegraphics[width=0.9\textwidth]{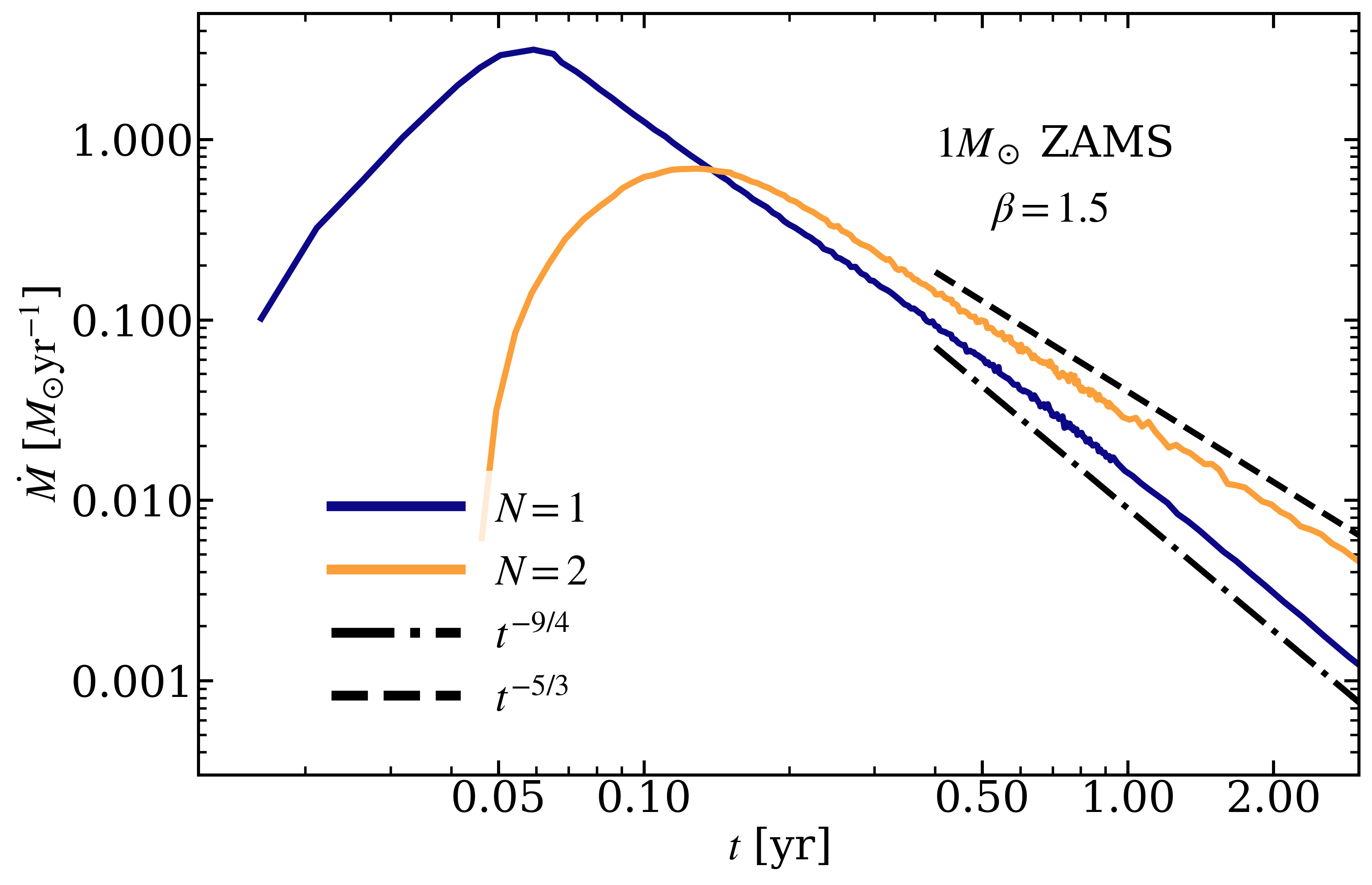}
    \caption{\hspace*{0.2cm}Top panel: Fallback rates for the first two encounters of a $1 M_{\odot}$ ZAMS star on a $\beta=1$ orbit. The amount of mass stripped increases from $N=1$ to $N=2$, leading to a brighter second peak. Bottom panel: Fallback rates for the $1M_\odot$ ZAMS star on a $\beta=1.5$ orbit around a $10^6M_\odot$ MBH. The star loses a significant fraction of its mass on its first pericenter passage ($\beta_{\rm c}$ for complete disruption being $\sim 1.8$), but yields a partial disruption, as indicated by the $\propto t^{-9/4}$ scaling of the fallback rate at late times. It gets completely destroyed on its second encounter (as indicated by the $\propto t^{-5/3}$ scaling), and yields a dimmer second peak. Figure adapted from \citealp{bandopadhyay24}.}
    \label{fig:fbr-1msun-beta1_1p5}
\end{figure}

\begin{figure*}
    \centering
    \includegraphics[height=6cm,width=0.8\textwidth]{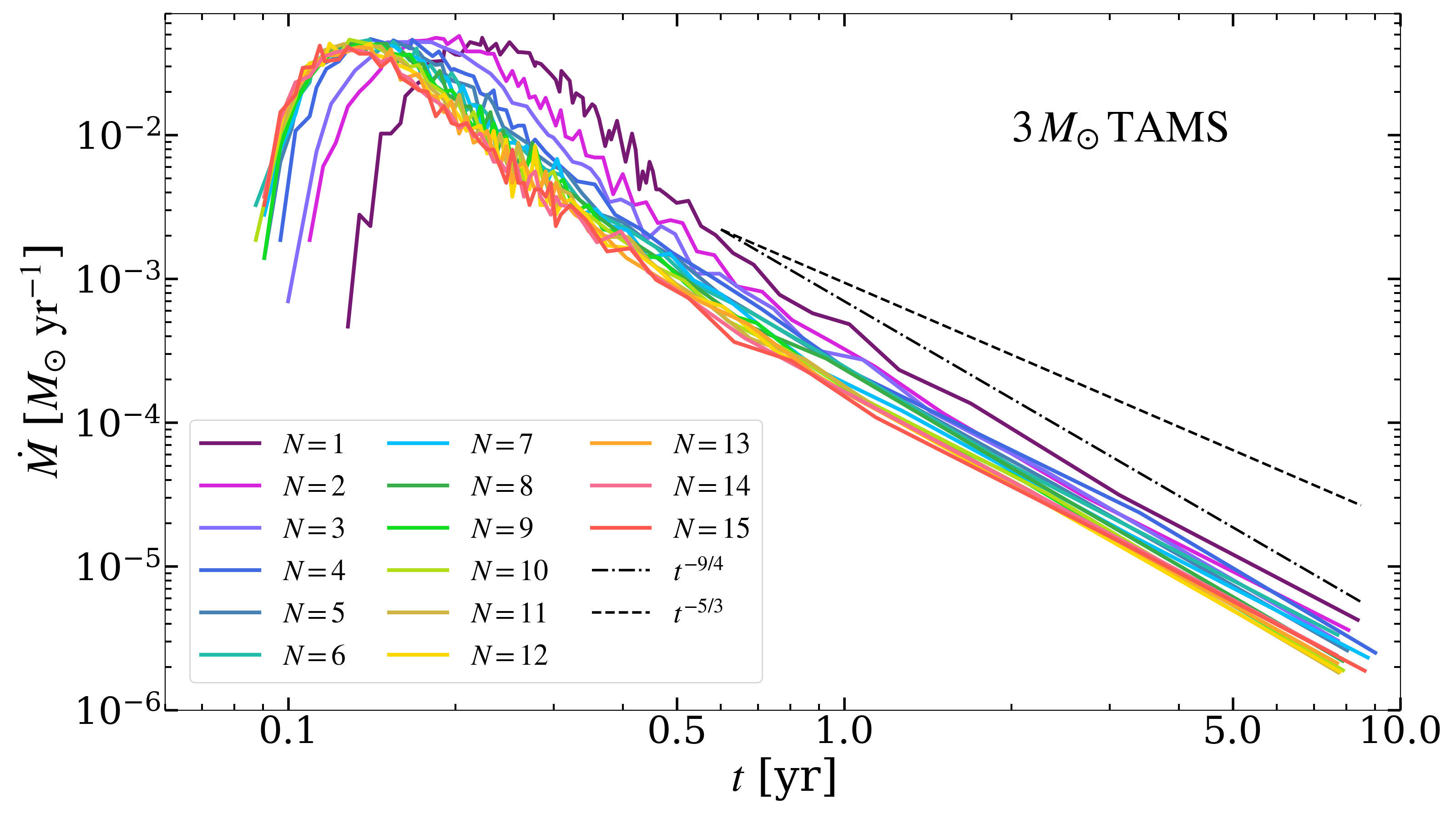} \\
    \includegraphics[height=6cm,width=0.8\textwidth]{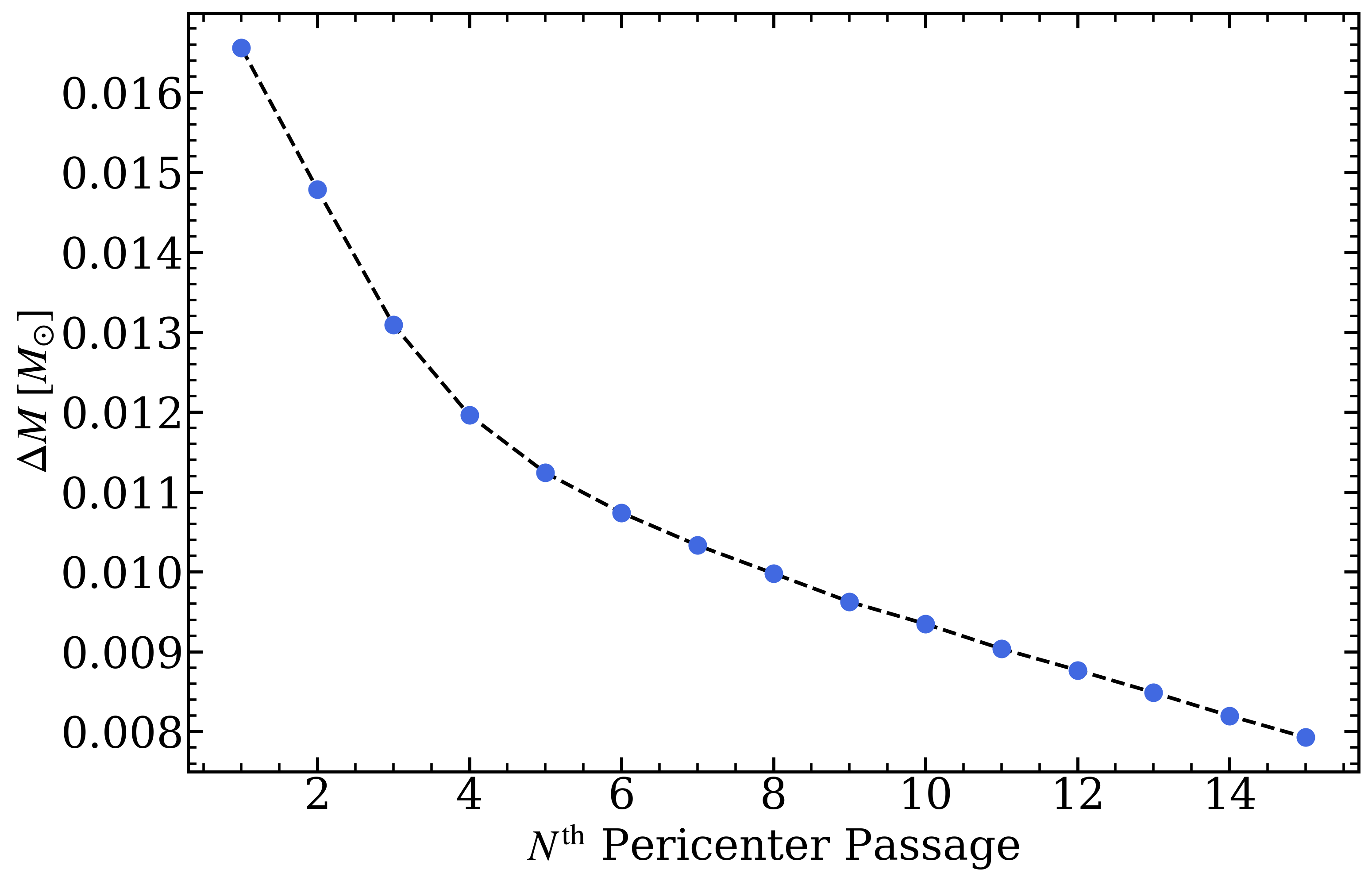} \\
    \includegraphics[height=6cm,width=0.8\textwidth]{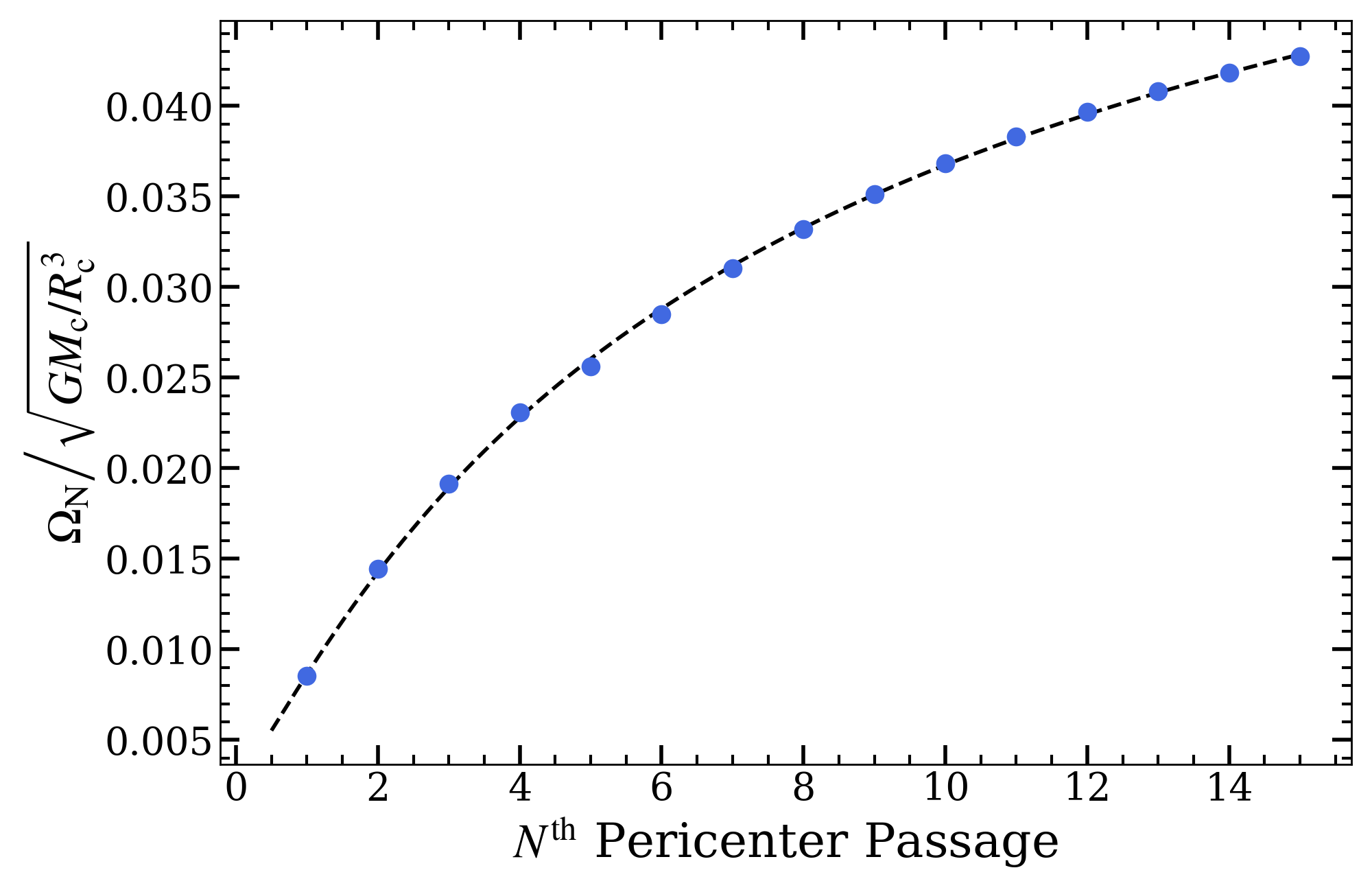}
    \caption{\hspace*{0.2cm} Results from the SPH simulation of a $3M_\odot$ TAMS star on a $\beta=1$ orbit around a $10^6M_\odot$ MBH. Top panel: Fallback rates for the first fifteen pericenter passages. The peak of the fallback rates remains relatively constant across all fifteen encounters, whereas the peak timescale $t_{\rm peak}$ progressively shifts towards earlier times. Middle panel: The amount of mass stripped $\Delta M$ per orbit for the same star and orbit. Bottom panel: The angular velocity imparted to the core as a function of the number of pericenter passages, normalized by its break-up angular velocity $(G M_{\rm c}/R_{\rm c}^3)^{1/2}$. Figure adapted from \citealp{bandopadhyay24}.}
    \label{fig:3msun-hydro}
\end{figure*}

Modern computing has since leveraged this exact same algorithmic foundation to seamlessly simulate multiple, consecutive partial disruptions of standard main-sequence stars around true MBHs. \cite{bandopadhyay24} used the SPH code {\sc phantom} to study the repeated tidal stripping of stars evolved using {\sc mesa}, with masses ranging from $\sim 1-3M_\odot$, at different ages of their main sequence evolution, around a $10^6M_\odot$ MBH. The star's COM was placed in a parabolic orbit with $\beta < \beta_{\rm c}$ (where $\beta_{\rm c}$ is the critical impact parameter predicted using the MG model; see Figure 4 of \citealp{bandopadhyay24b}). To study the second and subsequent encounters, once the remnant stellar core had receded to a distance $\gtrsim 15 r_{\rm t}$ from the BH, it was transported back to its original orbitalposition. 
The fallback rates (Figures \ref{fig:fbr-1msun-beta1_1p5}-\ref{fig:3msun-hydro}) were measured directly by tracking the rate of return of particles to the accretion radius of the MBH. 

The simulations reveal distinct behavior for stars of different masses and/or evolutionary stages.
The top panel of Figure \ref{fig:fbr-1msun-beta1_1p5} shows the fallback rates for a $1M_\odot$ zero-age main-sequence (ZAMS) star on a $\beta=1$ orbit, demonstrating that it undergoes increasing mass loss per passage to produce progressively brighter flares. Conversely, for a deeper initial encounter ($\beta=1.5$, bottom panel), the star loses $>$50\% of the mass during its first passage. The surviving core is then completely destroyed on its second encounter, yielding a dimmer secondary peak. This declining two-flare evolution perfectly matches the observed trend in the rpTDE candidate AT\,2022dbl, which has exhibited only two flares, with the second being dimmer.

In stark contrast, a high-mass, evolved star having a centrally concentrated core and a diffuse envelope loses mass mostly from its envelope, while the core remains largely unaffected. The top panel of Figure~\ref{fig:3msun-hydro} shows the fallback rates for the first 15 pericenter passages of a $3M_\odot$ TAMS star on a $\beta=1$ orbit, demonstrating that the peak of the fallback rate remains almost constant across these 15 encounters. The star loses a very small fraction of its mass ($\Delta M <0.01 M_\star$) per orbit, and $\Delta M$ shows a declining trend with an increase in the number of pericenter passages (Figure~\ref{fig:3msun-hydro}, middle panel). However, the tidal interaction with the BH spins up the stellar core, shifting the peak timescale to earlier times; the bottom panel of Figure \ref{fig:3msun-hydro} shows the angular velocity imparted to the core during the first 15 pericenter passages. In combination, $\dot{M}_{\rm peak}\sim \Delta M/t_{\rm peak}$ remains roughly constant across 15 encounters.
This trend in $\dot{M}_{\rm peak}$ is in good agreement with the light curve of the observed candidate ASASSN-14ko, which has exhibited $\gtrsim30$ flares with roughly constant peak amplitude.

These results show that low mass and less evolved stars are likely to lose increasing amounts of mass per orbit, and give rise to a few progressively brightening flares. On the other hand, high mass and evolved stars are highly centrally concentrated, and relatively unaffected when their outer layers are stripped due to the tidal interaction. These can survive $\mathcal{O}(10^2)$ mass stripping encounters, giving rise to transients such as ASASSN-14ko.

\subsection{A zoom-in Eulerian view}

To efficiently capture the precise internal pressure gradients and non-linear shocks of tidal distortion, Eulerian AMR simulations are usually strictly anchored in the rest frame of the target object. This ``zoom-in'' architecture, which utilizes specialized gravity solvers that isolate the fluid's self-potential from the rapidly evolving external tidal field, was first leveraged in the {\sc flash} code to study giant planets undergoing repeated grazing encounters \citep{guillochon11}. When extending this Eulerian framework to stars orbiting MBHs, the extreme disparity between the stellar dynamical timescales (hours for a main-sequence star and days for a giant star) and the extended orbital period (months to years) made fully coupled high-resolution multidimensional hydrodynamics prohibitive.

\begin{figure}
    \centering
    \includegraphics[width=\linewidth]{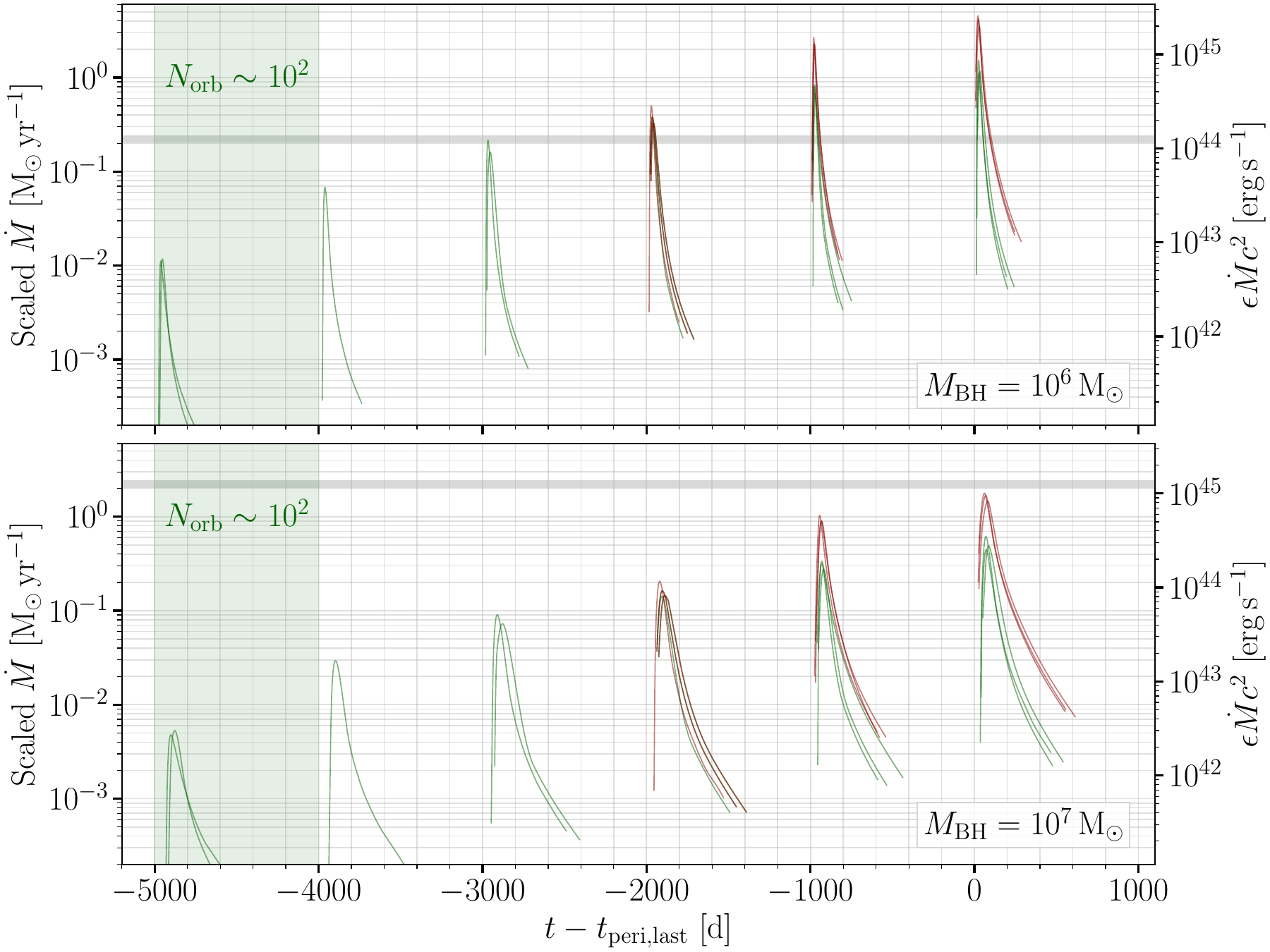}
    \caption{An illustration of mass fallback rates $\dot M$ for the Sun-like star model \citep{liu25} with two different initial $\beta_\mathrm{init}$=0.6 (green) and 1.0 (red) and two different MBH masses. Since $\dot M$ cannot be directly calculated in this zoom-in simulation, for each passage, the fallback curves from stellar models in the STARS library \citep{law-smith20} with density structures most similar to those of the snapshot in the zoom-in simulation are displayed, rescaled to match the $\Delta M$. The Eddington luminosity is marked as the gray bar (assuming $\epsilon = 10^{-2}$). Limited by the grid resolution, this AMR model overestimates the tidal dissipation during the first $\beta_\mathrm{init}=0.6$ passage -- before the star inflates to produce a flare as bright as the second one, $\sim$$10^2$ encounters are needed, producing numerous weak flares (in the green shaded region).
    Adapted from \cite{liu25}.}
    \label{fig:fallbackrates-amr}
\end{figure}

Recently, the field has pushed the boundaries of these zoom-in Eulerian framework to simulate multiple consecutive partial disruptions for Sun-like stars. By limiting the computational domain to 100\,$R_\odot$ box, which prioritizes the stellar interior while ignoring the extended debris tails, \cite{liu25} managed to directly track the internal hydrodynamics of a Sun-like star across several highly eccentric orbits ($e=0.8$--0.9) with {\sc flash}. The evolution of the peak $\dot M$ is broadly consistent with the prediction from SPH simulations \citep{bandopadhyay24}: a Sun-like star loses progressively more mass in subsequent encounters (Figure 2 in \citealp{liu25}), resulting in higher peak $\dot M$ (Figure~\ref{fig:fallbackrates-amr}). This runaway behavior inevitably leads to a full disruption.

AMR simulations predict a quantitatively faster rise in both $\Delta M$ and the peak $\dot M$ across multiple passages for a Sun-like star. One limitation in the current AMR simulations is the insufficient resolution to capture the weak tidal oscillation, particularly when $\beta\simeq0.5$. Tidal dissipation can be overestimated in the first few passages, before the star expands sufficiently that the typical tidal-oscillation scale is resolved by the finest grid, which could take hundreds or even thousands of orbits for a low initial $\beta$ \citep{liu25}. 
Consequently, current AMR models are more appropriate to simulate deep tidal encounters ($\beta\gtrsim1$). 

Ultimately, building a robust theory of rpTDEs requires synthesizing the outcomes of these complementary frameworks. It is critical that we cross-validate the global, multi-orbit tracking capabilities of Lagrangian methods against the localized, shock-capturing accuracy of Eulerian grids. This rigorous comparison is the only way to ensure that our predicted boundaries between diminishing and runaway outburst evolution are physical rather than numerical, thereby validating our ability to infer internal stellar structure directly from rpTDE observables.

\section{Stability and long-term observables -- the secular approaches}
\label{sec:long-term-stability}

The long-term stability and observable evolution of rpTDEs are governed by a complex interplay between stellar structural changes and orbital dynamics.
Because tidal forces scale as the inverse cube of the distance, even subtle variations in the star's radius and density profile dramatically impact the mass stripped during subsequent passages (Section~\ref{sec:multi-passage}). Simultaneously, the orbit itself evolves: asymmetric mass loss and/or delayed core reformation can impart (potentially unbinding) positive energy kicks, whereas hydrodynamical drags from an accretion disk can tighten the system (see Section~\ref{sec:interactions}). Together, these coupled mechanisms dictate long-term observables, including the number of flares and their evolutionary trends, which make them unique probes of the stellar properties and orbital parameters.

Tracking the coupled structural and orbital evolution of stars undergoing repeated tidal disruptions via full hydrodynamical simulations remains computationally prohibitive. Fortunately, while the extent of mass stripping and subsequent structural reformation depend crucially on both the pericenter distance and the internal stellar structure (Sections~\ref{sec:single-passage} and \ref{sec:multi-passage}), the approximate conservation of orbital angular momentum during each encounter keeps the pericenter distance largely constant. This stability allows us to safely decouple the problem, treating structural and orbital evolution as independent processes. In this section, we discuss the structural evolution and the resulting long-term observables; then in Section~\ref{sec:interactions}, we continue the discussion of orbital evolution due to various forms of interactions.

\subsection{Adiabatic approximation}

A star's post-disruption reformation is driven by its structural adaptation to mass stripping (to recover hydrostatic equilibrium) and its response to external energy injection (from tidal dissipation and spin-up). 
Because rpTDE studies primarily focus on relatively deep encounters ($\beta\gtrsim0.5$), a classic assumption is that the response to adiabatic mass loss dominates the star's reformation.
Conversely, for stellar populations undergoing distant encounters ($\beta\lesssim0.5$), mass loss is minimal and tidal inflation dominates the evolution \citep{yao25}, provided the heating timescale is shorter than the nuclear-burning timescale.

Focusing on rpTDEs, under the adiabatic approximation, a star efficiently recovers hydrostatic equilibrium within an orbital period.
Therefore, its structural evolution can be simulated iteratively: (1) determine $\beta$ using the star's current mass and radius at a given pericenter distance $r_{\rm p}$; (2) map the stellar structure and $\beta$ onto the corresponding mass loss (Section~\ref{sec:single-passage}); (3) update the stellar parameters using empirical mass-radius relations \citep[e.g.,][]{macleod13, liu23} or by solving hydrostatic equilibrium equations \citep[e.g.,][]{dai13}. 

The adiabatic approximation offers a powerful heuristic tool for understanding the long-term outburst energy evolution of rpTDEs across diverse stellar populations.
Fully convective, low-mass main-sequence stars ($M_\star \ll M_\odot$), characterized by a polytrope with $n=1.5$, exhibit a negative mass--radius relation ($R_\star\propto M_\star^{-1/3}$). This will inevitably trigger runaway mass loss over multiple pericenter passages, producing increasingly energetic outbursts.
Conversely, more massive main-sequence stars feature a deep radiative zone with a steep, positive entropy gradient. This translates to a positive mass--radius relation \citep{dai13}, rendering the star more stable against successive disruptions and resulting in progressively diminishing mass-loss rates. 

To analyze the survivability of evolved stars, \cite{macleod13} considered a nested polytrope with a fully convective envelope ($n=1.5$) and a point-mass core. Here, the mass--radius scaling follows $R_\star\propto M_\star^{\xi_\mathrm{ad}}$, with the exponent $\xi_\mathrm{ad}$ approximated by \cite{hjellming1987} as
\begin{equation}
    \xi_\mathrm{ad} \simeq \frac{1}{3-n}\left(1-n+\frac{m_\mathrm{c}}{M_\star - m_\mathrm{c}}\right),
\end{equation}
and $m_\mathrm{c}$ is the core mass. This captures a non-monotonic structural evolution: as the envelope is successively peeled and the core mass fraction ($m_\mathrm{c}/M_\star$) grows, $R_\star$ initially expands adiabatically before shrinking under the core's gravitational dominance. Qualitatively, this trend agrees with their {\sc mesa} simulations, which continuously calculate the structural adjustment of the mass-losing giant across multiple orbits \citep{macleod13}. This concentrated architecture renders the remnant highly sustainable, causing the mass loss per passage to eventually decrease following an initial rise and a long plateau.

The adiabatic approximation ignores several physical processes in the post-disruption evolution, the most prominent one being the excitation of the dynamical tides that might accumulate over multiple passages and modify the mass loss onset \citep{Yu2026}. Other effects include the spin-up of the stellar core, chemical mixing, re-accretion of material onto the surviving star, and the subsequent radiative cooling, all of which will impact the long-term evolution of the stellar structure, and hence the mass-radius relation \citep{Sharma2024, Bush2025}.

Despite the assumptions made in the approximation, this iterative approach provides incredible insights into the diversity of the outburst energy evolution trends in rpTDEs.
\cite{liu23} used this framework to demonstrate that the $\ge$30 flares with nearly constant amplitude in ASASSN-14ko could be reconciled only with an evolved star progenitor, as is later confirmed by the hydrodynamical simulations of \cite{bandopadhyay24} (see Section~\ref{sec:multi-passage} and Figure~\ref{fig:3msun-hydro}). Simultaneously, the exponentially increasing outburst energy in AT\,2023uqm \citep{wang25} is consistent with the repeated disruption of a low-mass star.

\subsection{Tidal heating} \label{sec:tidal-heating}

Recent works have been incorporating tidal heating to complement the adiabatic mass loss approximation. \cite{yao25} explored the evolution of stellar populations from originally distant orbits ($\beta\lesssim0.5$).
If the damping time of the tidally excited oscillations is much shorter than the orbital period \citep[e.g., due to efficient non-linear mode coupling and dissipation;][]{kumar96}, the star can still be modeled in hydrostatic equilibrium. Following the formalism generalized from \cite{press77}, the amount of tidal heating per encounter is
\begin{equation}
    \delta E_\mathrm{tides}\simeq \frac{GM_\star^2}{R_\star}\beta^6T(\beta),
\end{equation}
where the actual form of $T(\beta)$ depends on the stellar structure and rotation. Drawing on the dynamical tide framework for rotating stars \citep{lai97}, \cite{yao25} calibrated a steep scaling equivalent to $f(\beta)=\beta^6T(\beta)\propto \beta^{15}$ specifically for Sun-like stars approaching the onset of mass transfer. Integrating the tidal heating rate into the stellar structural evolution using {\sc mesa}, \cite{yao25} demonstrated that tidal heating could efficiently inflate a Sun-like star on a $\beta<0.5$ orbit to the onset of mass transfer. Even if the mass transfer starts off as stable, such that the radius for the Sun-like star shrinks initially, the stellar evolution ultimately culminates in a structural inversion as the mass loss proceeds. The star begins to intrinsically expand once again, driving a sharp, runaway acceleration in the mass loss rate. 

For deeper encounters with an initial $\beta\gtrsim0.5$, for which impulsive mass stripping begins at the very first pericenter passage, \cite{bandopadhyay25} developed a two-step process to model a star's response by perturbing a 1D adiabatic mass loss model: (1) The post-mass-loss star is treated as a spherically symmetric object undergoing pressure deconfinement. It is initially allowed to re-adjust to a new equilibrium by reducing the pressure at the stellar surface through a sequence of quasi-steady states, such that the star always retains hydrostatic balance; (2) The time dependent oscillations of the core, which are excited as a consequence of the
velocity associated with the outward expansion of the surface, can be quantitatively analyzed using the eigenmodes of the asymptotic background state from step (1).

\begin{figure}
\centering
    \includegraphics[width=0.9\textwidth]{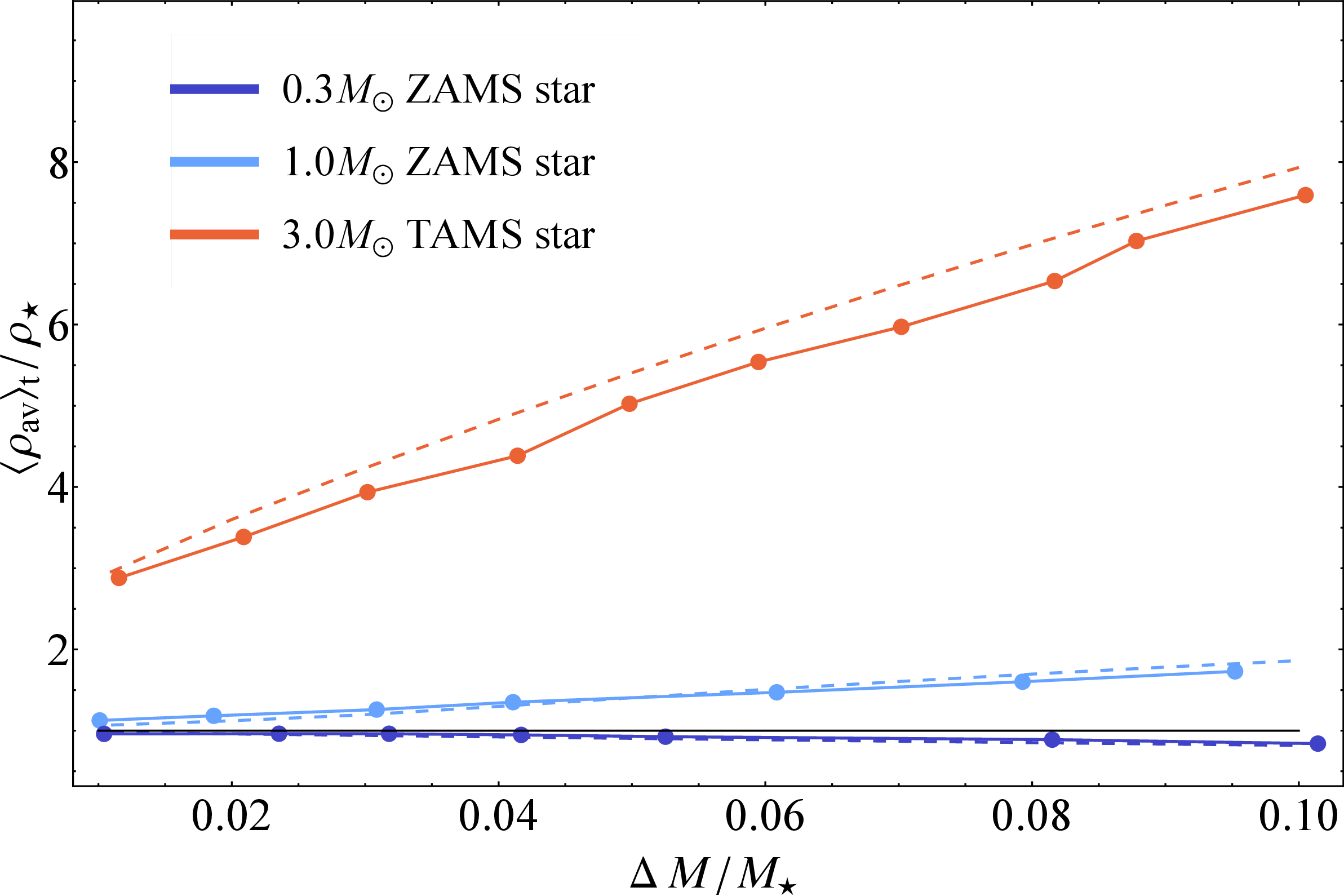}
    \caption{\hspace*{0.2cm}A comparison of $\langle \rho_{\rm av} \rangle_{\rm t}/\rho_\star$ as predicted by the model (dashed lines) against results of $3$D hydrodynamical simulations of TDEs (solid lines), for the three stellar types shown in the legend. The black solid line demarcates the line where $\langle \rho_{\rm av} \rangle_{\rm t} = \rho_\star$, i.e., where the star undergoes no change in its average density. The average density of low mass stars, like the $0.3M_\odot$ ZAMS star, progressively declines in response to increasing amounts of mass lost, whereas that of the $1M_\odot$ ZAMS and the $3M_\odot$ TAMS star increases, with a more pronounced change seen for the higher mass and evolved star (adapted from \citealp{bandopadhyay25}).} \label{fig:phantom_densities}
\end{figure}

With this approach, \cite{bandopadhyay25} showed that the long-term mass-transfer stability and structural evolution for different stellar types broadly agree with the outcomes from fully adiabatic models.
Low mass stars ($M_\star \lesssim 1M_\odot$) undergo a decrease in their average density upon mass loss, and are thus prone to runaway mass transfer. In contrast, Sun-like and higher mass stars, particularly at their evolved stages, exhibit an increase in their average density, making them increasingly stable against further mass transfer. Figure \ref{fig:phantom_densities} shows the new average density of a star, normalized by the original average density, for a $1-10\%$ mass loss, for a range of stellar types, as predicted by the model (dashed lines), and as obtained from the {\sc phantom} simulations described in Section \ref{sec:multi-passage}. High mass stars with $M_\star \gtrsim 1.5 M_\odot$ (an example of which is the $3M_\odot$ TAMS star; see also Figure 5 in \citealp{bandopadhyay25} for examples of other stars) exhibit the maximum increase in average density (a factor of $4-8$ times the original value) for a given mass loss, thus making these stars most likely candidates for giving rise to transients that exhibit many recurring flares. 

\begin{figure}
\centering
    \includegraphics[width=0.9\textwidth]{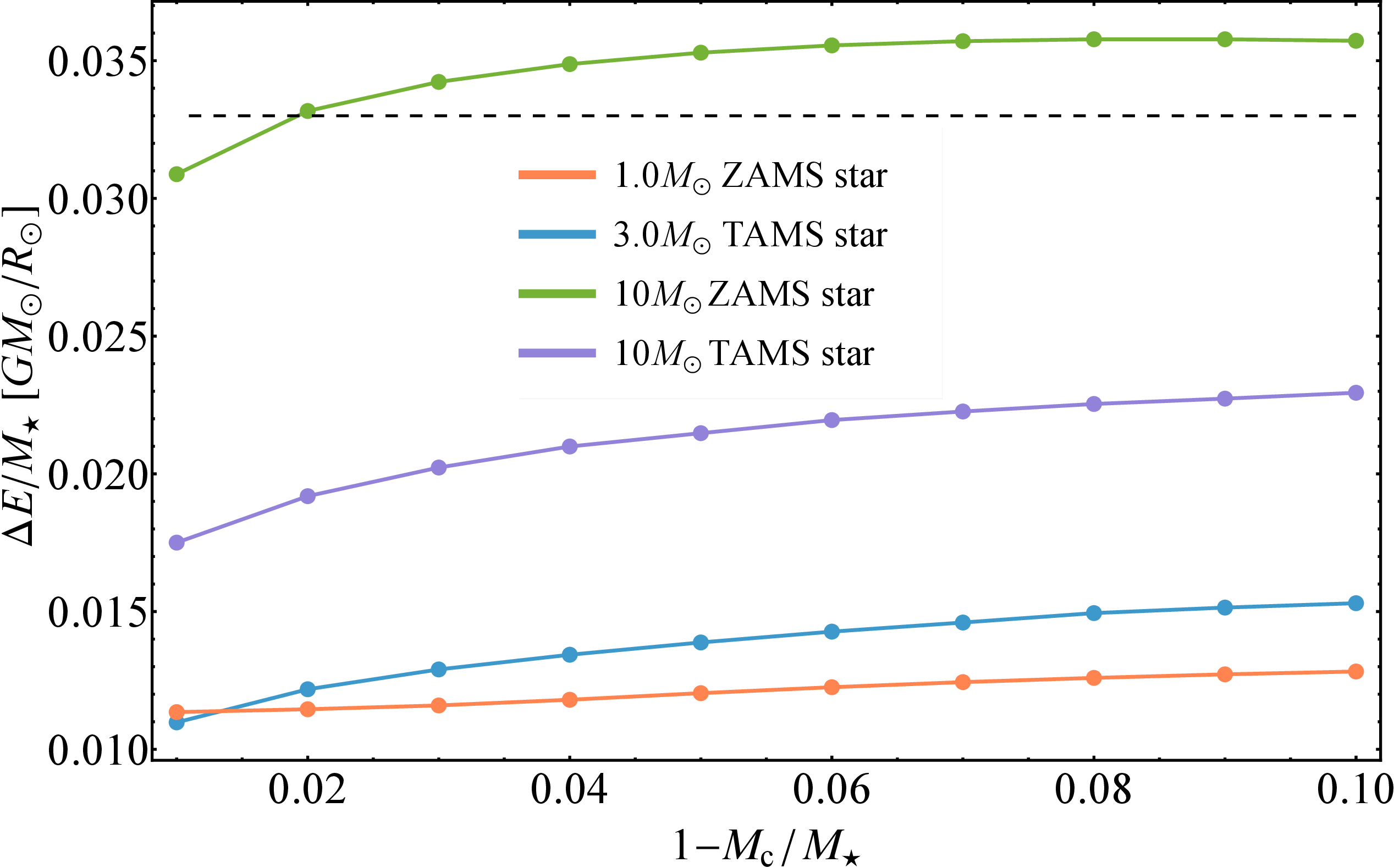}
    \caption{\hspace*{0.2cm} The per-orbit change in the specific energy of the core (in solar units, $GM_\odot/R_\odot)$ as a function of the cumulative amount of mass lost, for stars losing $1\%$ of their original mass on each encounter. The black dashed line shows the per orbit change in energy required to yield a period derivative $\dot{P} = -0.001$, on a $114$ day orbit around a $10^6M_\odot$ MBH (adapted from \citealp{bandopadhyay25}).} \label{fig:deltae-per-orbit}
\end{figure}

The consistency with the adiabatic outcomes can be understood by investigating the energy budget following the mass loss. \cite{bandopadhyay25} showed that the energy of the surviving core is primarily determined by the difference between the binding energy of the star prior to mass loss and that of the surviving core. The kinetic energy associated with the oscillatory modes of the star, which is ultimately dissipated as heat, is substantially smaller than the change in the internal energy, the gravitational energy, and the sum of the two, and is therefore effectively irrelevant as concerns the post-mass-loss stellar structure. This implies that runaway tidal heating is not an issue over tens to hundreds (depending on the amount of mass lost) repeated encounters. 
 
Treating the binding energy of the envelope as an additional sink for the orbital energy allows for calculation of the secular evolution of the orbit due to its dissipation. \cite{bandopadhyay25} calculated the per-orbit change in the specific energy using this approach -- assuming that the energy required to remove the envelope comes at the expense of the orbital energy -- and compared it to the change in specific energy required to yield the observed period derivative of ASASSN-14ko ($\dot{P}=-0.0026$ for $P=114$\,days). 

Figure \ref{fig:deltae-per-orbit} shows the change in the specific energy $\Delta \epsilon = \Delta E / M_\star$ of a star losing $1\%$ of its original mass per-orbit, as a function of the total amount of mass lost. For a $10^6M_\odot$ MBH and a $114$-day orbital period, a period derivative $\dot{P}=-0.001$ requires a change in specific energy $\Delta \epsilon = 0.03 GM_\odot/R_\odot$, which can be achieved by a high mass star losing $\gtrsim1\%$ of its mass per orbit. 
For a higher-mass MBH, however, the required change in specific energy increases ($\Delta \epsilon \propto M_\bullet$), requiring a higher fractional mass loss per orbit to achieve the same amplitude of $\dot P$. As ASASSN-14ko is hosted by a much more massive MBH ($M_\bullet=10^{7.9}\,M_\odot$), this energy sink is unlikely to dominate its orbital evolution, suggesting the need to consider additional sources of dissipation, such as hydrodynamical drag as a star interacts with an accretion disk \citep{linial24}.

We conclude this section with the known limitations of the secular approach, which stand out in deep tidal encounters where hydrostatic approximation breaks down after a dramatic mass loss and tidal distortion. Strong tidal oscillations excited in these encounters may not be fully damped within an orbital period, which can be chaotically driven to even larger amplitudes \citep[e.g.,][]{mardling95a, mardling95b}. Additionally, precise spatial and temporal deposition of tidal energy for different stellar models and/or evolutionary phases remains uncertain, as it depends on the complex, non-linear hydrodynamics of internal wave dissipation, the outcomes of which have not yet quantitatively converged between SPH-based and AMR-based codes \citep{bandopadhyay24, liu25}.
Fully coupled, multi-dimensional hydrodynamical simulations are still required to self-consistently capture how tidal heating dynamically reshapes the stellar interior in response to repeated, impulsive encounters.

\section{Stream-disk and star-disk interactions}
\label{sec:interactions}

\begin{figure}[h]
   \centering
   \includegraphics[width=\textwidth]{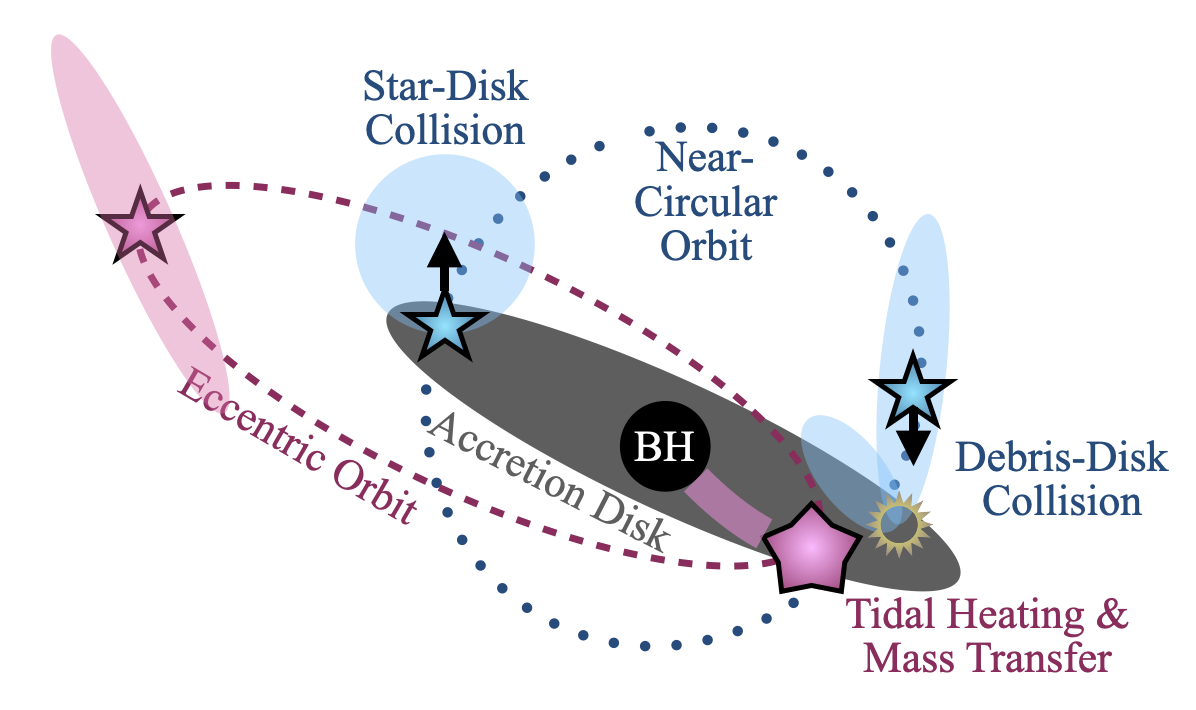} 
   \caption{An schematic diagram (not to scale) showing the similar physical processes shared between stars on shorter orbital period mildly-eccentric orbits and longer orbital period highly-eccentric orbits around an MBH, interacting with an accretion disk. In this picture, repeating transient in the orbiter model can encounter and shock materials in the accretion disk every orbit; additional observational signatures can be powered both by shocked disk materials and stripped stellar debris.}
   \label{fig:stream}
\end{figure}

Hydrodynamical simulations of repeated stripping show that the tidal encounter itself can explain much of the gross fallback evolution, but once debris from earlier passages circularizes, the subsequent evolution is no longer determined by tides alone. The system then consists of a freshly stripped stream, a surviving stellar remnant, and a residual accretion flow left behind by earlier passages (see Figure \ref{fig:illus} for a schematic illustration). This opens additional channels for dissipation, orbital evolution, and stellar structural change that can feed directly into the observed luminosity, flare morphology, and secular timing evolution. Stream--disk and star--disk interactions are therefore natural ingredients in any long-lived rpTDE, and they provide a useful conceptual bridge between optical/UV rpTDE candidates and the shorter-timescale QPE population. This is illustrated in Figure \ref{fig:stream}.

These interaction channels are not alternatives to the fallback timing argument of Section~\ref{sec:fallback}. That argument fixes when material returns; the processes below determine where its energy is dissipated and how it is radiated, and are invoked to account for flare substructure, lags, color evolution, and secular period drift rather than for the recurrence timescale itself. Indeed, a fallback time that is short compared with the orbital period is a prerequisite for the debris--disk collisions discussed here.

\begin{figure}[h]
   \centering
   \includegraphics[width=\textwidth]{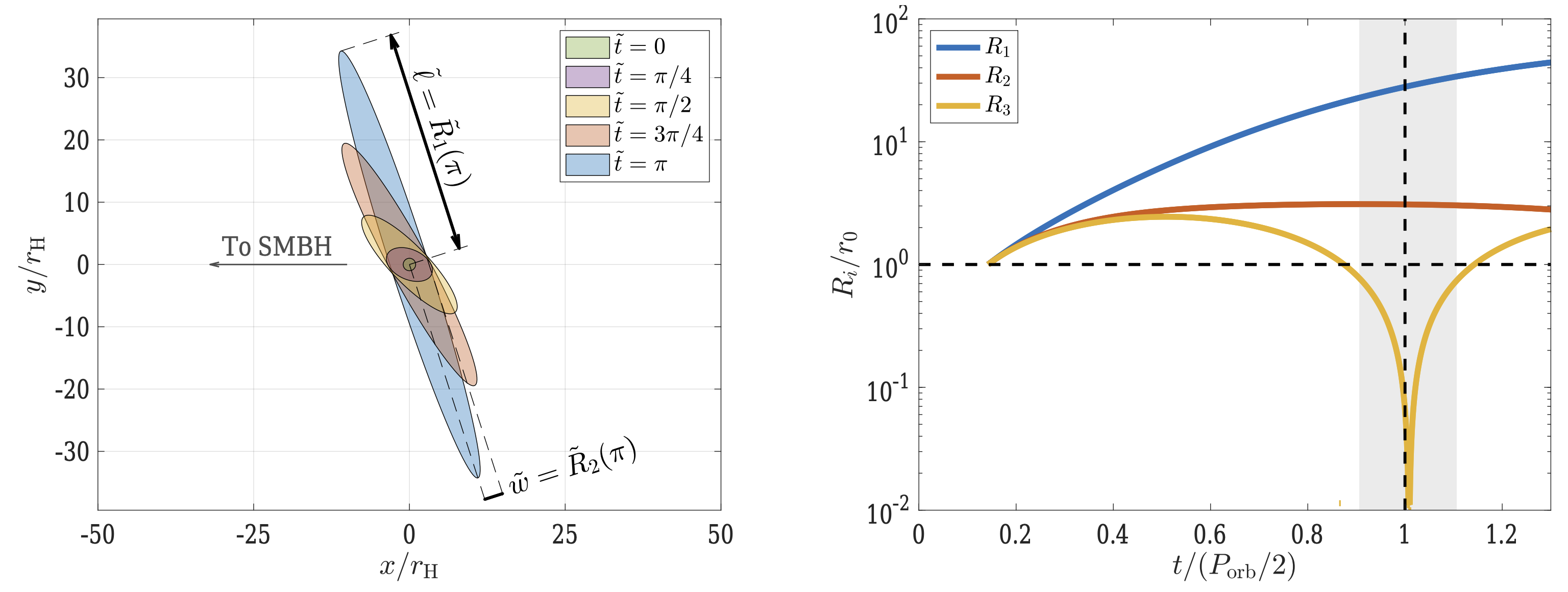} 
   \caption{Debris-stream formation in the QPE stream--disk collision model of \citet{linial25}. Ablated material initially expanding to the Hill sphere is tidally stretched into an elongated stream before its next encounter with the disk; the vertical axis is compressed near the collision phase. While derived for a nearly circular, inclined EMRI, the figure illustrates a qualitative mechanism that may also be relevant to rpTDEs: previously stripped material can acquire a large interaction area and dominate the dissipation in later stream--disk collisions. Reproduced from \citet{linial25}.
}
   \label{fig:stream_linial}
\end{figure}

A particularly useful analogue is the debris-stream/disk picture developed for QPEs by \citet{yao25} and \citet{linial25}. In their models, material ablated from a short-period stellar EMRI expands beyond the Hill sphere, is tidally stretched into an elongated stream, and later collides with the accretion disk. Figure \ref{fig:stream_linial}, adapted from \citet{linial25}, illustrates the key geometric point: even debris that is initially quasi-spherical around the star is sheared by the MBH tide into an extended stream by the next disk encounter, with vertical compression and bounce near the time of impact. Although their calculation assumes a nearly circular, inclined EMRI orbit, whereas rpTDE debris is launched from a highly eccentric pericenter passage, the qualitative lesson is likely more general: previously stripped material can acquire an effective cross-section much larger than the surviving star and can therefore dominate the dissipation when it interacts with residual disk gas. This provides a useful analogy for interpreting stream–disk powered bumps, rebrightenings, or multiple peaks in rpTDE flares, while a quantitative treatment in the eccentric case remains to be developed.

\subsection{Stream-disk collision}

After the first few mass-transfer episodes, the returning debris is unlikely to evolve in isolation. Gas left behind from earlier passages --- whether in the form of a partially circularized disk, an extended inner flow, or slower-moving debris from a previous encounter --- provides a natural target for the newly stripped stream. When the fresh stream plows through this gas, a substantial fraction of its orbital energy can be thermalized before the material reaches the BH, adding a dissipation channel that is distinct from both the initial tidal stripping and the later viscous accretion of fallback material. In this picture, the light curve is regulated not only by how much mass is stripped at pericenter, but also by where that mass first shocks and how efficiently the shock energy is reprocessed into observable radiation.

This interpretation is attractive because it can naturally account for light-curve structure that is difficult to explain with a single smooth fallback episode. In ASASSN-14ko, \citet{huang25} find recurrent early bumps and later rebrightenings in the UV/optical light curves, and interpret them as signatures of returning stream debris interacting with an expanded disk. In AT\,2021aeuk, \citet{sun25} propose that the second major flare was powered when the fallback stream collided with the inner accretion disk, triggering the optical/UV outburst while simultaneously perturbing or partially destroying the X-ray-emitting inner flow. In AT\,2023uqm, \citet{wang25} show that the repeated double-peaked flare morphology may arise either from a double-peaked fallback history or from two distinct dissipation episodes per orbit. 

A useful lesson from the star--disk collision simulations of \citet{yao25} is that, even when the star itself crosses the disk, the dominant emission need not come from the geometric impact of the intact star alone. Instead, stellar debris liberated in earlier passages can subtend a much larger cross-section than the star and power flares through debris--disk circularization shocks. Although the simulation in \citet{yao25} was developed primarily in the QPE context, the physical point is more general: once repeated encounters have built up a gaseous environment around the orbiting object, the observable emission may be set by debris--disk collisions rather than by direct stellar impacts.

For this reason, stream--disk interaction is best viewed not as a small correction to the fallback picture, but as a qualitatively different place where a significant fraction of the luminosity may be released. In a repeating system, newly stripped gas can therefore contribute to the flare twice: first through prompt shock dissipation when it collides with a pre-existing disk or debris reservoir, and later through slower accretion onto the MBH. Distinguishing these two channels observationally is important, because they can produce similar total flare energies while leading to very different substructure, lags, and color evolution.

\subsection{Star-disk collision: drag and mass stripping}

If the surviving stellar core or remnant remains on an orbit that intersects the disk, then each passage through the gaseous flow can alter the system in a cumulative way. The first effect is orbital. \citet{linial24} showed that hydrodynamic drag during repeated star--disk crossings can account for the observed period derivative of ASASSN-14ko, turning the flare timing into a mechanical probe of the local gas distribution. In their model, the observed timing evolution implies a constraint on the disk surface density, $\Sigma_{\rm d}$, near pericenter,
\begin{equation} \label{eq:Sigma_d}
    \frac{\Sigma_{\rm d}(r_{\rm p})}{r_{\rm p}} \approx \frac{M_\star}{3\pi R_\star^2 a}\,\dot{P},
\end{equation}
where $a$ is the stellar semi-major axis and $r_{\rm p}$ the pericenter distance. The corresponding minimum disk mass local to the interaction region is then
\begin{equation}
    M_{\rm d} \sim \pi r_{\rm p}^2 \Sigma_{\rm d},
\end{equation}
which, for ASASSN-14ko-like parameters, is of order a few solar masses. This is important because it suggests that the observed period evolution is difficult to explain without a substantial AGN-like gaseous disk already present (see \citealt{tucker21} for a detailed discussion of the observational characteristics of ASASSN-14ko's host). \citet{linial24} also emphasize that apsidal precession causes the collision radius to vary across a precession cycle, so the observed flare spacing does not need to reflect a single constant orbital decay rate; timing residuals may instead encode the changing collision geometry.

The second effect of repeated disk crossings is on the star itself. The {\sc Athena++} simulations of \citet{yao25} show that repeated impacts shock-heat and inflate the stellar atmosphere, so the amount of mass lost in later collisions can be much larger than in the first encounter. In their calculations, the many-collision regime yields a mass-loss rate per collision ($\sim 10^{-5}-10^{-3} M_\odot$ per collision for a Sun-like star) substantially larger than earlier order-of-magnitude estimates based on a cold, undisturbed stellar envelope. For QPEs whose recurrence time is much shorter (of order hours to days), this result implies that direct star--disk collision models are even more destructive than previously thought, and that the long-term survival time of the orbiting star can be short. It also strengthens the conclusion that the dominant flare power in such systems is likely to come from collisions between previously stripped stellar debris and the disk, rather than from the star shocking the disk by its own surface area alone. In the rpTDE picture, disk collision is likely subdominant in changing the stellar properties and structure due to the lower expected $\dot M_\star$, but instead is more likely to manifest as secular changes in orbital and disk emission properties.  

A third effect is the star's secular structural evolution under tides (see \S \ref{sec:tidal-heating}). \citet{yao26} show that for stars orbiting MBHs, tidal heating can inflate the star and drive Roche-lobe overflow, with the stable mass-transfer rate set primarily by the tidal heating timescale rather than by gravitational-wave inspiral. This is qualitatively different from ordinary compact binaries. The resulting stable mass-transfer rate depends sensitively on the tidal heating prescription and on where the dissipated energy is deposited inside the star; in their {\sc mesa} calculations, mass transfer becomes unstable if the heating increases the convective fraction of the star, but can remain stable if the heating decreases it. This makes clear that drag, stellar inflation, and mass stripping should not be treated as independent corrections to a vacuum rpTDE model. Rather, they are all parts of a coupled problem in which each collision changes the stellar structure and hence the outcome of subsequent collisions. 

It is useful to distinguish this tidal-heating--driven mass-transfer regime from the separate limit in which a star is placed directly onto an orbit with \(1 \lesssim r_{\rm p}/r_{\rm t} \lesssim 2\), i.e., a genuine partial TDE. In that case, the dominant energetics are set by the nonlinear removal of mass from the stellar envelope near pericenter, and the resulting structural and energetic changes of the surviving core can be much larger than the contribution from mode-driven tidal heating. Recent work argues that, in this limit, the final core energy is largely determined by the difference between the binding energies of the original star and the surviving core, so tidal heating is comparatively insignificant for the post-encounter stellar structure \citep{bandopadhyay25}.

Finally, the evolving accretion disk itself introduces an additional layer of time dependence. \citet{mummery26} argue that partial-TDE disks should undergo rapid state transitions once their accretion rate falls to a characteristic Eddington ratio, much as in X-ray binaries. In their framework, the time to reach the hard-state transition scales approximately as
\begin{equation}
    t_{\rm tr} \propto \beta^{9/4},
\end{equation}
and the late-time UV plateau luminosity remains only weakly dependent on the partial nature of the disruption,
\begin{equation}
    L_{\rm plat} \propto M_\bullet^{2/3}\,\beta^{7/40}.
\end{equation}
They further show that a returning remnant colliding with the disk formed in the previous passage can produce short-lived X-ray flares, with energetics set by the kinetic energy deposited into the shocked gas,
\begin{equation}
    E_{\rm kin}=\frac{1}{2}M_{\rm ej}v^2.
\end{equation}
These flares are potentially observable but are expected to be brief. Taken together, the work of \citet{linial24}, \citet{yao25}, \citet{yao26}, and \citet{mummery26} argues that orbital decay, stellar ablation, tidal inflation, and disk state changes must all be treated self-consistently when modeling repeating nuclear transients.

\subsection{Observational signatures and open questions}

The promise of stream--disk and star--disk interaction models is that they connect specific gas-dynamical processes to observables that are already emerging in repeating TDE candidates. The clearest examples include optical precursor emission before the main flare, rebrightenings during the decline, double-peaked outbursts, anti-correlated optical and X-ray behavior, and secular changes in the recurrence period. ASASSN-14ko now shows recurrent early bumps and rebrightenings, and its X-ray behavior evolves inversely to the UV/optical bands in a way suggestive of inner-disk depletion or coronal disruption during the flare cycle \citep[][see Figure \ref{fig:huang23}]{huang25}. AT\,2021aeuk exhibits a strong optical/X-ray anti-correlation during its second flare, with a lag that points to a disturbance propagating from a stream--disk collision site toward the inner X-ray-emitting flow \citep{sun25}. AT\,2023uqm adds another important phenomenological clue: its flare energies increase in a runaway fashion while maintaining a repeated double-peaked morphology, indicating that the system is not simply replaying the same stripping event each orbit but is instead evolving dynamically from cycle to cycle \citep{wang25}.

At the same time, the current interpretations are not unique. Similar light-curve morphologies can arise from stream--stream self-intersection, double-peaked fallback, delayed accretion, or changing disk states. Even when a disk is certainly present, it is not obvious whether the dominant collider is the intact remnant, a tidally inflated outer atmosphere, or debris lost in earlier passages. This ambiguity is especially important because different theoretical papers emphasize different parts of the problem: \citet{linial24} focus on drag and timing, \citet{yao25} on collisional ablation and debris production, \citet{yao26} on tidal-heating-driven structural evolution and stable versus unstable mass transfer, and \citet{mummery26} on the time-dependent radiative evolution of the disk itself. The challenge going forward is therefore not to identify a single favored effect, but to combine these ingredients into a unified picture.

Equally informative are the repeaters showing no structure beyond a standard TDE flare. Their smoothness limits the fraction of flare energy released in a distinct shock, since a collision contributing substantially at an orbital phase separated from the fallback peak would generically produce a precursor, shoulder, or rebrightening. Where no period derivative is measured, this becomes quantitative: the null result converts Equation~(\ref{eq:Sigma_d}) into an upper bound on $\Sigma_{\rm d}(r_{\rm p})$, and hence on the gas encountered near pericenter. Smoothness alone, however, does not exclude an interaction: a collision near pericenter releases its energy at the same phase as the fallback peak, a shock buried beneath an extended reprocessing envelope is smeared out by photon diffusion, and a depleted or low-density disk simply contributes little. Cadence matters too --- the substructure in ASASSN-14ko emerged only from dense multi-cycle monitoring \citep{huang25}, and comparable few-per-cent features would be invisible in most existing light curves. The useful test is therefore whether the substructure tracks gas: the model predicts structured flares in systems with independent evidence for a pre-existing disk, and strengthening structure over successive cycles as debris accumulates. Repeaters that stay smooth and self-similar despite a securely detected disk would be considerably harder to accommodate.

A major open question is whether the same physical framework can connect the months-to-years rpTDEs to the shorter-timescale QPE population. Possibly, long-period, highly eccentric systems produce optical/UV flares through repeated tidal stripping and stream--disk shocks. In some of these cases, these processes may shorten the orbital period of the system. Shorter-period systems can then transition into a regime where mass transfer, debris retention within the Hill sphere, and repeated debris--disk collisions dominate the energy release. 

Another open question is observational: if short-lived X-ray flashes from remnant--disk collisions are real, as suggested by \citet{mummery26}, what cadence and wavelength coverage are required to detect them cleanly? More generally, progress will require models that combine global disk evolution, local radiation-hydrodynamic shock physics, and the secular structural evolution of the surviving star within a single self-consistent framework, together with high-cadence UV, optical, and X-ray monitoring of future repeating events.

\section{Radiation of individual flares \& IMBH-WD rpTDEs}
\label{sec:radiation}

In this section, we connect the dynamics in rpTDEs with the direct observables: the light curve of individual flares. We also review the progress of studies of a special variety: IMBH-WD rpTDEs.

\subsection{From fallback rate to light curve}

So far rpTDEs are found predominantly in optical bands. To model their light curves, we draw on our understanding of the optical light curves of canonical TDEs. For the energy source of the optical peak in canonical TDEs, there are two paradigms: the stream-shock paradigm and the accretion-reprocessing paradigm. The former considers the emission from the stream-stream collisions or the stream-disk collisions as the origin of the optical peak \citep{piran15,shiokawa15,bonnerot17,huang24}: to form an accretion disk, the stellar debris needs to dissipate a total orbital energy of $\Delta E_{\rm cir} \simeq 5\times 10^{51}\,\beta M_{\bullet,6}^{2/3} M_{\star,\odot}^{4/3} R_{\star,\odot}^{-1}\, \mbox{erg}$ in the so-called circularization process. The latter postulates that the optical peak comes from the reprocessing of the high-energy emission from accretion by an optically thick outflow or envelope \citep{strubbe09,metzger16,dai18,thomsen22}, since the early super-Eddington accretion phase tends to power a massive outflow; the stream-stream collision during the circularization phase could also eject some mass \citep[e.g.,][]{lu20}.    

Two publicly available optical light curve fitting tools have emerged in the literature: \texttt{MOSFiT} \citep{guillochon18,mockler19} and \texttt{TiDE} \citep{ksv23}. They are both based on the accretion-reprocessing paradigm.  \texttt{MOSFiT} employs a series of templates of the mass fallback rate curve $\dot{M}(t)$ from hydrodynamic simulations by \cite{guillochon13}. The dependence on system parameters ($M_\star$, $M_\bullet$ and $\beta$) has been empirically fitted and is embedded in those templates. It then simply assumes a constant conversion efficiency to the bolometric luminosity light curve $L(t)= \eta \dot{M}(t) c^2$. Note that $\eta$ is deliberately left as a free parameter, so in principle it gives \texttt{MOSFiT} the freedom to accommodate non-accretion or non-reprocessing source of radiation (e.g., stream-stream collisions) which might correspond to a very low value of $\eta$. To get the photometric light curve, it assumes a black body spectrum radiated from a photosphere whose radius scales as $R_{\rm pho} \propto (L/L_{\rm edd})^l$, where the exponent $l > 0$ is one of those parameters to be determined by fitting the light curve data \citep{mockler19}. This treatment enables the \texttt{MOSFiT} output to match well a largely constant black body temperature typically seen in optical canonical TDEs \citep[e.g.,][]{yao23}.      

\texttt{TiDE} \citep{ksv23} also assumes that disk formation is fast and the viscous accretion time scale is smaller than the fallback time scale of the most bound debris, so that the accretion rate tracks the fallback rate curve. For the early super-Eddington phase, \texttt{TiDE} assumes that the optical emission is dominated by the photosphere of an optically thick disk wind and adopts the model of \cite{strubbe09} to calculate its light curve. Later, the optical and near-UV emission is dominated by the sub-Eddington accretion disk, for which the \cite{lodato11} model is used.   

Now switching to rpTDEs, we have seen in \S \ref{sec:multi-passage} that, compared to the full disruption case, their fallback rate curves peak earlier and decay faster, possibly with a lower peak. Two facts about rpTDEs may facilitate the stream's circularization and speed up the disk formation (see the illustration in Figure \ref{fig:illus}): 1) The apocenter of the debris's orbit is closer to the BH, which would help the stream-stream collision. 2) A residual disk from the previous partial disruption might still exist when the next stream comes in, so the stream-disk collision is inevitable. Moreover, the radial size of the disk is strongly limited to $\approx r_p$ and its spreading is suppressed as the star repeatedly passes by. The compact disk size means a shorter accretion time scale. 

All of these factors suggest that in rpTDEs the accretion should proceed rapidly. Therefore, methods based on rapid-accretion plus outflow reprocessing such as \texttt{MOSFiT} or \texttt{TiDE} should be applicable to individual flares in rpTDEs, though the fallback rate curve input should take the appropriate form (\S \ref{sec:multi-passage}).  

Using the mass-energy distribution from simulations of pTDEs \citep{guillochon13} and placing it onto an eccentric stellar orbit -- that is, shifting the energy of the COM of the star accordingly (see Equation \ref{eq:dmde}) -- one can quickly get the mass fallback rate curve for an rpTDE; this is what \cite{zhong25} did. Then translating it to photometric light curves using the radiation model of \texttt{MOSFiT}, \cite{zhong25} built up a light curve model for rpTDEs. They also take into account the orbital energy change of the remnant star \citep[e.g.,][]{chen24}. 

\begin{figure}[t]
\centering
\includegraphics[width=0.65\linewidth]{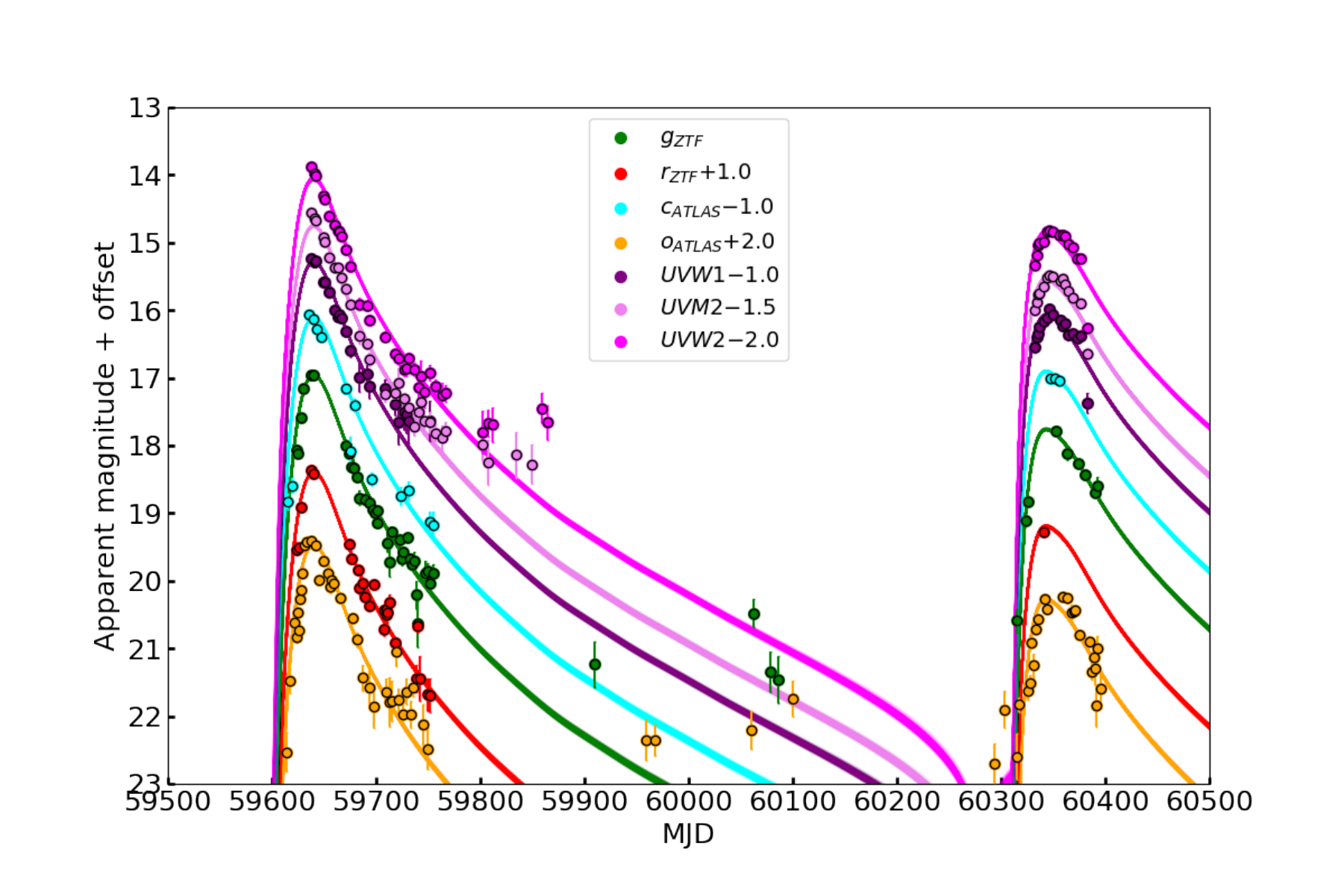}   \includegraphics[width=0.65\linewidth]{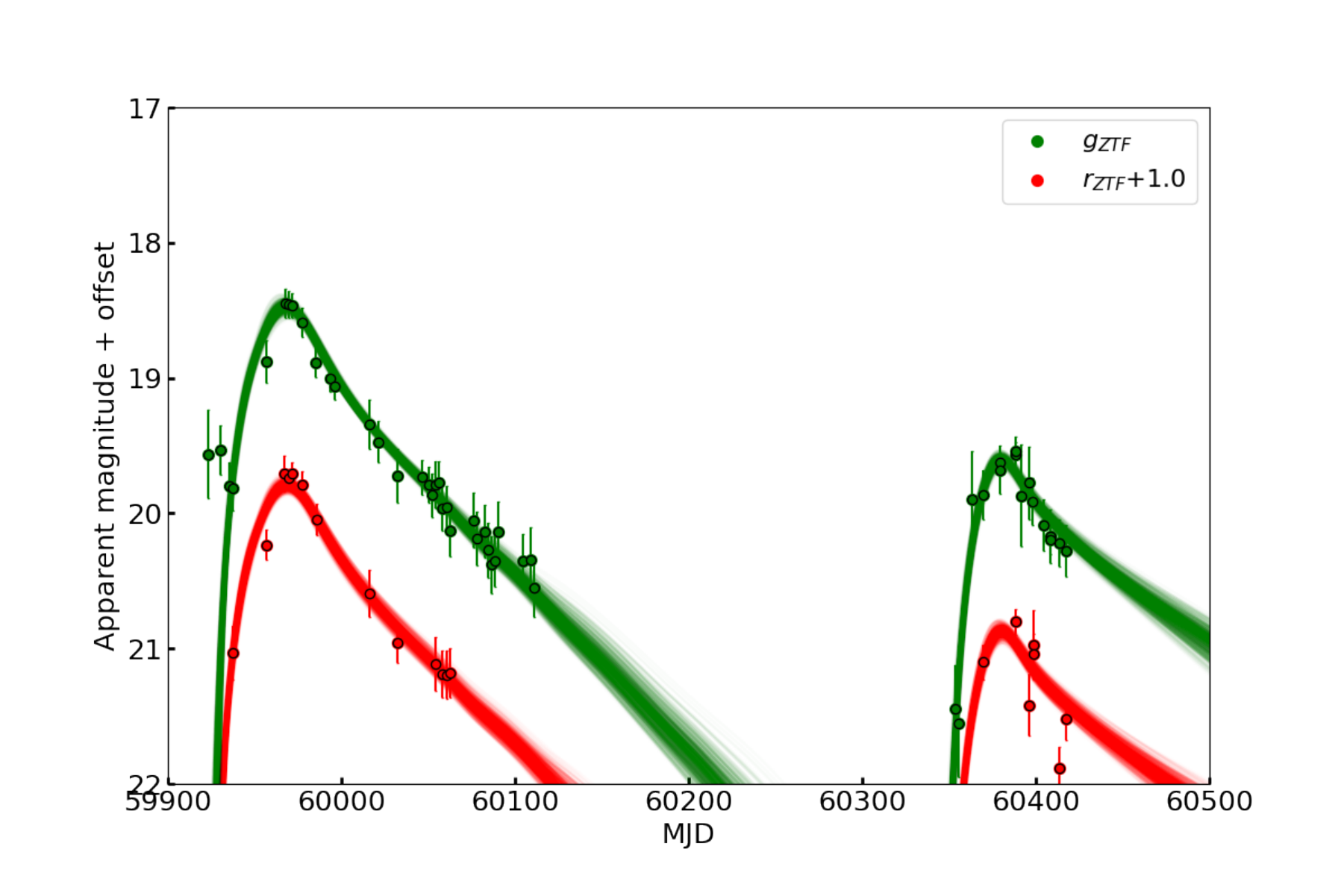}
\caption{The fit of a photometric light curve model for rpTDE by \cite{zhong25} to the ``double-TDE'' events AT\,2022dbl (top) and AT\,2023adr (bottom). The model uses fallback rate curve for pTDEs on eccentric orbits and adopts the same photosphere radiation treatment as in \texttt{MOSFiT} \citep{mockler19}. The best fit parameters are [$\log (M_\bullet/M_\odot)$, $M_\star/M_\odot$, $b$] $\simeq$ (6.9, 1.0, 0.63) for AT 2022dbl, and  $\simeq$ (7.2, 0.9, 0.80) for AT 2023adr, where $b$ is the scaled penetration parameter: $b=0$ corresponds to barely any disruption and $b=1$ to full disruption. Adapted from \cite{zhong25}.}
    \label{fig:zhong25}
\end{figure}

It was then used to fit the data of AT\,2022dbl and AT\,2023adr (listed in Table \ref{tab:two_flares}), two rpTDE candidates with two flares, as shown in Figure \ref{fig:zhong25}. The agreement between
the model mock light curves and the observed ones is generally good. These fits can determine $M_\bullet$, $M_\star$ and the orbital impact parameter of each event; with the aid of $P$, the orbital eccentricity can also be determined. The $M_\bullet$ values are generally consistent  with those derived from their host galaxies (see Table \ref{tab:two_flares}). The moderate impact parameter values ensure that the stripped masses are sufficient to power both flares. \cite{zhong25} assumed a positive mass-radius relation of ZAMS stars for each disruption, thus the fitting scheme can only apply to events with a decreasing trend of flare strength. Considering a negative mass-radius relation, e.g., for low-mass, convective stars (see \S \ref{sec:multi-passage}), or including the effect of tidal heating (\S \ref{sec:long-term-stability}) may make it applicable to events with increasing trend as well.

\subsection{Fine structures in individual flares}

\begin{figure}[t]
    \centering
\includegraphics[width=0.45\linewidth]{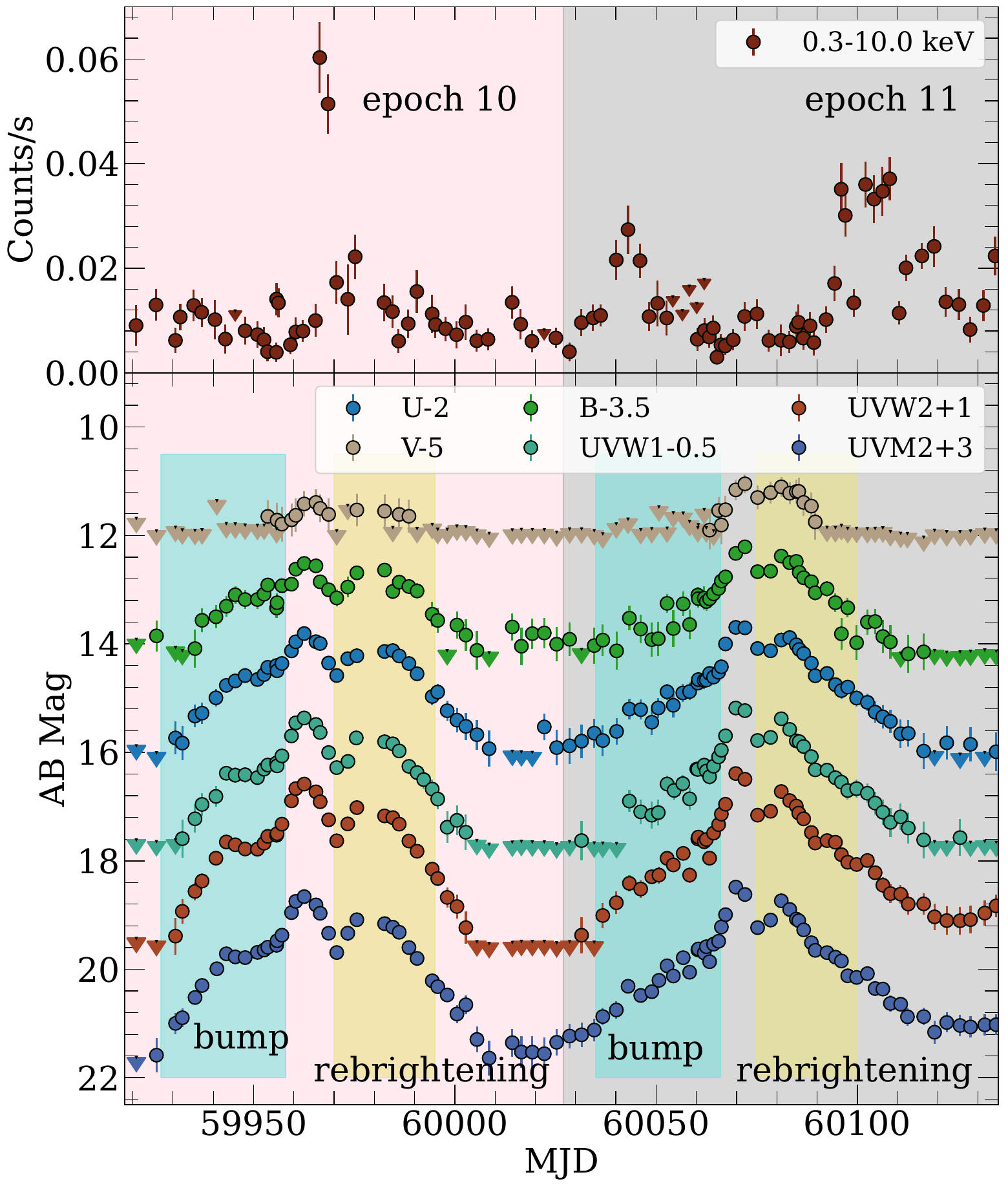}    \includegraphics[width=0.5\linewidth]{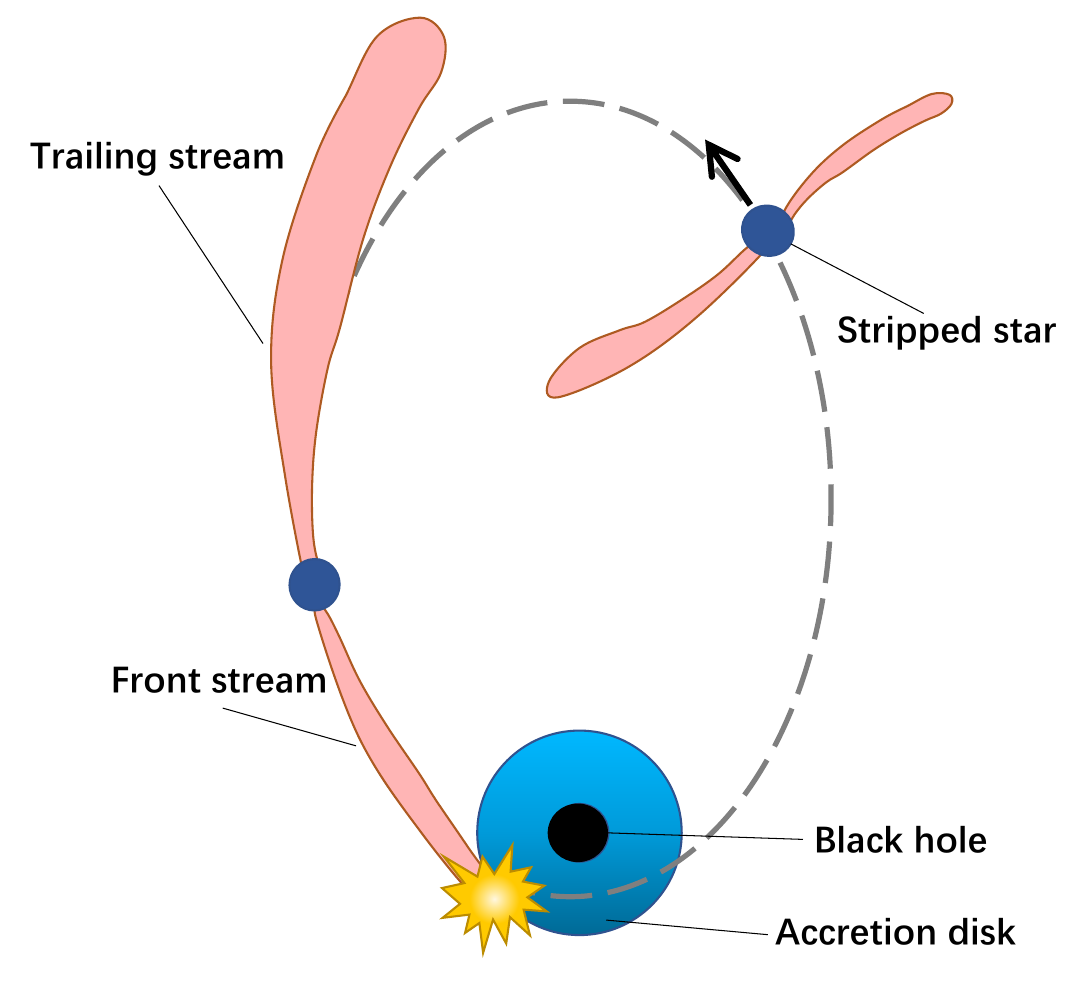}
    \caption{\textit{Left:} Multiwavelength light curves of two individual flares of ASASSN-14ko. The early bumps and rebrightenings are marked by color shaded regions. The X-ray behaviors seem to be more sporadic than the optical/UV emission and, in the case of epoch 11, are anti-correlated with the latter. \textit{Right:} the theoretical interpretation. After each partial disruption, two debris streams fall back and join the disk. The front stream hits the disk first, creating an early bump. The much-elongated trailing stream creates a rebrightening of the emission. The underlying main flare is powered by the accretion of the front stream mainly. Adapted from \cite{huang23}.}
    \label{fig:huang23}
\end{figure}

We have discussed in \S \ref{sec:interactions} some secondary dissipation processes, such as stream-disk and star-disk interactions, and their possible observational consequences. The long-term monitoring of the long-period repeating nuclear optical transient ASASSN-14ko has brought a rich data set for individual flares. Some flares have shown early bumps and late re-brightenings in addition to the main peaks \citep[see Figure \ref{fig:huang23};][]{huang23,huang25}. Similar features have been found in AT\,2023uqm \citep{wang25}, another long-period repeating nuclear optical transient. 

A natural interpretation is that an rpTDE could have two debris streams bound to the BH and fall back. The interactions of the front and trailing streams with the disk produce the early bump and the re-brightening, respectively, as shown in Figure \ref{fig:huang23}. Note that here the disk is formed by the debris material from the previous partial disruption, and thus it is in the same plane as the star's orbit. This is slightly different from the star-disk collision model for QPEs \citep[e.g.,][]{linial24}.

The streams would collide with the disk at the orbital pericenter radius of the star $r_{\rm p} \simeq 2 r_t$. Consider that the cross section of the stream has a size of $\sim R_\star$. For a disk thickness $H \gg R_\star$, the length of the penetration of the stream through the disk would be $ \sim r_{\rm p}$. The stream-disk velocity difference is $v_{\rm rel} \sim \sqrt{2 G M_\bullet /r_{\rm p}}$. The mass of the disk material to be shocked is $\Delta M_{\rm s} = \pi R_\star^2 r_{\rm p} \rho$,
where the vertically averaged density of the disk $\rho$ is related to the disk accretion rate as in $\dot{M}_{\rm acc}= 3 \pi \nu \rho H$. Adopting the Shakura--Sunyaev viscosity model $\nu= 2 \alpha P /(3 \Omega_{\rm K}  \rho)$ and utilizing $H= (P/\rho)^{1/2}/\Omega_{\rm K}$,
where $\Omega_{\rm K} (R)$ is the disk Keplerian angular speed, an optimistic estimate of the energy dissipated would be $\Delta E_{\rm s} \approx \Delta M_{\rm s} v_{\rm rel}^2/2$, or \begin{equation}
\Delta E_{\rm s}= 8\times10^{49} \, R_{\star,\odot}^{1/2} \left(\frac{\dot{m}_{\rm acc}}{0.1} \right)  \left(\frac{\alpha}{0.1}\right)^{-1} \left(\frac{H/R}{0.01}\right)^{-3} M_8 M_{\star,\odot}^{1/2} \, \mbox{erg},
\end{equation}
where the accretion rate has been normalized by the Eddington rate as in $\dot{m}_{\rm acc} \equiv 10 \, \dot{M}_{\rm acc} c^2/ L_{\rm Edd}$. To match the observed radiation energies of  $10^{49-50}$ erg for the early bumps \citep{huang23}, a low (but not extreme) value for the disk scale height ratio is chosen.

Note that the X-ray light curve of ASASSN-14ko seems to be more sporadic, and during some episodes it appears to be anti-correlated with the optical/UV bands, i.e., it is faint during the optical/UV flares and brightens afterward (Figure \ref{fig:huang23} Left). The same is true for AT\,2021aeuk \citep{sun25} \textbf{and AT\,2022dbl \citep{lin24}}. This can be explained by the crashing and destruction of an X-ray emitting corona by the incoming stream, and the rebuilding of the corona after the crossing \citep{huang23}. 

\subsection{IMBH-WD rpTDEs} 

Thanks to the advancement of X-ray sky surveys (e.g., missions such as eROSITA and Einstein Probe, EP) and GW detections, the interest in the tidal disruption of a white dwarf (WD) has gained traction. Due to the victim star's dense nature, a WD TDE has two characteristics: the mass of the BH has to be $\lesssim 10^5~M_\odot$ \citep{zalamea10} -- i.e., the intermediate-mass BH (IMBH) -- and the time scale of a flare is much shorter ($\sim$ hours). 

In units of the Schwarzschild radius $R_S$, the disruption radius for a WD is
\begin{equation}
r_t= 5.5 \left( \frac{R_{WD}}{0.01 R_{\odot}} \right) \left(\frac{0.8 M_{\odot}}{M_{WD}}\right)^{1/3} M_{\bullet,4}^{2/3} \,R_S.    
\end{equation}
This shows that the general-relativistic effects would be much stronger than in the canonical TDEs. It has two consequences: 1) Due to strong orbital precession, the stream energy dissipation is violent and the disk formation would be extremely efficient; 2) When the WD is on an elliptical orbit around the IMBH, the GW signal might be strong enough to be detectable \citep[e.g.,][]{amaro18}. So the IMBH-WD rpTDEs are promising multi-messenger sources.

Conservative mass transfer and its impact on orbital evolution have been systematically studied by \cite{marsh04} for double WD binaries. For WD inspiral around an IMBH, \cite{zalamea10} studied the role of GW radiation on the orbital evolution, and treated the mass loss in a simplified manner; they found that this periodic stripping phase lasts for $\sim 10^4$ orbits. In contrast, considering the expansion of the WD as it loses mass, following its mass-radius relation, \cite{macleod14} found that the mass stripping escalates from $<10^{-2}\, M_\odot$ to the destruction of the remaining WD, within only tens of orbits.

The IMBH-WD rpTDE has been proposed to explain some ultra-fast luminous X-ray bursts \citep{shen19} and even QPEs \citep{king22}. When a relativistic jet is launched during each partial disruption of the WD \citep{macleod14}, it might produce recurrent non-thermal X/$\gamma$-ray fast transients such as the recently detected peculiar event EP250702a / GRB 250702B \citep{levan25,eyles25,li26,sato26,yuan26}. 

However, the rates of IMBH-WD rpTDEs are expected to be low. For IMBHs in dwarf galaxies, \cite{macleod14} calculated a rate of $\sim 10^{-6}$ yr$^{-1}$ per IMBH for WD one-time full disruptions. This rate is $\sim 30$ times lower than that of main-sequence stellar TDEs by MBHs \citep[e.g.,][]{stone16}. Assuming a number density of dwarf galaxies $\sim 10^7$ Gpc$^{-3}$ \citep{shcher13,macleod14} and an occupation fraction $f_{\rm IMBH}$ of IMBHs in dwarf galaxies, then the volumetric rate of one-time IMBH-WD full disruptions is $\sim 10 f_{\rm IMBH}$ yr$^{-1}$ Gpc$^{-3}$.

Tidal dissipation within a star that was gravitationally scattered toward an IMBH can cause the star to be captured into an elliptical orbit. This is one way in which an IMBH-WD rpTDE can be formed in a globular cluster (GC), as was studied in the pioneering work by \cite{ivanov07} who estimated an occurrence rate of such tidal capture of $\sim 10^{-8}\,M_{\bullet,4}^{1.3}$ yr$^{-1}$ per IMBH. The N-body simulation of a GC by \cite{baumgardt06} shows that the rate of tidal capture of stars is 7 times lower than that of direct tidal disruptions. However, \cite{macleod14} argued that a tidal splitting of a binary containing a WD (the Hills mechanism, see \S \ref{sec:formation}) is the primary way for the IMBH to capture a WD, a rate they analytically estimate to be a factor of $\sim$ 10 lower than that of the one-time disruptions. These would suggest a rate of $\sim 1$ yr$^{-1}$ Gpc$^{-3}$ for IMBH-WD rpTDEs. 

\section{Summary}
\label{sec:summary}
Repeating partial tidal disruption events represent a class of astrophysical transients that are some of the most compelling and observationally rich 
frontiers in the study of tidal disruption phenomena. Unlike classical TDEs on parabolic orbits, which give rise to a single flare, rpTDEs of bound stars by an MBH can give rise to multiple flares that repeat on a timescale comparable to the orbital period of the star, allowing us to probe the properties of the star being tidally stripped. 

Current observations have established a small but growing sample of rpTDE candidates, which have recurrence timescales ranging from $\sim100$ days to a few years (e.g., \citealp{payne21,wevers21,wevers23,liu23b,lin24,somalwar25,sun25}). In Tables \ref{tab:multi_flares} and \ref{tab:two_flares}, we review the current observational status of rpTDE sources. We discuss the possible formation mechanisms for these sources in Section~\ref{sec:formation}, and show that a majority of the observed candidates are consistent with the Hills capture mechanism (see, e.g., Figure \ref{fig:stat_Hills}), wherein a star is tidally captured following the tidal breakup of a tight binary.

We discuss the mass stripping mechanism for stars on bound orbits in Section~\ref{sec:single-passage}, and draw comparisons to the canonical case of a parabolic orbit. We argue that due to the highly eccentric nature of rpTDE orbits, the dynamics of mass stripping is roughly similar to that of a canonical TDE. However, a higher fraction of the stripped mass is bound to the MBH, giving rise to a secondary flare from the less bound debris in rpTDEs. In Section \ref{sec:multi-passage}, we survey the existing literature on numerical hydrodynamical simulations of the repeated tidal stripping of stars and discuss the dependence of the mass fallback rate (which at leading order is comparable to the luminosity under assumptions of rapid circularization of debris) on stellar and orbital properties \citep{bandopadhyay24,liu25,bandopadhyay25}. The results of these hydrodynamical simulations suggest that transients exhibiting multiple flares, such as ASASSN-14ko, likely arise from the tidal stripping of a high-mass and evolved star on a bound orbit (see e.g., Figure \ref{fig:3msun-hydro}), whereas those that consist of a few flares with growing peak luminosity, e.g., AT\,2020vdq and AT\,2023uqm can be powered by a low-mass star (cf. Figure \ref{fig:fbr-1msun-beta1_1p5}). Some events, such as AT\,2022dbl, that consist of two flares, with the second being dimmer, are consistent with a low mass star on an orbit having a relatively higher impact parameter, such that the star loses most of its mass on the first pericenter passage, and is completely destroyed the second time, giving rise to a dimmer second outburst \citep{makrygianni25}.

We review our current understanding of the long term stability and evolution of rpTDE systems based on theoretical modeling and observed trends in Section \ref{sec:long-term-stability}. Modeling the long term structural and orbital evolution of rpTDE systems through hydrodynamical simulations over hundreds of orbits is prohibitively expensive. However, the results of existing simulations that track tens of orbits are broadly consistent with approximate conservation of angular momentum, leading to negligible changes in the pericenter distance. Additionally, they are in agreement with the predictions made by an adiabatic mass loss approximation (e.g., \citealp{hjellming1987,dai13}), in that energy injection via tidal heating is relatively insignificant and does not lead to runaway mass transfer, as would be anticipated from linear tidal perturbation theory. The energy budget of rpTDE systems is primarily determined by the change in the binding energy of the star as the tidal field removes its outer envelope, which constitutes changes in energy of the order of a few percent of the binding energy of the star \citep{bandopadhyay25}.

In Section \ref{sec:interactions}, we discuss the impact of interactions between the stellar remnant, the accretion disk and the debris stream on the morphology of the light curve. As the star undergoes repeated mass stripping encounters, the surviving core undergoes possible structural changes that affect the subsequent flares. Additionally, stream-disk and star-disk interactions can give rise to unique features in the observed light curve, which cannot be explained by the fallback-powered model \citep{yao25}. We argue that certain features in observed rpTDE light curves, such as the strong X-ray/optical anti-correlation in the second flare of AT\,2021aeuk and the double-peaked flares in the later epochs of ASASSN-14ko, as well as in AT\,2023uqm \citep{wang25}, could be explained by invoking the stream-disk and star-disk collision models \citep{huang23,huang25}.

Finally, in Section \ref{sec:radiation}, we review the status of our understanding of how theoretical models translate to observable light curves, under the stream-shock paradigm and the accretion-reprocessing paradigm. The shorter accretion timescale expected in rpTDEs due to the relative proximity of the apocenter to the BH, and the residual disk from previous encounters facilitating stream-stream and stream-disk collisions, suggest efficient debris circularization. Consequently, accretion-based models for predicting the light curve, e.g., \texttt{MOSFiT} \citep{guillochon18,mockler19} and \texttt{TiDE} \citep{ksv23} should be broadly applicable to individual flares in rpTDEs. However, fine structural features such as doubly peaked light curves require more careful modeling that is yet to be incorporated in light curve fitting routines. We also briefly touched on the topic of IMBH-WD rpTDEs, a special category of rare, short-lived (hours to days), fast (minutes to hours) repeating transients. 

We conclude that repeating nuclear transients constitute a rapidly evolving field in terms of both observations and theoretical modeling. Tremendous progress has been made in recent years in terms of understanding the formation channels, flare morphology, and long-term evolution of these sources. 
Looking forward, a detailed exploration of the parameter space, ranging from binary evolution to tidal capture via the Hills mechanism and subsequent tidal stripping of the captured star over many orbits -- accounting for stellar mass loss, structural evolution, and the changing accretion environment -- will enable us to gain better insight into the formation and evolution of these sources, and may alleviate some of the tension between observations and existing hydrodynamical models, which are, for example, unable to generate multiple progressively dimming flares, as seen in eRASSt J045650.3--203750 \citep{liu24}. As some repeating transients emerge as possible counterparts for EMRI GW sources detectable by the Laser Interferometer Space Antenna (LISA), the multi-messenger exploration of these sources, and understanding the possible connections between rpTDEs, QPEs and EMRIs can provide transformative insight into the demographics of MBHs, the physics of tidal stripping, and the behavior of matter under extreme gravity.

\begin{acknowledgement}

A.B.~acknowledges support from NASA through the FINESST program, grant 80NSSC24K1548. C.L.~is supported by DoE award \#\,DE-SC0025599. R.-F.S. is supported by National Natural Science Foundation of China (NSFC-12393814) and by National Key R\&D Program of China No. 2025YFF0511100.
\end{acknowledgement}




\begin{thebibliography}{99}


\bibitem[Amaro-Seoane(2018)]{amaro18} Amaro-Seoane, P., 2018, Phys. Rev. D, 98, 063018

\bibitem[Arcavi et al.(2014)]{arcavi14} Arcavi, I., Gal-Yam, A., Sullivan, M., et al.; \href{https://ui.adsabs.harvard.edu/abs/2014ApJ...793...38A/abstract}{2014, ApJ, 793, 38} 

\bibitem[Arcavi \& Wevers(2026)]{chapter_rpTDE_obs} Arcavi, I. \& Wevers, T., 2026, chapter in this book, \href{https://arxiv.org/abs/2609.33809}{arXiv:2609.33809}

\bibitem[Angus et al.(2026)]{angus26} Angus, C.~R., Smith, A.~J., Magill, D., et al.; \href{https://ui.adsabs.harvard.edu/abs/2026arXiv260104406A/abstract}{2026, arXiv, arXiv:2601.04406} 

\bibitem[Antonini et al.(2011)]{antonini11} Antonini, F., Lombardi, J.~C., \& Merritt, D.; \href{https://ui.adsabs.harvard.edu/abs/2011ApJ...731..128A/abstract}{2011, ApJ, 731, 128} 

\bibitem[Bandopadhyay et al.(2024a)]{bandopadhyay24} Bandopadhyay, A.; Coughlin, E. R.; Nixon, C. J.; Pasham, D. R., \href{https://ui.adsabs.harvard.edu/abs/2024ApJ...974...80B/abstract}{2024, ApJ, 974, 80}

\bibitem[Bandopadhyay et al.(2024b)]{bandopadhyay24b} Bandopadhyay, A.; Fancher, J.; Athian, A., et al., \href{https://ui.adsabs.harvard.edu/abs/2024ApJ...961L...2B/abstract}{2024b, ApJL, 961, L2}

\bibitem[Bandopadhyay et al.(2025)]{bandopadhyay25} Bandopadhyay, A.; Coughlin, E. R.; Nixon, C. J., \href{https://ui.adsabs.harvard.edu/abs/2025ApJ...987...16B/abstract}{2025, ApJ, 987, 16}

\bibitem[Bandopadhyay et al.(2026)]{bandopadhyay26} Bandopadhyay, A.; Coughlin, E. R.; Nixon, C. J., \href{https://ui.adsabs.harvard.edu/abs/2026ApJ...998...81B/abstract}{2026, ApJ, 998, 81}

\bibitem[Bahcall \& Wolf (1976)]{Bahcall1976} Bahcall, J.~N., \& Wolf, R.~A., \href{https://ui.adsabs.harvard.edu/abs/1976ApJ...209..214B/abstract}{1976, ApJ, 209, 214} 

\bibitem[Baumgardt et al.(2006)]{baumgardt06} Baumgardt, H., Hopman, C., Portegies Zwart, S., \&  Makino, J., 2006, MNRAS, 372, 467

\bibitem[Bonnerot et al.(2017)]{bonnerot17} Bonnerot, C., Rossi, E. M., Lodato, G., 2017, MNRAS,
464, 2816

\bibitem[Bonnerot \& Rossi et al.(2019)]{Bonnerot2019} Bonnerot, C., \& Rossi, E.~M.; \href{https://ui.adsabs.harvard.edu/abs/2019MNRAS.484.1301B/abstract}{2019, MNRAS, 484, 1301} 

\bibitem[Broggi et al.(2024)]{broggi24} Broggi, L., Stone, N.~C., Ryu, T., et al.; \href{https://ui.adsabs.harvard.edu/abs/2024OJAp....7E..48B/abstract}{2024, OJAp, 7, 48} 

\bibitem[Bush et al.(2025)]{Bush2025} Bush, R.~C., Wu, S.~C., Everson, R.~W., et al.; \href{https://ui.adsabs.harvard.edu/abs/2025ApJ...990L...7B/abstract}{2025, ApJL, 990, L7} 

\bibitem[Chen \& Shen(2021)]{Chen2021} Chen, J.-H., \& Shen, R.-F.; \href{https://ui.adsabs.harvard.edu/abs/2021ApJ...914...69C/abstract}{2021, ApJ, 914, 69} 

\bibitem[Chen et al.(2024)]{chen24} Chen, J.-H., Dai, L., Liu, S.-F., \& Ou, J.-W. 2024, \href{https://ui.adsabs.harvard.edu/abs/2024ApJ...977...80C/abstract}{ApJ, 977, 80}

\bibitem[Coughlin \& Begelman et al.(2014)]{coughlin14} Coughlin, E.~R., \& Begelman, M.~C.; \href{https://ui.adsabs.harvard.edu/abs/2014ApJ...781...82C/abstract}{2014, ApJ, 781, 82} 

\bibitem[Coughlin \& Nixon et al.(2019)]{coughlin19} Coughlin, E.~R., \& Nixon, C.~J.; \href{https://ui.adsabs.harvard.edu/abs/2019ApJ...883L..17C/abstract}{2019, ApJL, 883, L17} 

\bibitem[Coughlin \& Nixon (2022)]{coughlin22} Coughlin, E. R. \& Nixon, C. J., 
\href{https://ui.adsabs.harvard.edu/abs/2022MNRAS.517L..26C/abstract}{2022, MNRAS, 517, L26}

\bibitem[Cufari et al.(2022)]{cufari22} Cufari, M.; Coughlin, E. R.; Nixon, C. J., \href{https://ui.adsabs.harvard.edu/abs/2022ApJ...929L..20C/abstract}{2022, ApJL, 929, L20}

\bibitem[Cufari et al.(2023)]{cufari23} Cufari, M.; Coughlin, E. R.; Nixon, C. J. \href{https://ui.adsabs.harvard.edu/abs/2023MNRAS.520L..38C/abstract}{2023, MNRAS,
520(1), L38-L41 }

\bibitem[Dai et al.(2013)]{dai13} Dai, L., Blandford, R.~D., \& Eggleton, P.~P. \href{https://ui.adsabs.harvard.edu/abs/2013MNRAS.434.2940D/abstract}{2013, MNRAS, 434, 4, 2940 }

\bibitem[Dai et al.(2018)]{dai18} Dai, L., McKinney, J.~C., Roth, N., et al.; \href{https://ui.adsabs.harvard.edu/abs/2018ApJ...859L..20D/abstract}{2018, ApJL, 859, L20} 

\bibitem[Dodici et al.(2026)]{Dodici2026} Dodici, M., Tremaine, S., \& Wu, Y., \href{https://ui.adsabs.harvard.edu/abs/2026ApJ..1000..226D/abstract}{2026, ApJ, 1000, 226} 

\bibitem[Evans \& Kochanek et al.(1989)]{evans89} Evans, C.~R., \& Kochanek, C.~S.; \href{https://ui.adsabs.harvard.edu/abs/1989ApJ...346L..13E/abstract}{1989, ApJL, 346, L13} 

\bibitem[Eyles-Ferris et al.(2025)]{eyles25} Eyles-Ferris, R. A. J., King, A., Starling, R. L. C., et al., 2025, 
\href{https://arxiv.org/abs/2509.22843}{arXiv:2509.22843}

\bibitem[Fancher et al.(2025)]{fancher25} Fancher, J., Bandopadhyay, A., Coughlin, E.~R., et al.; \href{https://ui.adsabs.harvard.edu/abs/2025ApJ...990..104F/abstract}{2025, ApJ, 990, 104} 

\bibitem[Frank \& Rees et al.(1976)]{frank76} Frank, J., \& Rees, M.~J.; \href{https://ui.adsabs.harvard.edu/abs/1976MNRAS.176..633F/abstract}{1976, MNRAS, 176, 633} 

\bibitem[Fryxell et al.(2000)]{fryxell00} Fryxell, B., Olson, K., Ricker, P., et al.; \href{https://ui.adsabs.harvard.edu/abs/2000ApJS..131..273F/abstract}{2000, ApJS, 131, 273} 


\bibitem[Gezari et al.(2015)]{gezari15} Gezari, S., Chornock, R., Lawrence, A., et al.; \href{https://ui.adsabs.harvard.edu/abs/2015ApJ...815L...5G/abstract}{2015, ApJL, 815, L5} 

\bibitem[Godet et al.(2014)]{godet14} Godet, O., Lombardi, J.~C., Antonini, F., et al.; \href{https://ui.adsabs.harvard.edu/abs/2014ApJ...793..105G/abstract}{2014, ApJ, 793, 105} 

\bibitem[Guillochon et al.(2011)]{guillochon11} Guillochon, J., Ramirez-Ruiz, E., \& Lin, D.; \href{https://ui.adsabs.harvard.edu/abs/2011ApJ...732...74G/abstract}{2011, ApJ, 732, 74} 

\bibitem[Guillochon \& Ramirez-Ruiz(2013)]{guillochon13} Guillochon, J. \& Ramirez-Ruiz, E., \href{https://iopscience.iop.org/article/10.1088/0004-637X/767/1/25}{2013, ApJ, 767, 25}

\bibitem[Guillochon \& Ramirez-Ruiz(2015)]{guillochon15} Guillochon, J., \& Ramirez-Ruiz, E. \href{https://ui.adsabs.harvard.edu/abs/2015ApJ...809..166G/abstract}{2015, ApJ, 809, 166} 

\bibitem[Guillochon et al.(2018)]{guillochon18} Guillochon, J., Nicholl, M., Villar, V. A., et al. 2018, \href{https://iopscience.iop.org/article/10.3847/1538-4365/aab761}{ApJS, 236, 6}

\bibitem[Guolo et al.(2024)]{guolo24} Guolo, M.; Gezari, S.;  Yao, Y., et al., 2024, \href{https://ui.adsabs.harvard.edu/abs/2024ApJ...966..160G/abstract}{ApJ, 966, 160}

\bibitem[Hayasaki et al.(2013)]{hayasaki13} Hayasaki, K., Stone, N., \& Loeb, A., \href{https://ui.adsabs.harvard.edu/abs/2013MNRAS.434..909H/abstract}{2013, MNRAS, 434, 2, 909.}

\bibitem[Hills(1975)]{hills75} Hills, J. G., \href{https://ui.adsabs.harvard.edu/abs/1975Natur.254..295H/abstract}{1975, Nature, 254, 5498}

\bibitem[Hills(1988)]{Hills1988} Hills, J.~G., \href{https://ui.adsabs.harvard.edu/abs/1988Natur.331..687H/abstract}{1988, Natur, 331, 687} 

\bibitem[Hinkle et al.(2021)]{hinkle21} Hinkle, J.~T., Holoien, T.~W.-S., Auchettl, K., et al.; \href{https://ui.adsabs.harvard.edu/abs/2021MNRAS.500.1673H/abstract}{2021, MNRAS, 500, 1673} 

\bibitem[Hinkle et al.(2024)]{hinkle24} Hinkle, J. T.; Auchettl, K; Hoogendam, W. B., et al. \href{https://ui.adsabs.harvard.edu/abs/2024arXiv241215326H/abstract}{arXiv:2412.15326}

\bibitem[Hinkle et al.(2026)]{Hinkle2026} Hinkle, J.~T., Liu, C., Miller, A.~A., et al.; \href{https://ui.adsabs.harvard.edu/abs/2026arXiv260606578H/abstract}{2026, arXiv, arXiv:2606.06578} 

\bibitem[Hjellming \& Webbink(1987)]{hjellming1987} Hjellming, M.~S. \& Webbink, R.~F. \href{https://ui.adsabs.harvard.edu/abs/1987ApJ...318..794H/abstract}{1987, ApJ, 318, 794}

\bibitem[Holoien et al.(2016)]{holoien16} Holoien, T.~W.-S., Kochanek, C.~S., Prieto, J.~L., et al.; \href{https://ui.adsabs.harvard.edu/abs/2016MNRAS.455.2918H/abstract}{2016, MNRAS, 455, 2918} 

\bibitem[Huang et al(2023)]{huang23} Huang, S.; Jiang, N.; Shen, R.-F., et al. 2023, \href{https://ui.adsabs.harvard.edu/abs/2023ApJ...956L..46H/abstract}{ApJL, 956, L46}

\bibitem[Huang et al(2025)]{huang25} Huang, S.; Wang, T.; Jiang, N.; , et al. 2025, \href{https://ui.adsabs.harvard.edu/abs/2025ApJ...988..237H/abstract}{ApJ, 988, 237}

\bibitem[Huang et al.(2024)]{huang24} Huang, X., Davis, S. W., \& Jiang, Y.-F. 2024, \href{https://ui.adsabs.harvard.edu/abs/2024ApJ...974..165H/abstract}{ApJ, 974, 165}

\bibitem[Huang \& Lu(2025)]{huanglu25} Huang, H. H.-T.; Lu, W. \href{https://ui.adsabs.harvard.edu/abs/2025arXiv251111965H/abstract}{arXiv:2511.11965}

\bibitem[Ivanov \& Papaloizou(2007)]{ivanov07} Ivanov, P.~B. \& Papaloizou, J.~C.~B.\ \href{https://ui.adsabs.harvard.edu/abs/2007A%26A...476..121I/abstract}{2007, A\&A, 476, 121}

\bibitem[Ji et al.(2025)]{ji25} Ji, S., Wang, Z., Zhu, L., et al.; \href{https://ui.adsabs.harvard.edu/abs/2025ApJ...991...20J/abstract}{2025, ApJ, 991, 20} 

\bibitem[King(2022)]{king22} King, A. R., 2022, \href{https://ui.adsabs.harvard.edu/abs/2022MNRAS.515.4344K/abstract}{MNRAS, 515, 4344}

\bibitem[K{\i}ro{\u{g}}lu et al.(2023)]{kiroglu23} K{\i}ro{\u{g}}lu, F., Lombardi, J.~C., Kremer, K., et al.; \href{https://ui.adsabs.harvard.edu/abs/2023ApJ...948...89K/abstract}{2023, ApJ, 948, 89} 

\bibitem[Kochanek(1994)]{kochanek94} Kochanek, C.~S., \href{https://ui.adsabs.harvard.edu/abs/1994ApJ...422..508K/abstract}{1994, ApJ, 422, 508} 

\bibitem[Kochanek(2016)]{kochanek16} Kochanek, C.~S., \href{https://ui.adsabs.harvard.edu/abs/2016MNRAS.458..127K/abstract}{2016, MNRAS, 458, 127} 

\bibitem[Kovács-Stermeczky \& Vinkó(2023)]{ksv23} Kovács-Stermeczky, Z. V., \& Vinkó, J., 2023, \href{https://ui.adsabs.harvard.edu/abs/2023PASP..135c4102K/abstract}{PASP, 135, 034102}

\bibitem[Kumar \& Goodman et al.(1996)]{kumar96} Kumar, P., \& Goodman, J.; \href{https://ui.adsabs.harvard.edu/abs/1996ApJ...466..946K/abstract}{1996, ApJ, 466, 946} 

\bibitem[Lau et al.(2026)]{Lau2026} Lau, S.~Y., McKeever, E., \& Yu, H., \href{https://ui.adsabs.harvard.edu/abs/2026arXiv260327132L/abstract}{2026, arXiv, arXiv:2603.27132} 

\bibitem[Lacy et al.(1982)]{lacy82} Lacy, J. H.; Townes, C. H.; Hollenbach, D. J., \href{https://ui.adsabs.harvard.edu/abs/1982ApJ...262..120L/abstract}{1982, ApJ, 262, 120}

\bibitem[Lai(1997)]{lai97} Lai, D.; \href{https://ui.adsabs.harvard.edu/abs/1997ApJ...490..847L/abstract}{1997, ApJ, 490, 847} 

\bibitem[Law-Smith et al.(2020)]{law-smith20} Law-Smith, J.~A.~P., Coulter, D.~A., Guillochon, J., et al., \href{https://ui.adsabs.harvard.edu/abs/2020ApJ...905..141L/abstract}{2020, ApJ, 905, 2, 141}

\bibitem[Levan et al.(2025)]{levan25} Levan, A. J., Martin-Carrillo, A., Laskar, T., et al. 2025, arXiv e-prints, 
\href{https://arxiv.org/abs/2507.14286}{arXiv:2507.14286}

\bibitem[Li et al.(2026)]{li26}Li, D., Zhang, W., Yang, J., et al., 2026, \href{https://www.sciencedirect.com/science/article/pii/S2095927325013271}{Science Bulletin, 71, 538}

\bibitem[Lightman \& Shapiro et al.(1977)]{lightman77} Lightman, A.~P., \& Shapiro, S.~L.; \href{https://ui.adsabs.harvard.edu/abs/1977ApJ...211..244L/abstract}{1977, ApJ, 211, 244} 


\bibitem[Lin et al.(2024)]{lin24} Lin, Z.; Jiang, N.; Wang, T., et al. \href{https://ui.adsabs.harvard.edu/abs/2024ApJ...971L..26L/abstract}{2024, ApJL, 971, L26}

\bibitem[Linial \& Sari et al.(2023)]{Linial2023} Linial, I., \& Sari, R.; \href{https://ui.adsabs.harvard.edu/abs/2023ApJ...945...86L/abstract}{2023, ApJ, 945, 86} 

\bibitem[Linial \& Quataert.(2024)]{linial24} Linial, I. \& Quataert, E., \href{https://ui.adsabs.harvard.edu/abs/2024MNRAS.527.4317L/abstract}{2024, MNRAS, 527(2), 4317-4329}

\bibitem[Linial et al.(2025)]{linial25} Linial, I.;  Metzger, B. D.;  Quataert, E., 2025, \href{https://ui.adsabs.harvard.edu/abs/2025ApJ...991..147L/abstract}{ApJ, 991, 147}

\bibitem[Liu et al.(2023)]{liu23} Liu, C., Mockler, B., Ramirez-Ruiz, E., et al., \href{https://iopscience.iop.org/article/10.3847/1538-4357/acafe1}{2023, ApJ, 944, 184}

\bibitem[Liu et al.(2025)]{liu25} Liu, C., Yarza, R., Ramirez-Ruiz, E., \href{https://ui.adsabs.harvard.edu/abs/2025ApJ...979...40L/abstract}{2025, ApJ, 979, 40} 

\bibitem[Liu et al.(2023b)]{liu23b} Liu, Z.;  Malyali, A.;  Krumpe, M. et al. \href{https://ui.adsabs.harvard.edu/abs/2023A\%26A...669A..75L/abstract}{2023, A\&A 669, A75 }

\bibitem[Liu et al.(2024)]{liu24} Liu, Z., Ryu, T., Goodwin, A.~J., et al.; \href{https://ui.adsabs.harvard.edu/abs/2024A&A...683L..13L/abstract}{2024, A\&A, 683, L13}


\bibitem[Lodato et al.(2009)]{lodato09} Lodato, G.; King, A. R.; Pringle, J. E., \href{https://ui.adsabs.harvard.edu/abs/2009MNRAS.392..332L/abstract}{2009, MNRAS, 392, 332}

\bibitem[Lodato \& Rossi(2011)]{lodato11} Lodato, G., \&  Rossi, E. M., 2011, \href{https://ui.adsabs.harvard.edu/abs/2011MNRAS.410..359L/abstract}{MNRAS, 410, 359}

\bibitem[Lodato et al.(2020)]{lodato20} Lodato, G., Cheng, R.~M., Bonnerot, C., et al.; \href{https://ui.adsabs.harvard.edu/abs/2020SSRv..216...63L/abstract}{2020, SSRv, 216, 63} 


\bibitem[Lu \& Bonnerot(2020)]{lu20} Lu, W. \& Bonnerot, C., 2020, \href{https://ui.adsabs.harvard.edu/abs/2020MNRAS.492..686L/abstract}{MNRAS, 492, 686}

\bibitem[Lu \& Quataert et al.(2023)]{Lu2023} Lu, W., \& Quataert, E., \href{https://ui.adsabs.harvard.edu/abs/2023MNRAS.524.6247L/abstract}{2023, MNRAS, 524, 6247} 

\bibitem[MacLeod et al.(2013)]{macleod13} MacLeod, M.; Ramirez-Ruiz, E.; Grady, S., et al.\ 2013, \href{https://ui.adsabs.harvard.edu/abs/2013ApJ...777..133M/abstract}{ApJ, 777, 2, 133}

\bibitem[MacLeod et al.(2014)]{macleod14} MacLeod, M.; Goldstein, J.; Ramirez-Ruiz, E. et al., 2014, \href{https://ui.adsabs.harvard.edu/abs/2014ApJ...794....9M/abstract}{ApJ, 794, 9}

\bibitem[Mainetti et al.(2016)]{Mainetti2016} Mainetti, D., Lupi, A., Campana, S., et al.; \href{https://ui.adsabs.harvard.edu/abs/2016MNRAS.457.2516M/abstract}{2016, MNRAS, 457, 2516} 

\bibitem[Makrygianni et al.(2025)]{makrygianni25} Makrygianni, L.; Arcavi, I.; Newsome, M., et al. \href{https://ui.adsabs.harvard.edu/abs/2025ApJ...987L..20M/abstract}{2025, ApJL, 987, L20}

\bibitem[Malyali et al.(2023)]{malyali23} Malyali, A., Liu, Z., Rau, A., et al.; \href{https://ui.adsabs.harvard.edu/abs/2023MNRAS.520.3549M/abstract}{2023, MNRAS, 520, 3549} 

\bibitem[Mandel \& Levin et al.(2015)]{Mandel2015} Mandel, I., \& Levin, Y.; \href{https://ui.adsabs.harvard.edu/abs/2015ApJ...805L...4M/abstract}{2015, ApJL, 805, L4} 

\bibitem[Mardling(1995a)]{mardling95a} Mardling, R.~A.; \href{https://ui.adsabs.harvard.edu/abs/1995ApJ...450..722M/abstract}{1995, ApJ, 450, 722} 

\bibitem[Mardling(1995b)]{mardling95b} Mardling, R.~A.; \href{https://ui.adsabs.harvard.edu/abs/1995ApJ...450..732M/abstract}{1995, ApJ, 450, 732} 

\bibitem[Marsh et al.(2004)]{marsh04} Marsh, T. R.;  Nelemans, G.;  Steeghs, D., 2004, MNRAS, 350, 113

\bibitem[Melchor et al.(2024)]{melchor24} Melchor, D.; Mockler, B.; Naoz, S., et al. \href{https://ui.adsabs.harvard.edu/abs/2024ApJ...960...39M/abstract}{2024, ApJ, 960, 39}

\bibitem[Merritt et al.(2013)]{merritt13} Merritt, D., \href{https://ui.adsabs.harvard.edu/abs/2013CQGra..30x4005M/abstract}{2013, Class. Quantum Grav. 30 244005}

\bibitem[Metzger \& Stone(2016)]{metzger16} Metzger, B. D.; Stone, N. C., 2016, MNRAS, 461, 948

\bibitem[Miles et al.(2020)]{miles20} Miles, P. R.; Coughlin, E. R.; Nixon, C. J., \href{https://ui.adsabs.harvard.edu/abs/2020ApJ...899...36M/abstract}{2020, ApJ, 899, 36}

\bibitem[Mockler et al.(2019)]{mockler19} Mockler, B., Guillochon, J., Ramirez-Ruiz, E., 2019, \href{https://doi.org/10.3847/1538-4357/ab010f}{ApJ, 872, 151}

\bibitem[Mockler et al.(2024)]{mockler24} Mockler, B.; Gallegos-Garcia, M.; G\"{o}tberg, Y., et al., 2024, \href{https://ui.adsabs.harvard.edu/abs/2024ApJ...973L...9M/abstract}{ApJL, 973, L9}

\bibitem[Mummery(2026)]{mummery26} Mummery, A., \href{https://ui.adsabs.harvard.edu/abs/2026MNRAS.tmp..384M/abstract} {2026, MNRAS, 547, 387}

\bibitem[Nicholl et al.(2022)]{nicholl22} Nicholl, M., Lanning, D., Ramsden, P., et al.; \href{https://ui.adsabs.harvard.edu/abs/2022MNRAS.515.5604N/abstract}{2022, MNRAS, 515, 5604} 

\bibitem[Nixon et al.(2021)]{nixon21} Nixon, C. J.; Coughlin, E. R.; Miles, P. R.,  \href{https://ui.adsabs.harvard.edu/abs/2021ApJ...922..168N/abstract}{2021, ApJ, 922, 168}

\bibitem[Newsome et al.(2024)]{newsome24} Newsome, M., Arcavi, I., Howell, D.~A., et al.; \href{https://ui.adsabs.harvard.edu/abs/2024ApJ...977..258N/abstract}{2024, ApJ, 977, 258} 

\bibitem[Onori et al.(2022)]{onori22} Onori, F., Cannizzaro, G., Jonker, P.~G., et al.; \href{https://ui.adsabs.harvard.edu/abs/2022MNRAS.517...76O/abstract}{2022, MNRAS, 517, 76} 

\bibitem[Pan \& Lai(2026)]{pan26} Pan, Z., \& Lai, D., ePrint, \href{https://ui.adsabs.harvard.edu/abs/2026arXiv260122465P/abstract}{arXiv:2601.22465}

\bibitem[Pasham et al.(2024)]{pasham24} Pasham, D. R.; Coughlin, E. R.; Guolo, M., et al. \href{https://ui.adsabs.harvard.edu/abs/2024ApJ...971L..31P/abstract}{2024, ApJL, 971, L31}

\bibitem[Paxton et al.(2011)]{paxton11} Paxton, B.; Bildsten, L.; Dotter, A., et al., \href{https://ui.adsabs.harvard.edu/abs/2011ApJS..192....3P/abstract}{2011, ApJS, 192,3}
 
\bibitem[Payne et al.(2021)]{payne21} Payne, A. V.; Shappee, B. J.; Hinkle, J. T.,  et al. \href{https://ui.adsabs.harvard.edu/abs/2021ApJ...910..125P/abstract}{2021, ApJ, 910, 125}

\bibitem[Payne et al.(2022)]{payne22} Payne, A.~V.; Shappee, B.~J.; Hinkle, J.~T. et al. \href{https://ui.adsabs.harvard.edu/abs/2022ApJ...926..142P/abstract}{2022, ApJ, 926, 2, 142}

\bibitem[Payne et al.(2023)]{payne23} Payne, A.~V., Auchettl, K., Shappee, B.~J., et al., \href{https://ui.adsabs.harvard.edu/abs/2023ApJ...951..134P/abstract}{2023, ApJ, 951, 134} 

\bibitem[Phinney(1989)]{phinney89} Phinney, E.~S.; \href{https://ui.adsabs.harvard.edu/abs/1989IAUS..136..543P/abstract}{1989, IAUS, 136, 543} 

\bibitem[Piran et al.(2015)]{piran15} Piran, T., Svirski, G., Krolik, J., Cheng, R. M., \& Shiokawa, H. 2015, \href{https://doi.org/10.1088/0004-637X/806/2/164}{ApJ, 806, 164}

\bibitem[Press \& Teukolsky et al.(1977)]{press77} Press, W.~H., \& Teukolsky, S.~A.; \href{https://ui.adsabs.harvard.edu/abs/1977ApJ...213..183P/abstract}{1977, ApJ, 213, 183} 

\bibitem[Price et al.(2018)]{price18} Price, D., Wurster, J., Tricco, T. S., et al., \href{https://ui.adsabs.harvard.edu/abs/2018PASA...35...31P/abstract}{2018, PASA, 35, e031}

\bibitem[Quintin et al.(2025)]{quintin25} Quintin, E., Russeil, E., Llamas Lanza, M., et al.; \href{https://ui.adsabs.harvard.edu/abs/2025arXiv251119016Q/abstract}{2025, arXiv, arXiv:2511.19016} 

\bibitem[Rees(1988)]{rees88} Rees, M. J., \href{https://ui.adsabs.harvard.edu/abs/1988Natur.333..523R/abstract}{1988, Nature, 333, 6173}

\bibitem[Ryu et al.(2020)]{ryu20c} Ryu, T., Krolik, J., Piran, T., et al. \href{https://ui.adsabs.harvard.edu/abs/2020ApJ...904..100R/abstract}{2020, ApJ, 904, 2, 100}

\bibitem[Ryu et al.(2023)]{ryu23} Ryu, T., Krolik, J., Piran, T., et al.; \href{https://ui.adsabs.harvard.edu/abs/2023ApJ...957...12R/abstract}{2023, ApJ, 957, 12} 

\bibitem[Sari et al.(2010)]{Sari2010} Sari, R., Kobayashi, S., \& Rossi, E.~M., \href{https://ui.adsabs.harvard.edu/abs/2010ApJ...708..605S/abstract}{2010, ApJ, 708, 605} 

\bibitem[Sari \& Fragione et al.(2019)]{Sari2019} Sari, R., \& Fragione, G., \href{https://ui.adsabs.harvard.edu/abs/2019ApJ...885...24S/abstract}{2019, ApJ, 885, 24} 

\bibitem[Sato et al.(2026)]{sato26} Sato, Y., Oikawa, R., Kato, K., et al., 2026, \href{https://arxiv.org/abs/2602.01073}{arXiv:2602.01073}

\bibitem[Sharma et al.(2024)]{Sharma2024} Sharma, M., Price, D.~J., \& Heger, A.; \href{https://ui.adsabs.harvard.edu/abs/2024MNRAS.532...89S/abstract}{2024, MNRAS, 532, 89} 

\bibitem[Shcherbakov et al.(2013)]{shcher13} Shcherbakov, R. V., Pe'er, A., Reynolds, C. S., Haas, R., Bode, T., Laguna, P., 2013, ApJ, 769, 85

\bibitem[Shen(2019)]{shen19} Shen, R.-F., \href{https://iopscience.iop.org/article/10.3847/2041-8213/aafc64}{2019, ApJL, 871, L17} 

\bibitem[Shiokawa et al.(2015)]{shiokawa15} Shiokawa, H., Krolik, J.~H., Cheng, R.~M., et al.; \href{https://ui.adsabs.harvard.edu/abs/2015ApJ...804...85S/abstract}{2015, ApJ, 804, 85} 

\bibitem[Short et al.(2023)]{short23} Short, P., Lawrence, A., Nicholl, M., et al.; \href{https://ui.adsabs.harvard.edu/abs/2023MNRAS.525.1568S/abstract}{2023, MNRAS, 525, 1568} 

\bibitem[Somalwar et al.(2025)]{somalwar25} Somalwar, J. J.;  Ravi, V.;  Yao, Y., et al. \href{https://ui.adsabs.harvard.edu/abs/2025ApJ...985..175S/abstract}{2025,  ApJ, 985, 175}

\bibitem[Stone \& Metzger(2016)]{stone16} Stone, N. C., \& Metzger, B. D., 2016, MNRAS, 455, 859

\bibitem[Stone et al.(2020)]{Stone2020} Stone, N.~C., Vasiliev, E., Kesden, M., et al.; \href{https://ui.adsabs.harvard.edu/abs/2020SSRv..216...35S/abstract}{2020, SSRv, 216, 35} 

\bibitem[Strubbe \& Quataert(2009)]{strubbe09} Strubbe, L. E.; Quataert, E., 2009, MNRAS, 400, 2070

\bibitem[Sun et al.(2025)]{sun25} Sun, J.; Guo, H.; Gu, M., et al. \href{https://ui.adsabs.harvard.edu/abs/2025ApJ...982..150S/abstract}{2025, ApJ, 982, 150} 

\bibitem[Sun et al.(2024)]{sun24} Sun, L., Jiang, N., Dou, L., et al.; \href{https://ui.adsabs.harvard.edu/abs/2024A&A...692A.262S/abstract}{2024, A\&A, 692, A262} 

\bibitem[Thomsen et al.(2022)]{thomsen22} Thomsen, L. L.;  Kwan, T. M.;  Dai, L., et al., 2022, \href{https://ui.adsabs.harvard.edu/abs/2022ApJ...937L..28T/abstract}{ApJL, 937, L28}

\bibitem[Tucker et al.(2021)]{tucker21} Tucker, M. A.; Shappee, B. J.; Hinkle, J. T., et al., 2021, \href{https://ui.adsabs.harvard.edu/abs/2021MNRAS.506.6014T/abstract}{MNRAS, 506, 6014}

\bibitem[van Velzen et al.(2021)]{van Velzen2021} van Velzen, S., Gezari, S., Hammerstein, E., et al.; \href{https://ui.adsabs.harvard.edu/abs/2021ApJ...908....4V/abstract}{2021, ApJ, 908, 4} 

\bibitem[Wang et al.(2025)]{wang25} Wang, Y.; Wang, T.; Huang, S., et al. \href{https://ui.adsabs.harvard.edu/abs/2025arXiv251026561W/abstract}{arXiv:2510.26561}

\bibitem[Wevers et al.(2021)]{wevers21} Wevers, T.; Pasham, D. R.; van Velzen, S., et al. \href{https://ui.adsabs.harvard.edu/abs/2021ApJ...912..151W/abstract}{2021, ApJ, 912, 151}

\bibitem[Wevers et al.(2023)]{wevers23} Wevers, T.; Coughlin, E. R.; Pasham, D. R.,  et al. \href{https://ui.adsabs.harvard.edu/abs/2023ApJ...942L..33W/abstract}{2023, ApJL, 942, L33}

\bibitem[Winter \& Lunardini et al.(2023)]{winter23} Winter, W., \& Lunardini, C.; \href{https://ui.adsabs.harvard.edu/abs/2023ApJ...948...42W/abstract}{2023, ApJ, 948, 42} 

\bibitem[Winter-Granic et al.(2024)]{Winter-Granic2024} Winter-Granic, M., Petrovich, C., Pe{\~n}a-Donaire, V., et al., \href{https://ui.adsabs.harvard.edu/abs/2024ApJ...973...53W/abstract}{2024, ApJ, 973, 53} 


\bibitem[Veres et al.(2026)]{veres26} Veres, P.~M., Franckowiak, A., van Velzen, S., et al.; \href{https://ui.adsabs.harvard.edu/abs/2026A&A...706A.324V/abstract}{2026, A\&A, 706, A324} 
 
\bibitem[Yao et al.(2025)]{yao25} Yao, P. Z.; Quataert, E.; Jiang, Y.-F.; Lu, W.; White, C. J., \href{https://ui.adsabs.harvard.edu/abs/2025ApJ...978...91Y/abstract}{2025, ApJ, 978, 91}

\bibitem[Yao \& Quataert(2026)]{yao26} Yao, P. Z, \& Quataert, E., \href{https://arxiv.org/abs/2505.10611}{arXiv:2505.10611}

\bibitem[Yao et al.(2023)]{yao23} Yao, Y.; Ravi, V.; Gezari, S., et al. \href{https://ui.adsabs.harvard.edu/abs/2023ApJ...955L...6Y/abstract}{2023, ApJL, 955, 1, L6}

\bibitem[Yao et al.(2026)]{yaoy26} Yao, Y., Sun, L., Wu, T., et al.; \href{https://ui.adsabs.harvard.edu/abs/2026arXiv260112691Y/abstract}{2026, arXiv, arXiv:2601.12691} 

\bibitem[Yu \& Lai et al.(2024)]{Yu2024} Yu, F., \& Lai, D., \href{https://ui.adsabs.harvard.edu/abs/2024ApJ...977..268Y/abstract}{2024, ApJ, 977, 268} 

\bibitem[Yu \& Lai et al.(2025)]{Yu2025} Yu, F., \& Lai, D.; \href{https://ui.adsabs.harvard.edu/abs/2025ApJ...993...88Y/abstract}{2025, ApJ, 993, 88} 

\bibitem[Yu et al.(2026)]{Yu2026} Yu, H., Lau, S.~Y., Mckeever, E., et al.; \href{https://ui.adsabs.harvard.edu/abs/2026ApJ...999..129Y/abstract}{2026, ApJ, 999, 129} 


\bibitem[Yuan et al.(2026)]{yuan26} Yuan, C., Jiang, N., Dai, Z.-G., 2026, \href{https://arxiv.org/abs/2602.23299}{arXiv:2602.23299}

\bibitem[Zalamea et al.(2010)]{zalamea10} Zalamea I., Menou K., Beloborodov A. M., \href{https://doi.org/10.1111/j.1745-3933.2010.00930.x}{2010, MNRAS, 409, L25}

\bibitem[Zhang(2026)]{Zhang2026} Zhang, X.; \href{https://ui.adsabs.harvard.edu/abs/2026ApJ...997..186Z/abstract}{2026, ApJ, 997, 186} 

\bibitem[Zhong et al.(2022)]{Zhong2022} Zhong, S., Li, S., Berczik, P., et al.; \href{https://ui.adsabs.harvard.edu/abs/2022ApJ...933...96Z/abstract}{2022, ApJ, 933, 96} 

\bibitem[Zhong(2025)]{zhong25} Zhong, S., \href{https://ui.adsabs.harvard.edu/abs/2025ApJ...983..131Z/abstract}{2025, ApJ, 983, 131}

\end{thebibliography}
\end{document}